# Maximum A-Posteriori Data Adaptive Sparse Nonnegative Least Squares for Untargeted Metabolic Profiling of $^1H$ Nuclear Magnetic Resonance Spectra of Human Urine

*Ivica Kopriva*[1*], *Ivanka Jerić*[2], *Marijana Popović Hadžija*[3], *and Lidija Brkljačić*[2]

[1]Division of Computing and Data Science

[2]Division of Organic Chemistry and Biochemistry

[3]Division of Molecular Medicine

Ruđer Bošković Institute, Bijenička cesta 54, HR-10000, Zagreb, Croatia

[*]ikopriva@irb.hr; Tel.: +385-1-4571-286. Fax: +385-1-4680-104

# Abstract

To address variability of biological samples, we propose probabilistic maximum a-posteriori data adaptive sparse nonnegative least squares (DA-S-NNLS) methodology for untargeted quantification of proportions of metabolites present in $^1H$ nuclear magnetic resonance (NMR) spectra of human urine with an emphasize to type 2 diabetes mellitus (T2DM). Such problem is known to be hard due to severe overlap of the spectra of components present in complex biological mixture such as urine as well as due to biological variability of human urine samples. Overlap is in significant part caused by the narrow frequency bandwidth and one-dimensionality of $^1H$ NMR spectroscopy. Adaptivity of proposed DA-S-NNLS methodology originates from new family of flexible proximal operators used to estimate the sparse vector of proportions. Proposed method is validated on estimation of the proportions of metabolites discriminative for T2DM from 62 $^1H$ NMR spectra of urine of patients in comparison with 62 $^1H$ NMR spectra of urine of control subjects. To implement corresponding NNLS concept the in-house library with 348 pure components $^1H$ NMR spectra, where over 200 associated with T2DM, was built to represent design matrix. Proposed methodology selected 122 metabolites that in statistically significant way discriminate T2DM group, whereas 85 were also found by LASSO type of NNLS, 21 were found by DA-S-NNLS only, and 16 were found by DA-S-NNLS with sample adaptive regularization only. Furthermore, presence of five T2DM-discriminative metabolites was proven by independent analytical determination using HPLC-MS/MS spectrometry. Data, library and MATLAB code of proposed DA-S-NNLS algorithm are available at: https://github.com/ikopriva/DA-S-NNLS.

# INTRODUCTION

Metabolomics refers to branch of "omics" science concerned with qualitative and quantitative analysis of small-molecule metabolites, MW<1000 Da, that cells and organisms generate as response to pathophysiological stimuli, giving it an advantage as a disease diagnostic tool.[1-6] That also makes metabolome (the sum of all metabolites in an organism) particularly useful in identification of biomarkers.[7,8] Due to its quantitative non-destructive character and time efficiency, nuclear magnetic resonance (NMR) spectroscopy is extensively used for metabolic profiling of biofluids such as plasma,[9] urine,[5,10] or cerebral spinal fluid.[8,11] However, the narrow frequency bandwidth and one-dimensionality of $^1H$ NMR spectroscopy causes overlapping of the many resonances of metabolites present in the mixtures. That represents a fundamental obstacle to chemometrics methods in identification of metabolites present in complex biofluids such as urine.[3,12-18] The common approach to this problem is to fit $^1H$ NMR amplitude mixture spectra with a sum of model spectra known or expected to be present in a mixture.[11,12,13,15,19] However, as emphasized in ref. 5, such approach presumes that amplitude NMR mixture spectra are a sum of amplitude NMR spectra of the metabolites present in the mixture. That has been shown in ref. 20 to be correct only when the spectra of metabolites do not overlap. In the case of $^1H$ NMR spectra of complex biological fluids such as urine such assumption is not realistic. The reason is 458 metabolites identified in urine[2] out of 4240 urine metabolites catalogued in the Human Metabolome Database.[21] That is why mentioned fitting approach is used for targeted metabolic profiling of the cerebrospinal fluid,[11] but it is not preferred for metabolic profiling of urine. In response to described problem, ref. 5 proposed sparse nonnegative least squares (S-NNLS) approach to estimate proportions, as opposed to concentrations, of metabolites present in a $^1H$ NMR mixture spectrum of urine. Thereby, in-house library comprised of 210 $^1H$ NMR pure components spectra, with approximately 70 of them related to type 2 diabetes mellitus (T2DM), was built to serve as a design matrix in corresponding S-NNLS problem. However, the S-NNLS problem in ref. 5 was constrained with the $\ell_1$-norm of nonnegative solution vector representing proportions of metabolites present in the mixture spectra. The $\ell_1$-norm constrained S-NNLS problem is known as LASSO problem.[22] It is solved by off-the shelve algorithms such as the Lawson Hanson (LH) method,[23] the positive modification of the LARS (PLARS) algorithm,[22,24] and the projected quasi-Newton (PQN) algorithm.[25] There are, however, several limitations of $\ell_1$ norm-constrained S-NNLS algorithm that affect quality of estimation of the solution vector: (*i*) $\ell_1$ norm represents convex surrogate of the true measure of sparsity (the $\ell_0$ quasi-norm) and over-penalizes large coefficients of solution vector, see Figure S1 in Supporting Information.[26] That was the reason why in ref. 5 the consensus (intersection) was sought between solutions obtained by the LH, PLARS and PQN S-NNLS algorithms; (*ii*) theoretically most consistent approach to S-NNLS problem is from Bayesian evidence maximization framework.[27,28] Deterministic LASSO optimization problem corresponds to Laplacian prior imposed on solution vector. However, when measurements represent $^1H$ NMR spectra of biological sample such as human urine, the true but unknown prior distribution may vary on subject-to-subject basis; (*iii*) $\ell_p$-norm alternatives to $\ell_1$-norm in the range $0 \leq p < 1$ (which is necessary for sparsity of solution vector) have closed-form solutions for corresponding proximal operators (they are necessary in implementation of optimization algorithms, see Algorithm S1 and Algorithm S2 in Supporting Information) only for $p \in \{0, 1/2, 2/3\}$.[29,30,31] Hence, corresponding S-NLLS algorithms are not data-adaptive, i.e., they cannot address sample variability issue.

To address abovementioned issues, we propose maximum a-posteriori data-adaptive sparse NNLS (DA-S-NNLS) approach to untargeted metabolic profiling of $^1H$ NMR spectra of human urine. Data (sample) adaptivity is achieved by using parametric form of the surrogate function of $\ell_0$ quasi-norm to model arbitrary $\ell_p$-norm in the range $0 \leq p \leq 1$. We provide numerical solution for corresponding proximal operator that is necessary to implement DA-S-NNLS algorithm. We designed 22 different scenarios for penalty function covering arbitrary, but unknown, sparse probabilistic priors on solution vector, see Supporting Information for detailed description. To achieve an additional level of adaptability to variations of biological samples we tuned regularization constant in DA-S-NNLS problem, in addition to the fixed value, in sample dependent way. To validate theoretical consistency of proposed DA-S-NNLS approach we further extended the in-house library containing $^1H$ NMR spectra of 210 pure components, presented in ref. 5, to 348 $^1H$ NMR pure components spectra. Thereby, additional 138 pure components are urine associated and expected to be present in the urine of subjects with T2DM. The proposed DA-S-NNLS was validated on 62 $^1H$ NMR mixture spectra of urine of subjects with T2DM and 62 $^1H$ NMR mixture spectra of control subjects with the following contributions: (*i*) the total fit using new library with 348 pure components amounts to 14.55%±5.92% for T2DM group, and 11.01%±3.50% for control group. The total fit achieved by PQN S-NNLS algorithm on old library with 210 pure components amounts to 12.50%±5.40% for T2DM group, and 8.43%±3.20% for control group. That confirms theoretical soundness of DA-S-NNLS approach to metabolic profiling. According to Wilcoxon rank sum test almost all of 22 scenarios of DA-S-NNLS algorithm yield statistically significant improvements of total fit in comparison with total fit achieved by PQN S-NNLS algorithm using old library, see Tables S2 and S3 in Supporting Information; (*ii*) intersection of metabolites found by LH, PLARS and PQN S-NNLS algorithms to discriminate T2DM group from control group in statistically significant way yields 86 metabolites using new library with 348 pure components in comparison with 63 metabolites using old library with 210 pure components. It confirms that many of 138 new pure components are discriminative for T2DM; (*iii*) DA-S-NNLS algorithm with sample-adapted regularization constant using new library with 348 pure components found 83 metabolites that discriminate T2DM group in statistically significant way and intersect with the list obtained by intersection of LH-PLARS-PQN S-NLLS algorithms, see Table S5 in Supporting Information. DA-S-NNLS algorithm with fixed regularization constant found 85 metabolites that intersect with the list obtained by intersection of LH-PLARS-PQN S-NLLS algorithms, see Table S30 in Supporting Information; (*iv*) In addition to overlap with LH-PLARS-PQN S-NNLS algorithms, DA-S-NNLS algorithm with fixed regularization constant found additional 21 metabolites which in statistically significant way discriminate T2DM group from control group, see Table S32 in Supporting Information. These metabolites were also found by DA-S-NNLS algorithms with sample-adaptive regularization constant, see Tables S7 to S29 in Supporting Information; (*v*) DA-S-NNLS algorithm with sample-adaptive regularization constant found unique 16 metabolites which in statistically significant way discriminate T2DM group from control group, see Table S33 in Supporting Information. Metabolites L-valine, 3-ureidopropionic acid, serotonin, carnosine and L-allo-Isoleucine are confirmed by HPLC-MS/MS independent analytical determination. Thiamine, hippuric acid and 2,5-dihydroxybenzonic acid were also confirmed by HPLC-MS/MS independent analytical determination in our previous work in ref. 5.

# THEORY

**Notation and linear mixture model of multicomponent $^1H$ NMR spectra**. The matrix $\mathbf{Y} \in \mathbb{R}^{T \times N} := \left\{ \mathbf{y}_n \in \mathbb{R}^{T \times 1} \right\}_{n=1}^{N}$ contains measurements (samples) as column vectors representing real parts of $^1H$ NMR complex spectra of urine samples at $T$ frequencies. $\mathbf{A} \in \mathbb{R}^{T \times M}$ represents library (design matrix in corresponding S-NLLS problem) with column vectors representing real parts of

$^1H$ NMR complex spectra of $M$ pure components at $T$ frequencies. $\mathbf{X} \in \mathbb{R}_{0+}^{M \times N} := \left\{ \mathbf{x}_n \in \mathbb{R}_{0+}^{M \times 1} \right\}_{n=1}^{N}$ is matrix with column vectors representing nonnegative proportions of $M$ metabolites contained in corresponding measurements. Due to linearity of $^1H$ NMR spectroscopy measured signal $\mathbf{y}$ is linear combination of the pure components (metabolites) $^1H$ NMR signals.[5] Thus, in the absence of additive noise the model in the Fourier domain reads out as:[2]

$$\mathbf{y} = \mathbf{A}\mathbf{x} \tag{1}$$

with $\mathbf{y}$, $\mathbf{A}$ and $\mathbf{x}$ described above. It is important to emphasize that in $^1H$ NMR spectroscopy linear model (1) holds when pure components used to build the library $\mathbf{A}$ and mixture spectra of urine $\mathbf{y}$ are recorded under the same conditions.[5] Otherwise, peak shifts will occur and the model is not valid. It is also important to emphasize that content of the library $\mathbf{A}$, determines which metabolites will be identified from the urine sample $\mathbf{y}$. That is why we invested additional effort to upgrade the library from 210 to 348 pure components with an emphasize to components discriminative for T2DM.

**Maximum a-posteriori approach to data adaptive sparse NNLS**. By adding additive zero mean Gaussian noise to model (1), estimation of proportions vector $\mathbf{x}$ can be obtained as solution of S-NNLS problem:

$$\hat{\mathbf{x}} = \underset{\mathbf{x} \geq \mathbf{0}}{\arg\min} \, \tfrac{1}{2} \left\| \mathbf{y} - \mathbf{A}\mathbf{x} \right\|_2^2 + \alpha f\left(\mathbf{x}\right) \tag{2}$$

In equation (2), $f(\mathbf{x})$ represents penalty function imposing sparseness constraint on $\mathbf{x}$. Different choices lead to different algorithms for S-NNLS.[22-25,27,28,32-35] The most consistent theoretical approach to S-NNLS problem is from Bayesian evidence maximization framework:[27, 28]

$$\begin{aligned} \hat{\mathbf{x}} &= \underset{\mathbf{x}}{\arg\max}\; p\left(\mathbf{x}|\mathbf{y}\right) = \underset{\mathbf{x}}{\arg\max}\; p\left(\mathbf{y}|\mathbf{x}\right) p\left(\mathbf{x}\right) \\ &= \underset{\mathbf{x}}{\arg\max}\left[\log p\left(\mathbf{y}|\mathbf{x}\right) + \log p\left(\mathbf{x}\right)\right] \end{aligned} \tag{3}$$

where $p\left(\mathbf{x}|\mathbf{y}\right)$ is the posterior, $p\left(\mathbf{y}|\mathbf{x}\right)$ is the likelihood related to data fidelity term and $p(\mathbf{x})$ is prior distribution that reflects our statistical knowledge on the solution vector $\mathbf{x}$. Under Gaussian noise assumption and separable prior distribution $p\left(\mathbf{x}\right) = \prod_{m=1}^{M} p\left(x_m\right)$, implying that random variables $\left\{x_m\right\}_{m=1}^{M}$ are statistically independent, the maximum a-posteriori (MAP) estimate is obtained as solution of the optimization problem:

$$\hat{\mathbf{x}} = \underset{\mathbf{x} \geq \mathbf{0}}{\arg\min}\, \tfrac{1}{2}\left\|\mathbf{y} - \mathbf{A}\mathbf{x}\right\|_2^2 + \alpha \sum_{m=1}^{M} f\left(x_m\right) \tag{4}$$

where $f(x) = -log\ p(x)$, and $\alpha > 0$ represents regularization constant. The choice $f\left(\mathbf{x}\right) = \left\|\mathbf{x}\right\|_1$ is obtained by enforcing Laplacian prior $p\left(x\right) = \tfrac{1}{2}\exp\left(-\left|x\right|\right)$ in (4) which reproduces LASSO optimization problem.[5] In untargeted metabolic profiling problem $\mathbf{x}$ represents proportions of metabolites present in $^1H$ NMR spectra of human urine.[5] Therefore, the exact prior $p(\mathbf{x})$ is unknown. The meaningful approach is to select a family of super-gaussian priors and using MAP approach (3)/(4) to formulate corresponding deterministic optimization problems. However, for some selected priors corresponding penalty functions $f\left(x\right) = -\log p(x)$, and especially proximal operators (they are necessary to implement optimization algorithm that corresponds to (4)) may not be easy to calculate in a closed-form. On the other side, the sparsity induced penalty functions should correspond with $\ell_p$-norms, $0 \leq p \leq 1$, where with the slight abuse of notation we also included $\ell_0$ quasi-norm. This represents motivation to formulate data-adaptive S-NNLS problem:

$$\min_{\mathbf{x} \geq \mathbf{0}} \frac{1}{2}\left\|\mathbf{y} - \mathbf{A}\mathbf{x}\right\|_2^2 + \alpha f_{\sigma,n}\left(\mathbf{x}\right) \tag{5}$$

where we propose the following surrogate function for the $\ell_0$ quasi-norm:

$$f_{\sigma,n}(x) = 1 - \mathrm{e}^{-\sigma|x|^n} \; n \geq 1, \sigma > 0. \tag{6}$$

For $n=1$, function (1) was proposed in [4], surrogate function no. 3, as a weakly convex surrogate for the $\ell_0$ quasi-norm. Different than S-NNLS algorithms,[22-25,27,28, 32-35] the DA-S-NNLS method (5) imposes sparsity constraint on $\mathbf{x}$, in a form of (6) which is data-adaptive through selection of parameters $\sigma$ and $n$. The key problem in development of optimization algorithm for (5) is computation of proximal mapping operator:

$$prox_{f_{\sigma,n}}^{\alpha}(\mathbf{x}) = \underset{\mathbf{u}}{\arg\min} \left( \alpha f_{\sigma,n}(\mathbf{u}) + \frac{1}{2} \left\| \mathbf{u} - \mathbf{x} \right\|^2 \right). \tag{7}$$

For $n=1$ analytical solution was derived in ref. 37, and for $n \neq 1$ numerical method was derived in ref. 38. The complete implementation of corresponding optimization problem for DA-S-NNLS algorithm is presented in details and summarized in Algorithm S2 in Supporting Information. In Supporting Information, we also provide detailed description of 22 scenarios used to implement $f_{\sigma,n}(x)$ in (5). We illustrate in Figure 1 proximal operators (right) for selected values of $\sigma$ and $n$ that match some theoretical prior distributions $p(x)$ (left) and demonstrate adaptivity to potential variability of biological samples. Illustrated scenarios 11 to 14 could be appropriate for suppression of entries of solution vector with distributions ranging from normal to Cauchy. Scenario 15 could be appropriate for highly sparse (spiky) distribution such as the Laplace distribution. Scenario 16 could be appropriate for less sparse (spiky) distribution such as the Cauchy distribution.

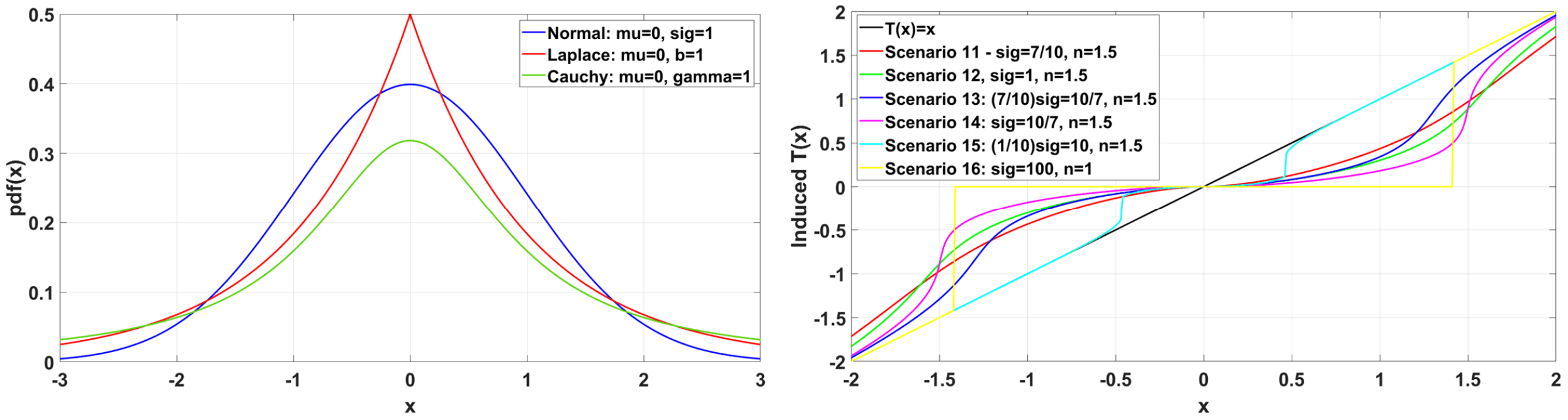

**Figure 1**. (Left) Probability density functions, $p(x)$, of normal, Laplace and Cauchy distributions in respective order: $p(x)=\frac{1}{\sigma\sqrt{2\pi}}\exp\left(-\frac{(x-\mu)^2}{2\sigma^2}\right)$ with $\mu=0$ and $\sigma=1$; $p(x)=\frac{1}{2b}\exp\left(-\frac{|x-\mu|}{b}\right)$ $\mu=0$ and $b=1$; and $p(x)=\frac{1}{\pi\gamma}\left(\frac{\gamma^2}{(x-\mu)^2+\gamma^2}\right)$ with $\mu=0$ and $\gamma=1$. (Right) Scenarios 11 to 16 refer respectively to $\ell_0$-surrogate functions $f_{\frac{7}{10},1.5}(x)$ , $f_{1,1.5}(x)$, $\frac{7}{10}f_{\frac{10}{7},1.5}(x)$, $f_{\frac{10}{7},1.5}(x)$, $\frac{1}{10}f_{10,1.5}(x)$ and $f_{100,1}(x)$. $T(x)=prox_{f_{\sigma,n}}^{\alpha}(x)$ represents corresponding proximal operators for $\alpha=1$.

Regularization constant $\alpha$ in DA-S-NNLS problem (5) can be tuned such that: (*i*) it is fixed for all the samples $\{\mathbf{y}_n\}_{n=1}^{N}$; (*ii*) it is sample adaptable, i.e., $\alpha = const.\times|\mathbf{y}_n|_2$ and $\mathbf{y}_n \leftarrow \mathbf{y}_n/\|\mathbf{y}_n\|_2$. The last option yields selection of some sample-specific metabolites that discriminate T2DM group from control group, see Table 3 and Tables S8 to S29 in Supporting Information.

## EXPERIMENTAL SECTION

We expanded the in-house library comprised of $^1H$ NMR spectra of 210 pure components to the library with 348 pure components. The new 138 pure components, in addition to approximately 120 pure components form the old library, are related to urine, whereas around 200 of them to the urine of patients with T2DM. The library content is presented in Table S1 of the Supporting Information. The DA-S-NNLS methods for estimations of proportions were applied to $^1H$ NMR spectra of urine obtained from 62 patients with T2DM and to $^1H$ NMR spectra of urine collected from 62 healthy controls. The same cohort was used in our previous study reported in ref. 5. All the experiments were executed on a PC running under a 64-bits Windows 10 operating system with 256 GB of RAM using Intel Xeon CPU E5-2650 v4 2 processors and operating with a clock speed of 2.2 GHz. HPLC-MS/MS analysis was used to the identify five metabolites in urine samples of diabetic patients (details are provided in the Supporting Information file).

## RESULTS

**Selection of metabolites discriminative for T2DM group and metabolites discriminative for control group**. Let $\mathbf{P}_d \in \mathbb{R}_{0+}^{M \times N_d}$ and $\mathbf{P}_c \in \mathbb{R}_{0+}^{M \times N_c}$ be proportions normalized to unit $\ell_1$-norm representing T2DM and control groups respectively. Proportions are estimated by DA-S-NNLS algorithm for selected scenario and type of regularization constant using Algorithm S2 in Supporting Information. $N_d$ and $N_c$ represent number of urine samples collected respectively in T2DM group and control group. In our study $N_d=N_c=N=62$. To select metabolites that discriminate T2DM group from control group and vice versa, we use Wilcoxon rank sum test at 95% confidence level. Let $\mathbf{R}_d \in \mathbb{R}_{0+}^{M_d \times N}$ and $\mathbf{R}_c \in \mathbb{R}_{0+}^{M_c \times N}$ be proportions of metabolites that statistically significantly discriminate T2DM group from control group and vice versa, whereas $M_d \leq M$ and $M_c \leq M$. The selection procedure is presented in Algorithm 1 bellow.

**Algorithm 1**. Selection of statistically significant discriminative metabolites for T2DM and control group.

$i_diab=0$; $i_cont=0$.
**for** $m=1:M$
   $[p, h]$ = `ranksum`$(\mathbf{P}_d(m,:), \mathbf{P}_c(m,:))$
   **if** $h == 1$
      **if** `mean`$(\mathbf{P}_d(m,:))$ $>$ `mean`$(\mathbf{P}_c(m,:))$
         $i_diab=i_diab+1$
         $\mathbf{R}_d(i_diab,:)=\mathbf{P}_d(m,:)$
         $p_diab(i_diab)=p$
         $ind_diab(i_diab)=m$
      **else**
         $i_cont=i_cont+1$
         $\mathbf{R}_c(i_cont,:)=\mathbf{P}_c(m,:)$
         $p_cont(i_cont)=p$
         $ind_cont(i_cont)=m$
      **end**
   **end**
**end**

After Algorithm1 is executed, we performed Benjamini-Hochberg correction, ref. 39, of obtained $p$-values stored in $p_diab$ and $p_cont$ with false discovery rate (FDR) set to 0.05.

**Validation of theoretical soundness of DA-S-NNLS approach to untargeted metabolic profiling of urine.** We consider two criteria that have to be satisfied in order to confirm theoretical soundness of DA-S-NNLS approach to untargeted metabolic profiling: (*i*) T2DM discriminative metabolites selected by any scenario of the DA-S-NNLS algorithm must contain hippuric acid, thiamine and 2,5-dihydroxybenzonic acid, because their presence in $^1H$ NMR spectra of urine of T2DM subjects was confirmed by independent HPLC-MS/MS method.[5] As can be seen in Table S2 that is indeed the case; (*ii*) T2DM discriminative metabolites selected by any scenario of the DA-S-NNLS algorithm using new library with 348 pure components must increase the value of total fit when compared with the total fits obtained by LH, LARS and PQN S-NNLS algorithms on the old version of the library with 210 pure components. The total fit should also increase for control group. As can be seen in Tables S2 and S3 that is indeed the case. The same is true for PLARS S-NNLS and PQN S-NNLS algorithms. As can be seen in Table S4, which shows results of paired *rank sum* test of statistical significance with confidence level 0.95 between total fits achieved by DA-S-NNLS algorithms on new library with 348 components and total fits achieved by PQN S-NNLS algorithm on old library with 210 components for T2DM and control group, total fits achieved by DA-S-NNLS algorithms are virtually better for all 22 scenarios and for two versions of tuned regularization constant $\alpha$, see Figure 2. The total fit should also increase when LH, PLARS and PQN versions of the S-NNLS algorithm are applied with the new library of 348 pure components. As can be seen in Table S3 that is indeed the case. Expected increase in total fit is grounded in fact that new library was mostly expanded with the pure components (metabolites) known to be contained in human urine and related to T2DM. PQN S-NNLS using old library achieved total fits for T2DM and control groups in the amounts of 12.50% ± 5.40% and 8.43% ± 3.20%, and on new library in the amounts of 14.61% ± 5.99% and 11.10% ± 3.56%. The highest values achieved by DA-S-NNLS algorithm are 14.55% ± 5.92% and 11.01% ± 3.50%, but other results are very close, see Table S2. Although it is desirable to achieve significantly higher values for both T2DM and control groups that is unrealistic with the library of 348 metabolites with over 200 of them expected to be related to T2DM. The reason is that 4240 known urine metabolites are identified in the human metabolome database.[21] While not all of them are present in $^1H$ NMR spectra of recorded urine samples, their number is certainly significantly bigger than the content of the current library. Furthermore, spectra of T2DM urine samples also contain many metabolites which are not T2DM related. As an example, it is emphasized in ref. 21 that 1424 out of 4240 metabolites identified in urine have literature associations to a diverse set of human conditions. Thus, fitting experimental spectra with T2DM-discriminative metabolites discovered by DA-S-NNLS algorithms cannot yield large percentage of total fit. Likewise, fitting experimental spectra with metabolites discriminative for control group cannot also yield large percentage of total fit. The reason is that in the library of 348 pure components spectra over 200 of them are T2DM related. Thus, the remaining number cannot yield high percentage of total fit for control group. Nevertheless, achieved results provide experimental confirmation of theoretical soundness of proposed DA-S-NNLS approach to untargeted metabolic profiling of human urine.

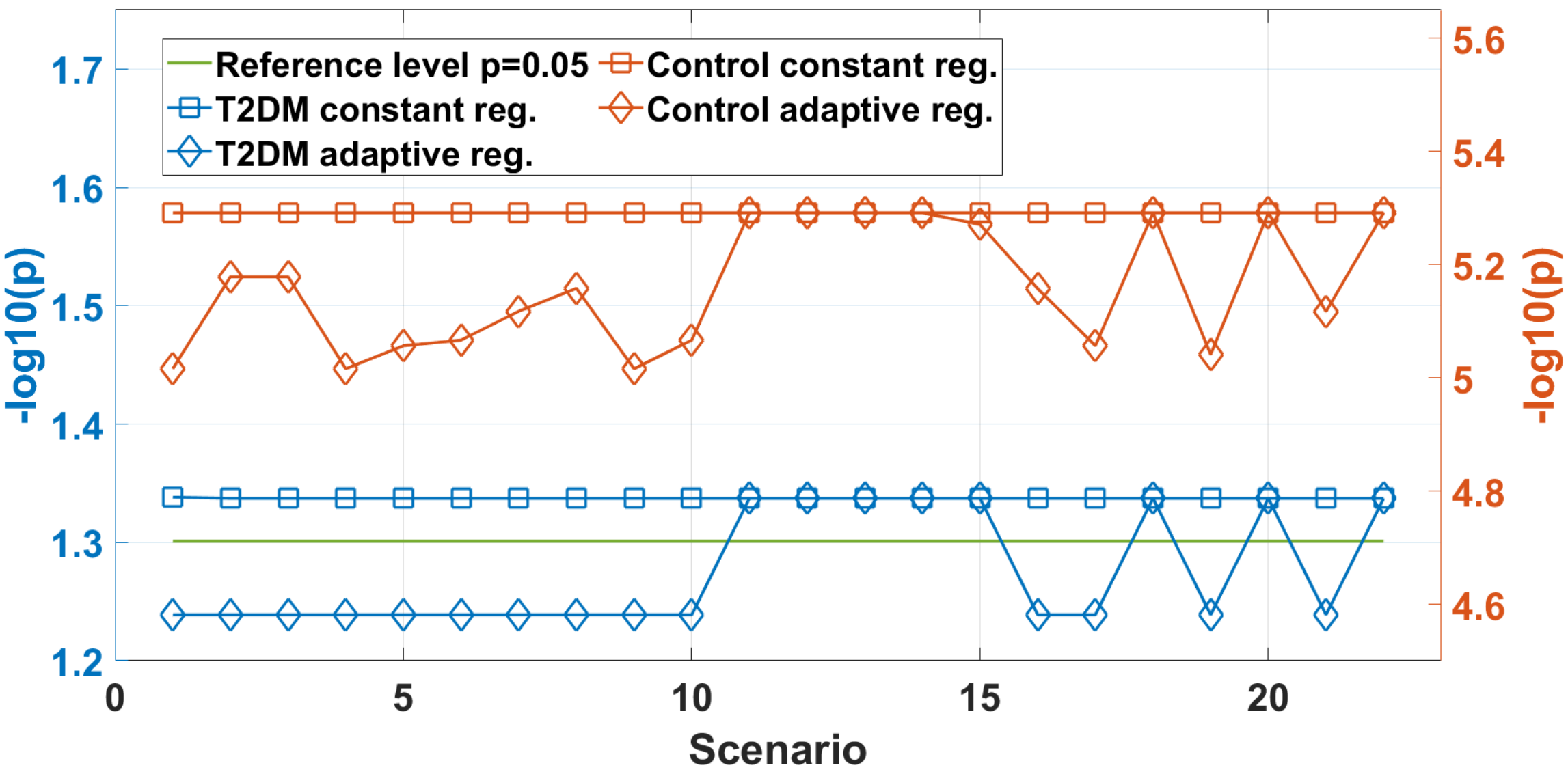

**Figure 2**. Negative logarithm of *p*-value obtained by *rank sum* test of statistical significance with confidence level 0.95 (the higher the better). Test was applied on total fits achieved by DA-S-NNLS algorithm with 22 scenarios and two versions of tuned regularization constant $\alpha$ using new library with 348 pure components spectra. The reference levels were total fits achieved by the PQN S-NNLS algorithm using old library with 210 pure components spectra.

**Validation of increased accuracy of DA-S-NNLS approach to untargeted metabolic profiling of urine**. As explained before, S-NNLS algorithms with fixed sparseness constraint in (2) are not adaptable to biological variability of samples of human urine. Constraint based on $\ell_1$-norm is not accurate measure of sparsity which causes corresponding S-NNLS algorithms such as LH, LARS and PQN to yield solution vector with over-estimated number of metabolites discriminative for T2DM or control group. That was the reason why in ref. 5 the consensus (intersection) was sought between solutions obtained by the LH, PLARS and PQN S-NNLS algorithms. That represented motivation to derive DA-S-NNLS algorithms that with 22 scenarios cover the interval of $\ell_p$-norm sparseness constraint with $0 \leq p \leq 1$. It is expected from these scenarios individually and consensually to demonstrate increased accuracy in comparison with LH-, PLARS- and PQN S-NNLS algorithms. As shown in Figure 3, LH-, LARS- and PQN S-NNLS algorithms exhibit poor level of specificity. They identified in respective order 201, 192 and 277 T2DM-discriminative metabolites, and 147, 156 and 71 control-discriminative metabolites. For example, the PQN S-NNLS algorithm found zero metabolites to be neutral. On the other side, DA-S-NNLS algorithm with fixed $\alpha$ identified between 108 and 114 T2DM-discriminative metabolites, and 95 control-discriminative metabolites. DA-S-NNLS algorithm with sample-adaptive $\alpha$ identified between 106 and 114 T2DM-discriminative metabolites, and between 88 and 96 control-discriminative metabolites. As presented in Table S2, DA-S-NNLS algorithm with fixed $\alpha$ achieved total fit for T2DM group in the amount of 14.55% ± 5.92% and for control group in the amount of 11.01% ± 3.50%. Corresponding results for PQN S-NNLS algorithm are 14.61% ± 5.99% and 11.10% ± 3.56%. DA-S-NNLS algorithm provided the same quality of explanation of experimental spectra with 108 metabolites for T2DM group and 95 metabolites for control group, to be compared with 277 metabolites for T2DM group and 71 metabolites for control group in case of PQN S-NNLS algorithm. Results for sample-adaptive $\alpha$ are very similar. Thus, specificity of PQN S-NNLS algorithm is poor in comparison with DA-S-NNLS algorithm. These findings confirm increased accuracy of DA-S-NNLS approach to untargeted metabolic profiling of human urine when compared with $\ell_1$-norm constrained S-NNLS algorithms.

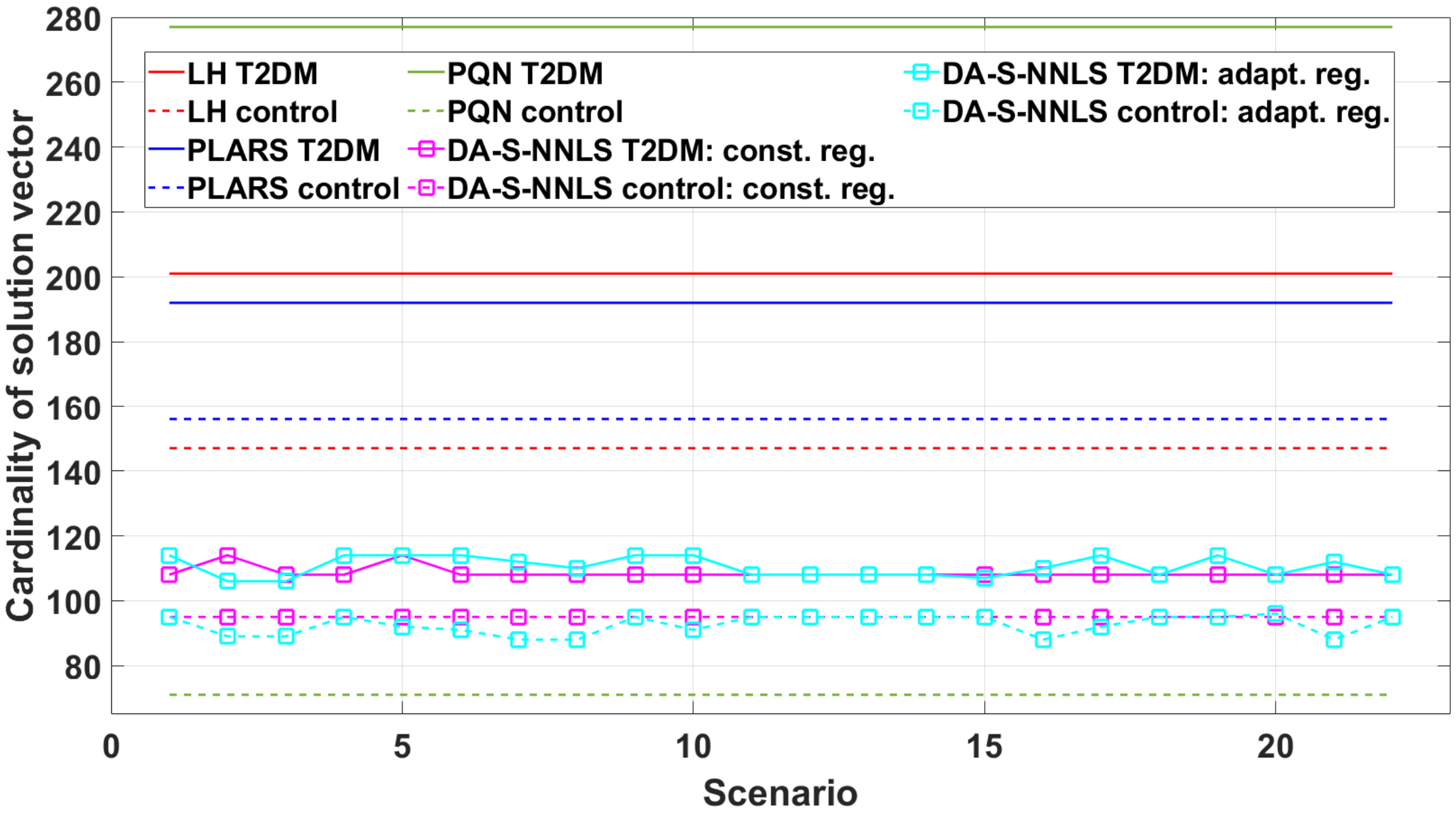

**Figure 3**. Cardinality of solution vector (number of discriminative metabolites) for T2DM and control groups estimated by DA-S-NNLS algorithm with 22 scenarios and two versions of regularization constant $\alpha$ in comparison with $\ell_1$-norm constrained LH-, LARS- and PQN S-NHNLS algorithms.

**DA-S-NNLS Based Estimation of Proportions from a $^1H$ NMR Spectra of Urine of T2DM subjects**. Proposed DA-S-NNLS approach to untargeted metabolic profiling of human urine using in-house library with 348 pure components $^1H$ NMR spectra led us to the list of 85 metabolites that in a statistically significant way discriminate T2DM group against control group. The list is obtained as intersection with LH-, PLARS-, and PQN S-NNLS algorithms (see Table 1 and Table S30 in Supporting Information). Table 2 (Table S32 in Supporting Information) presents list of additional 21 metabolites identified by DA-S-NNLS algorithms with either fixed or sample-adaptive regularization constant $\alpha$ that are not contained in Table 1, i.e., they are only identified by the family of DA-S-NNLS algorithms. Table 3 (Table S33 in Supporting Information) presents list of 16 metabolites identified only by DA-S-NNLS algorithms with sample-adaptive regularization constant $\alpha$.

**Table 1**. List of pure components (metabolites) that in a statistically significant way discriminate T2DM from control group. Reported $p$-values and proportions are based on estimations obtained by consensus of DA-S-NNLS algorithm with 22 scenarios and fixed $\alpha$ and intersected by consensus between LH-, LARS- and PQN S-NNLS algorithms. $p$-values were corrected according to the Benjamini-Hochberg test with FDR=0.05. [xx] indicates reference confirming corresponding metabolite. [*] indicates confirmation by HPLC-MS/MS based independent analytical determination.

| pure component | p-value | proportion [%] mean±std |
| --- | --- | --- |
| 1,2-propandiol | $1.09\times10^{-5}$ | 0.03±0.08 |
| 1,3-dihydroxyacetone | $5.10\times10^{-5}$ | 0.05±0.11 |
| 1-methyladenosine | $9.89\times10^{-6}$ | 0.32±0.84 |
| 2’-deoxyadenosine-5-monophosphate | $6.54\times10^{-7}$ | 0.20±0.64 |
| 2’-deoxyinosine | $6.09\times10^{-5}$ | 2.24±4.53 |
| 2’-deoxyuridine | $1.36\times10^{-6}$ | 0.74±1.86 |
| 2,3,4,6-tetramethyl-D-glucose | $5.52\times10^{-3}$ | 2.59±6.06 |
| 2,5-diaminopimelic acid | $2.92\times10^{-5}$ | 0.33±0.56 |
| 2,5-dihydroxybenzoic acid[62,*] | $1.50\times10^{-4}$ | 0.10±0.24 |
| 2’-Deoxyguanosine-5’-monophosphate | $6.41\times10^{-3}$ | 0.16±0.36 |
| 2-furoic acid | $8.89\times10^{-5}$ | 0.06±0.18 |
| 2-ocetonic acid | $6.52\times10^{-5}$ | 0.09±0.26 |
| 2-oxogularic acid | $3.32\times10^{-6}$ | 0.22±0.89 |

| pure component | p-value | proportion [%] mean±std |
| --- | --- | --- |
| isoferulic acid (P) | $5.41\times10^{-5}$ | 0.13±0.37 |
| L-allo-Isoleucine[48,*] | $1.05\times10^{-4}$ | 0.04±0.08 |
| L-cysteic acid[56] | $1.50\times10^{-2}$ | 0.11±0.26 |
| L-homocitruline | $4.55\times10^{-2}$ | 0.04±0.27 |
| Leu-Trp | $5.72\times10^{-4}$ | 0.28±0.73 |
| methylamine[4,53] | $9.64\times10^{-3}$ | 0.01±0.01 |
| N-eta-acetyl-L-lysine | $1.48\times10^{-6}$ | 0.28±0.58 |
| N-Acetylneuraminic acid[4] | $7.25\times10^{-5}$ | 0.25±0.65 |
| N-acetyl cysteine | $6.12\times10^{-6}$ | 0.12±0.19 |
| NADH disodium salt | $1.79\times10^{-3}$ | 0.01±0.05 |
| NADH monosodium salt | $6.78\times10^{-4}$ | 0.81±1.74 |
| NADPH | $3.95\times10^{-5}$ | 0.50±1.54 |
| nicotin uric acid | $6.89\times10^{-4}$ | 0.19±0.35 |
| pyruvic acid[4,51,52] | $3.19\times10^{-6}$ | 0.06±0.10 |
| S-metyl-L-cysteine | $6.08\times10^{-4}$ | 0.09±0.51 |
| Z-Ser-OH | $2.15\times10^{-3}$ | 0.28±0.86 |
| Z-prolyl-phenylalanine | $1.62\times10^{-5}$ | 0.47±0.96 |
| 3,4 dihydroxybenzonic acid[62] | $8.99 \times 10^{-8}$ | 0.01±0.02 |
| 3-aminoisobutyric acid | $2.70 \times 10^{-5}$ | 0.95±2.68 |
| 3-hydroxy-5-methoxymandelic acid | $1.91 \times 10^{-3}$ | 0.14±0.26 |
| 3-methylsalicylic acid | $1.67 \times 10^{-5}$ | 0.09±0.19 |
| 3-methylxanthine | $1.55 \times 10^{-3}$ | 0.89±2.10 |
| 3-phenylpropionic acid | $1.98 \times 10^{-3}$ | 0.11±0.38 |
| 4-acetamidobutanoic acid | $1.70 \times 10^{-3}$ | 1.06±2.62 |
| 4-aminohippuric acid[4] | $2.46 \times 10^{-2}$ | 0.05±0.30 |
| 4-imidazoleacrylic acid | $1.24 \times 10^{-3}$ | 0.02±0.02 |
| 4-methyl-2-oxovaleric-acid | $2.60 \times 10^{-5}$ | 0.07±0.11 |
| 5-Hydroxylysine | $2.48 \times 10^{-6}$ | 0.95±2.15 |
| acetophenon | $7.28 \times 10^{-3}$ | 0.40±2.12 |
| asparagine[42] | $1.34 \times 10^{-2}$ | 0.04±0.17 |
| aspartic acid[42] | $2.82 \times 10^{-2}$ | 0.11±0.50 |
| cysthatione | $1.63 \times 10^{-2}$ | 0.03±0.12 |
| D-arabinose | $3.56 \times 10^{-5}$ | 0.10±0.24 |
| D-galactose[4,45] | $1.34 \times 10^{-2}$ | 0.21±1.29 |
| D-glucose[4,43,45] | $3.97 \times 10^{-3}$ | 0.06±0.22 |
| D-mannose[43] | $1.09 \times 10^{-2}$ | 0.06±0.26 |
| Dopamine | $3.52 \times 10^{-6}$ | 0.12±0.25 |
| fumaric acid[4,45] | $1.57 \times 10^{-2}$ | 0.08±0.22 |
| glycine[4, 41,40,45] | $2.45 \times 10^{-6}$ | 0.02±0.04 |
| homocysteine | $9.40 \times 10^{-7}$ | 0.13±0.39 |
| Z-valyl-glycyl-glycine | $1.26 \times 10^{-3}$ | 0.22±0.93 |
| adipic acid[4] | $6.22 \times 10^{-4}$ | 0.03±0.09 |
| alantoin[4, 43] | $9.25 \times 10^{-5}$ | 0.02±0.09 |
| aloxan | $8.23 \times 10^{-5}$ | 0.13±0.34 |
| beta alanine[4, 42,53] | $3.93 \times 10^{-4}$ | 0.16±0.61 |
| beta fructose | $3.32 \times 10^{-4}$ | 0.16±0.43 |
| betaine[4, 43] | $1.80 \times 10^{-4}$ | 0.60±1.96 |
| biotin | $4.67 \times 10^{-2}$ | 0.03±0.13 |
| caprylic acid | $1.16 \times 10^{-3}$ | 0.10±0.34 |
| carnitine | $3.23 \times 10^{-5}$ | 0.18±0.71 |
| cholic acid | $4.08 \times 10^{-4}$ | 0.22±0.59 |
| cinnamaldehyde | $2.61 \times 10^{-2}$ | 0.39±1.33 |
| ethanol[4] | $3.19 \times 10^{-5}$ | 0.23±0.49 |
| ethionine | $3.80 \times 10^{-4}$ | 0.11±0.24 |
| glucose-1-posphate | $3.98 \times 10^{-7}$ | 0.67±1.40 |
| glutathione | $1.26 \times 10^{-3}$ | 0.03±0.13 |
| glutamine[42] | $6.74 \times 10^{-3}$ | 0.56±1.31 |
| glycogen | $5.57 \times 10^{-5}$ | 0.89±2.17 |
| hexanoic acid | $3.15 \times 10^{-3}$ | 0.01±0.05 |
| hippuric acid[4, 43,45,53]* | $5.69 \times 10^{-9}$ | 0.11±0.26 |
| imidazole | $4.63 \times 10^{-2}$ | 0.08±0.40 |
| isobutyric acid[4] | $1.69 \times 10^{-4}$ | 0.01±0.01 |
| maltose[4] | $4.83 \times 10^{-5}$ | 0.70±0.69 |
| pyridoxine | $4.35 \times 10^{-6}$ | 0.06±0.06 |
| quercetin | $3.86 \times 10^{-5}$ | 0.45±0.45 |
| tartaric acid[4] | $6.80 \times 10^{-5}$ | 0.17±0.17 |
| thiamine* | $5.64 \times 10^{-4}$ | 0.02±0.05 |
| threonine | $2.44 \times 10^{-2}$ | 0.03±0.11 |
| thymine | $2.17 \times 10^{-2}$ | 0.05±0.19 |
| thymol | $5.58 \times 10^{-4}$ | 0.06±0.14 |
| uric acid[42] | $1.83 \times 10^{-7}$ | 1.10±2.65 |
| vanillylmandelic acid[4] | $5.52 \times 10^{-6}$ | 0.22±0.46 |

**Table 2**. List of pure components (metabolites) that in a statistically significant way discriminate T2DM from control group. Reported *p*-values and proportions are based on estimations obtained by consensus of only DA-S-NNLS algorithm with 22 scenarios with either fixed or sample-adaptive regularization constant $\alpha$. *p*-values were corrected according to the Benjamini-Hochberg test with FDR=0.05. [xx] indicates reference confirming corresponding metabolite.

| pure component | p-value | proportion mean [%] mean±std |
|---|---|---|
| 2,3-Dihydroxypropanoic acid | $5.07 \times 10^{-8}$ | 0.04±0.07 |
| 3-hydroxy-3-methylglutaric acid[4] | $1.36 \times 10^{-6}$ | 0.23±0.32 |
| 3-methyladipic acid[4] | $2.50 \times 10^{-6}$ | 0.20±0.34 |
| 3-phenyllactic acid | $5.64 \times 10^{-6}$ | 0.32±0.32 |
| Acetamide | $1.18 \times 10^{-5}$ | 0.05±0.07 |
| Glycocholic acid | $6.69 \times 10^{-5}$ | 0.28±0.44 |
| Isocitric acid[4] | $1.56 \times 10^{-4}$ | 0.02±0.04 |
| L-Methionin-sulfoxid | $1.69 \times 10^{-4}$ | 0.18±0.21 |
| L-pyroglutamate | $2.30 \times 10^{-4}$ | 0.02±0.04 |
| Methylmalonic acid[4] | $2.66 \times 10^{-4}$ | 0.03±0.05 |
| N-acetyl serine | $3.13\times10^{-4}$ | 0.06±0.07 |
| Trigonelline[4] | $9.86\times10^{-4}$ | 0.08±0.15 |
| adenosine[4,45] | $1.76\times10^{-3}$ | 0.62771 |
| formic acid[4] | $4.58\times10^{-3}$ | 0.25±0.34 |
| glutamic acid | $4.96\times10^{-3}$ | 0.47±0.77 |
| histidine | $6.15\times10^{-3}$ | 0.42±0.33 |
| isovaleric acid[4,54] | $7.97\times10^{-3}$ | 1.12±0.86 |
| methanol[4] | $9.04\times10^{-3}$ | 1.02±1.50 |
| pseudouridine[4,55] | $1.18\times10^{-2}$ | 0.05±0.13 |
| urea[4] | $3.37\times10^{-2}$ | 0.10±0.10 |
| vildagliptin | $4.59\times10^{-2}$ | 0.01±0.03 |

**Table 3**. List of pure components (metabolites) that in a statistically significant way discriminate T2DM from control group. Reported *p*-values and proportions are based on estimations obtained by consensus of only DA-S-NNLS algorithm with 22 scenarios with sample-adaptive regularization constant $\alpha$. *p*-values were corrected according to the Benjamini-Hochberg test with FDR=0.05. [xx] indicates reference confirming corresponding metabolite. [*] indicates confirmation by HPLC-MS/MS based independent analytical determination.

| pure component | p-value | proportion mean [%]<br>mean±std |
|---|---|---|
| 1,3-dimethyluric acid[4] | $2.99\times10^{-2}$ | 0.35±0.39 |
| 2-ketobutyric acid[4] | $1.61\times10^{-2}$ | 0.14±0.16 |
| D-glucosamine | $5.82\times10^{-3}$ | 0.99±1.76 |
| D-xylose | $4.21\times10^{-2}$ | 0.85±1.31 |
| Glutaric acid[4,44] | $4.10\times10^{-2}$ | 0.02±0.03 |
| carnosine[4,58]* | $1.31\times10^{-2}$ | 0.91±1.06 |
| methylethylketone | $2.70\times10^{-2}$ | 0.20±0.22 |
| naphtoic acid | $4.86\times10^{-2}$ | 0.74±1.06 |
| serotonine[44]* | $2.17\times10^{-2}$ | 0.02±0.01 |
| 2-hydrohyisobutiric acid[4] | $4.12\times10^{-2}$ | 0.002±0.005 |
| Galactaric acid | $4.42\times10^{-2}$ | 0.01±0.01 |
| 3-ureidopropionic acid* | $1.52\times10^{-2}$ | 0.04±0.06 |
| Valine[44]* | $3.81\times10^{-2}$ | 0.003±0.01 |
| cinnamic acid[4] | $3.24\times10^{-2}$ | 0.24±0.60 |
| triethanolamine | $4.98\times10^{-2}$ | 0.24±0.38 |
| butyric acid[4] | $4.85\times10^{-2}$ | 1.64±2.67 |

## DISCUSSION

Urine contains numerous metabolic breakdown products that characterize systemic metabolic alterations associated with phases of diabetes progression, including insulin resistance, pre-diabetes, and finally T2DM. Our in-house-library-based DA-S-NNLS approach to untargeted metabolic profiling of urine identified 122 components that statistically discriminate T2DM from the control group (Tables 1 to 3). Moreover, five selected metabolites, L-valine (VAL), 3-ureidopropionic acid (UPA), serotonin (SER), carnosine (CAR), and L-allo-Isoleucine (AILE) were confirmed in urine samples of diabetic patients by an independent HPLC-MS/MS analytical approach (Table S34, Figures S7 to S12 and related description in Supporting Information). These findings support the analytical relevance of the proposed profiling strategy and highlight several metabolic alterations potentially associated with T2DM. We further discuss some other diabetes-characterizing metabolites based on relevant findings from the published literature.

Insulin resistance and β-cell dysfunction impair cellular glucose uptake and carbohydrate catabolism, forcing catabolism of proteins and lipids for energy production, supporting their link with glucose metabolism. Through transamination and subsequent metabolic reactions, amino acids generate corresponding α-ketoacids that can enter central metabolic pathways, including the tricarboxylic acid (TCA) cycle and gluconeogenesis. Alterations in amino acid synthesis, degradation, and turnover contribute to insulin resistance and T2DM, making amino acids important biomarkers. Among these, branched-chain amino acids (BCAA; valine, leucine, and isoleucine) and aromatic amino acids (tyrosine, phenylalanine, and tryptophan) play particularly important roles. The prospective roles of BCAA and aromatic amino acids were investigated in a Finnish cohort study, which identified these amino acids as early predictors of insulin resistance in young adults after six years of follow-up.[46] Ref. 47, using UPLC-MS/MS, revealed altered amino acid metabolic profiles in plasma, urine, and saliva in diabetic patients with diabetic kidney disease (DKD, $N$=30) compared with T2DM patients without DKD ($N$=30) and healthy controls ($N$=30). Decreased urinary levels of valine were observed in the DKD group compared to the other two groups, suggesting alterations in valine metabolism during nephropathy. This finding may explain differences in urinary valine concentration depending on the presence of renal complications. Notably, valine (Table 3) was also identified as a discriminating factor in the present study, detected by untargeted metabolic profiling of $^1H$ NMR spectra of urine using DA-S-NNLS and further confirmed by HPLC-MS/MS. Isoleucine does not exist as a pure metabolite in our in-house library; instead, we have L-allo-Isoleucine, a stereoisomer of isoleucine that is not a common product in the central BCAA catabolic pathway. The detection of L-allo-Isoleucine (Table 3) in the urine of T2DM patients in our study and the confirmation of its presence by HPLC MS/MS is particularly interesting. Although L-allo-Isoleucine is a diagnostic marker primarily for maple syrup urine disease, higher amounts of L-allo-Isoleucine were found in the urine of people following hyperglycemia.[48] This observation suggest that altered BCAA-related metabolism may extend beyond the classical catabolic intermediates, although the specific mechanisms underlying its urinary excretion in T2DM remain to be elucidated.

By expanding the library with new metabolites and using DA-S-NNLS method, we reveal a remarkable portion of aromatic acid metabolism and gut microbial co-metabolism that discriminates the T2DM group. These include 3-phenyllactic acid (Table 2), 3-phenylpropionic acid (Table 1), hippuric acid (Table 1), cinnamaldehyde (Table 1), and cinnamic acid (Table 3), whose occurrence may reflect alterations in dietary-derived aromatic compounds, host metabolism, and microbial biotransformation. Some studies have identified three aromatic (phenylalanine, tyrosine, tryptophan) and one aliphatic circulating amino acid (lysine) as predictors of insulin resistance and a valid indicator of T2DM.[46,49,50] Altered substrate availability and utilization of proteins or lipids as fuel substrates may contribute to disturbance of the electron transport chain, causing an imbalance in redox potential, a phenomenon observed in patients with T2DM.[51,52] Using an untargeted $^1H$ NMR approach, ref. 52 found increased levels of fumaric acid in the urine of poorly controlled T2DM patients ($N$=15) compared to healthy volunteers ($N$=25). This finding supports altered TCA enzyme activity and serves as a discriminating factor between diabetic and control groups, which is consistent with the present findings (Table 1). The results of both studies also corroborate changes in pyruvic acid (Table 1) and ketone bodies, especially β-hydroxybutyric acid (Table 3), which may be linked to impaired metabolic disturbances.

Given DKD is a major complication of T2DM and a leading cause of end-stage kidney disease, investigations have focused on detecting circulating metabolites that could serve as biomarkers for the development and progression of kidney impairment. Urinary metabolite analysis of 60 individuals with T2DM and varying degrees of kidney impairment, as well as urinary metabolome profiling of two human cohorts comprising 192 individuals with T2DM, identified associations of trigonelline, hippuric acid, methylamine, and beta-alanine with altered renal metabolism and excretion,[53] and independent associations of isobutyrate and isovaleric acid with DKD.[54] All these metabolites were detected in the present study as discriminating metabolites for T2DM (Tables 1 and 2). Significantly decreased excretion of nucleoside pseudouridine in mice with T2DM compared with controls, due to downregulation of specific tubular transporters, was demonstrated in ref. 55. Pseudouridine, a modified nucleoside derived from RNA turnover, was also identified as a discriminating urinary component in our study by DA-S-NNLS algorithms utilizing a sample-adaptive regularization constant $\alpha$ (Table 3). These interesting finding suggests that diabetes-associated alterations in renal tubular function may influence urinary pseudouridine.

Oxidative stress and alterations in antioxidant defense mechanisms are increasingly recognized as important features of T2DM. In the serum of 34 individuals with T2DM ref. 56, reported homocysteine, L-cysteine, and S-methyl-L-cysteine as discriminating metabolites in the T2DM group. Pyroglutamic acid is particularly relevant due to its involvement in glutathione metabolism. These metabolites were also identified in the urine of the T2DM cohort in the present study (Tables 1 and 2), supporting altered sulfur-containing amino acid metabolism and redox homeostasis in the T2DM metabolic profile. Given the role of oxidative stress in the onset and progression of diabetes, carnosine has been identified as a novel compound that may reduce harmful diabetes-related effects by scavenging oxidizing species.[57] The need for this defense mechanism against the formation of glycation end products is even greater in diabetes. The kidney actively metabolizes carnosine via CN-1 carnosinase. Urinary CN-1 excretion has been demonstrated in patients with T2DM, particularly in association with albuminuria and declining renal function. This suggests a potential link between altered carnosine metabolism and diabetic kidney disease.[58] Urinary carnosine in our study was identified by DA-S-NNLS algorithms with sample-adaptive regularization constant $a$ (Table 3), and additionally confirmed by HPLC-MS (see Figures S7 to S11 in Supporting Information). Carnosine is a dipeptide composed of β-alanine and histidine, and both amino acids were simultaneously identified in patients of our study (Tables 1 and 2). Another biochemical link to carnosine metabolism occurs via 3-ureidopropionic acid, which is formed during the breakdown of the pyrimidine RNA base uracil. Its further breakdown product is β-alanine. Kidney function can significantly affect 3-ureidopropionic acid concentration in urine, as confirmed in a urinary metabolomics study in ref. 59. However, this does not prove that a change in 3-ureidopropionate causes a change in carnosine levels.

By expanding the in-house library with additional metabolites, we identified some that indicate T2DM involves not only changes in host metabolism but also alterations in microbiome metabolism, driven by differences in gut microflora composition between healthy and diabetic individuals. In a comprehensive study of stool samples, 946 microbiome profiles were examined in 272 T2DM and 674 healthy individuals.[60] The study demonstrated that bacterial diversity at each taxonomic level is significantly reduced in people with T2DM compared with the control group, leading to reduced abundance of certain butyrate-producing bacteria. Butyrate, a short-chain fatty acid, is primarily a metabolite of bacterial fermentation of dietary fiber (carbohydrates) and serves as an important energy source for intestinal cells.[61] This pattern is not consistent across all patients, and bacterial interactions are assumed to be decisive. When butyrate appears in the urine of individuals with diabetes, as observed in this study (Table 3), factors such as therapy type, diet, and renal function must be considered. Moreover, because gut microbiota composition was not directly assessed in this study, the urinary butyrate signal cannot be attributed exclusively to changes in microbial abundance or activity. Moreover, some metabolites of the phenylalanine pathway also originate from gut microbiota.[62] Both 2,5-dihydroxybenzoic acid (Table 1) and 3,4-dihydroxybenzoic acid (Table 1) may appear in urinary excretion as breakdown products of plant polyphenols and gut microbial activity. Urinary levels largely reflect recent dietary intake (e.g., fruits, berries, tea, coffee) and the composition of the gut microbiome.

Peripheral serotonin, derived from the essential amino acid tryptophan, is another metabolite of interest because of its metabolic role in glucose homeostasis and adiposity (Jones et al., 2020).[63] Since serotonin synthesis is closely associated with enterochromaffin cells of the gastrointestinal tract, additional roles of serotonin in regulating gut motility and functions within the enteric nervous system are also highlighted.[64] Urinary serotonin (Table 3) was found to statistically significantly discriminate T2DM from the control group in this study. It should be emphasized that its presence is discovered by DA-S-NNLS algorithms utilizing a sample-adaptive regularization constant $a$ and also by HPLC-MS/MS. The results should be carefully interpreted since alterations in tryptophan metabolism and gut-associated biochemical processes may contribute to changes in serotonin-related urinary metabolites in T2DM. Nevertheless, urinary serotonin levels may also be influenced by systemic metabolism, renal handling, and dietary factors.

## CONCLUSIONS

Due to its quantitative character and time efficiency, $^1H$ NMR spectroscopy is used to investigate metabolic profiling of biofluids. However, the narrow frequency bandwidth and one-dimensionality of $^1H$ NMR spectroscopy leads to the severe overlap of the metabolites' spectra in the complex mixtures such as urine or blood plasma. Nevertheless, untargeted metabolic profiling of $^1H$ NMR spectra of variable biological samples is of potentially high clinical relevance. Driven by this motivation, this paper presented a method for estimating the proportions of the metabolites present in the $^1H$ NMR spectrum of a biologically variable complex mixture. The method relies on a library of pure components $^1H$ NMR spectra and is formulated as data-adaptive sparse NNLS (DA-S-NNLS) problem. The method was tested on metabolic profiling of 62 urine samples collected from the subjects with T2DM as well as from 62 urine samples collected from the healthy controls. Thereby, the in-house built library comprised of 348 pure components $^1H$ NMR spectra was used as a design matrix in the related DA-S-NNLS problem. The proposed method emphasized 122 metabolites in samples from the subjects with T2DM to have proportions statistically significantly higher, $p<0.05$ according to the Wilcoxon rank sum test, than those in the samples from the control subjects. Thereby, 85 metabolites were also identified through intersection of LH-, PLARS- and PQN S-NLLS algorithms, 21 metabolites were only identified by DA-S-NNLS algorithms, and 16 metabolites were only identified by DA-S-NNLS algorithms with sample adaptive regularization constant. For the five of the prominent metabolites in the urine of patients with T2DM, we proved their presence by an HPLC-MS/MS independent analytical determination, discussed their metabolic interpretation or pointed out the corresponding findings in the published literature. The identified metabolic profile reflects alterations across several interconnected biochemical processes involved in the pathophysiological mechanisms of T2DM and its secondary complications: branched-chain and aromatic amino acid metabolism, energy production, mitochondrial function, oxidative stress and antioxidant defense, as well as host–gut microbiome co-metabolism. Overall, this study supports the value of combining $^1H$ NMR-based metabolic profiling by DA-S-NNLS algorithms, an expanded in-house spectral library, and independent mass spectrometric confirmation as a complementary strategy for investigating the metabolic complexity of T2DM and identifying candidate urinary biomarkers for future clinical research. Proposed maximum a-posteriori DA-S-NNLS algorithm represents generic contribution. We conjecture that it can be used to identify biomolecules in other biomarker identification studies, which is considered one of the most challenging tasks in chemical biology.

## ASSOCIATED CONTENT

### Supporting Information

The Supporting Information associated with this article can be found, in the online version, at http://

Additional results are divided into six sections: (1) content of the in-house library S5-S9, (2) Maximum A-Posteriori Data Adaptive Sparse NNLS algorithm for metabolic profiling of $^1H$ NMR spectra of human urine S9-S17; (3) description of 22 scenarios for data-adaptive penalties (proximal operators) S17-S23, (4) results related to the estimation of proportions of metabolites from urine spectra S23-S44, (5) experiments and material S45, (6) independent analytical determination of T2DM-discriminative metabolites using HPLC-MS analysis of urine samples S45-S59.

## Author Contributions

I. K. developed models for DA-S-NNLS algorithms for estimation of proportions of metabolites in $^1H$ NMR urine spectra, implemented them in MATLAB, and conducted validation. I. K also wrote the initial draft of the paper. I. J. prepared the in-house library comprised of 348 $^1H$ NMR spectra of pure components, coordinated acquisition of 138 $^1H$ NMR pure components spectra, and conducted HPLC-MS based independent analytical confirmation of several T2DM-discriminative metabolites. M. P. H. coordinated preparation of the in-house library of $^1H$ NMR pure components spectra and provided a metabolic interpretation of pure components found to be expressed in $^1H$ NMR spectra of urine of 62 patients with T2DM. L. B. conducted HPLC-MS/MS based independent analytical determination. All the co-authors read the paper and contributed to the paragraphs that correspond with their areas of expertise.

Ivica Kopriva ORCID.org/0000-0002-8610-8877

## Funding

This work was supported by the Croatian Science Foundation under project number HRZZ-IP-2022-10-6403.

## Notes

The authors declare no competing financial interest. Authors declare no conflict of interest. All the data for this article may be accessed on: https://github.com/ikopriva/DA-S-NNLS

## REFERENCES

(1) Nicholson, J. K.; Lindon, J. C. Systems biology: Metabonomics. *Nature.* **2008**, *455*, 1054-1056.

(2) Wu, Q.; Wu, Y.; Zhu, S.; Zhang, L.; Tang, J.; Chen, Q.; Hu, L.; Zhu, P.; Fu, X; Chang, J.; Cao, S.; Chen, D.; Liang, Z. Metabolomics of saliva, serum, and urine for pathogenesis, diagnosis, and prognosis in gestational diabetes mellitus. *Nature Comm.* **2025**, *16*, No. 11070.

(3) Emwas, A.-H. M.; Salek, R. M.; Griffin, J. L.; Merzaban, J. NMR-based metabolomics in human disease diagnosis: applications, limitations, and recommendations. *Metabolomics* **2013**, *9*, 1048-1072.

(4) Bouatra, S.; Aziat, F.; Mandal, R.; Guo, A. Ch.; Wilson, M. R.; Knox, C.; Bjorndahl, T. C.; Krishnamurthy, R.; Saleem, F.; Liu, P.; Dame, Z. T.; Poelzer, J.; Huynh, J.; Yallou, F. S.; Psychogios, Dong, E.; Bogumil, R.; Roehring, C.; Wishart, D. S.: The Human Urine Metabolome. *Plos ONE* **2013**, *8(9)*, No. 73076.

(5) Kopriva, I.; Jerić, I.; Popović Hadžija, M.; Vučić Lovrenčić. M.: Non-negative Least Squares Approach to Quantification of $^1H$ Nuclear Magnetic Resonance Spectra of Human Urine. *Anal. Chem.* **2021**, *93*, 745-751.

(6) Robinette, S. L.; Bruschweiler, R.; Schroeder, F. C.; Edison, A. S. NMR in metabolomics and natural products research: two sides of the same coin. *Acc. Chem. Res.* **2012**, *45*, 288–297.

(7) Brindle, J. T.; Antti, H.; Holmes, E.; Tranter, G.; Nicholson, J. K., Hugh, W.; Bethell, L.; Clarke, S.; Schofield, P. M.; McKilligin, E.; Mosedale, D. E.; Grainger, D. J.: Rapid and noninvasive diagnosis of the presence and severity of coronary heart disease using $^{1}H$-NMR-based metabonomics. *Nat. Med.* **2002**, *8(12)*, 1439–1444.

(8) Dunne, V. G.; Bhattachayya, S.; Besser, M.; Rae, C.; Griffin, J. L.: Metabolites from cerebrospinal fluid in aneurysmal subarachnoid haemorrhage correlate with vasospasm and clinical outcome: a pattern-recognition $^{1}H$ NMR study. *NMR Biomed.* **2005**, *18(1)*, 24–33.

(9) Schicho, R.; Shaykhutdinov, R.; Ngo, J; Nazyrova, A; Schneider, C.; Panaccione, R.; Kaplan, G. G.; Vogel, H. J.; Storr. M. Quantitative metabolomic profiling of serum, plasma, and urine by 1H NMR spectroscopy discriminates between patients with inflammatory bowel disease and healthy individuals. *J. Proteome Res*. **2012**, *11*, 3344–3357.

(10) Shaykhutdinov, R. A.; MacInnis, G. D.; Dowlatabadi, R.; Weljie, A. M.; Vogel, H. J. Quantitative analysis of metabolite concentrations in human urine samples using $^{13}C\{^{1}H\}$ NMR spectroscopy. *Metabolomics* **2009**, *5*, 307-317.

(11) Jukarainen, N. M.; Korhonen, S.-P.; Laakso, M. P.; Korolainen, M. A.; Niemitz, M.; Soininen, P. S.; Tuppurainen, K.; Vepsäläinen, J.; Pirttilä, T.; Laatikainen, R. Quantification of $^{1}H$ NMR spectra of human cerebrospinal fluid: a protocol based on constrained total-line-shape analysis. *Metabolomics* **2008**, *4*,150-160.

(12) Weljie, A. M.; Newton, J.; Mercier, P.; Carlson, E.; Slupsky, C. M. Targeted Profiling: Quantitative Analysis of $^{1}H$ NMR Metabolomics Data. *Anal. Chem*. **2006**, *78*, 4430-4442.

(13) Soininen, P.; Haarala, J.; Vepsäläinen, J.; Niemitz, M.; Laatikainen, R. Strategies for oragnic impurity quantification by $^{1}H$ NMR spectroscopy: Constrained total-line-shape fitting. *Anal. Chim. Acta* **2005**, *542*,178-185.

(14) Kopriva, I.; Jerić, I.; Popović Hadžija, M.; Hadžija, M; Vučić Lovrenčić, M.; Brkljačić, L. Library-Assisted Nonlinear Underdetermined Blind Separation and Annotation of Pure

Components from $^1H$ Nuclear Magnetic Resonance Mixture Spectra. *Anal. Chim. Acta* **2019**, *1080*, 55-65.

(15) Merkx, D. W. H.; Westphal, Y.; van Velzen, E. J. J.; Thakoer, K. V.; de Roo, N.; van Duynhoven, J. P. M. Quantification of food polysaccharide mixtures by $^1H$ NMR. *Carbohydrate Polymers* **2018**, *179*, 379-385.

(16) Alen, G. I.; Peterson, C.; Vanucci, M.; Maletić-Savatić, M. Regularized Partial Least Squares with an Application to NMR Spectroscopy. *Stat. Anal. Data. Min*. **2013**, *6*, 302-314.

(17) Cherni, A.; Piersanti, E.; Anthoine, S.; Chaux, C.; Shintu, L.; Yemloul, M.; Torrésani, B. Challenges in the decomposition of 2D NMR spectra of mixtures of small molecules. *Faraday Discuss*. **2019**, *218*, 459-480.

(18) Xie, X.; Yang, J.; Lu, Y.; Shi, Y.; Pan, J.; Qu, H. LAMAIS: A Library-Aided Approach for Efficient 1D 1H NMR Qualitative Analysis in Plant Metabolomics. *Anal. Chim. Acta* **2024**, *16*, No. 343100.

(19) Shaykhutdinov, R. A.; MacInnis, G. D.; Dowlatabadi, R.; Weljie, A. M.; Vogel, H. J. Quantitative analysis of metabolite concentrations in human urine samples using $^{13}C\{^1H\}$ NMR spectroscopy. *Metabolomics* **2009**, *5*, 307-317.

(20) Kopriva, I.; Jerić, I. Blind Separation of Analytes in Nuclear Magnetic Resonance Spectroscopy: Improved Model for Nonnegative Matrix Factorization. *Chem. Int. Lab. Syst.* **2014**, *137*, 47-56.

(21) Miller, I. J.; Peters, S. R.; Overmayers, K. A.; Paulson, B. K.; Westphall, M. S.; Coon, J. J.: Real-time health monitoring through urine metabolomics," *npj Digital Medicine* **2019**, *2*, No. 109

(22) Tibshirani, R. Regression shrinkage and variable selection via the lasso. *J. Royal Stat. Soc. Ser. B* **1996**, 58, 671-686.

(23) Lawson, R.; Hanson, C. *Solving Least Squares Problems*; SIAM: Philadelphia, US, 1995.

(24) Slawski, M., Hein, M. Non-negative least squares for high-dimensional linear models: Consistency and sparse recovery without regularization. *El. J. Stat*. **2013**, *7*, 3004-3056.

(25) Kim, D.; Sra, S.; Dhillon, I. Tackling box-constrained convex optimization via a new projected quasi-Newton approach. *SIAM Journal on Scientific Computing* **2010**, *32*, 3548-3563.

(26) Parekh, A., Selesnick, I. W.: Enhanced low-rank matrix approximation. *IEEE Sig. Process. Lett.* **2016**, *23(4)*, 493–497.

(27) Giri, R.; Rao, B. Type I and Type II Bayesian Methods for Sparse Signal Recovery Using Scale Mixtures. *IEEE Trans. Sig. Process.* **2016**, *64(13)*, 3418-3428.

(28) Nalci, A.; Fedorov, I.; Al-Shoukairi, M.; Liu, T. T.; Rao, B. D. Rectified Gaussian Scale Mixtures and the Sparse Non-Negative Least Squares Problem. *IEEE Trans. Sig. Process.* **2018**, *66(12)*, 3124–3139.

(29) Blumensath, T.; Davies, M. E. Iterative thresholding for sparse approximations. *J. Fourier Anal. Appl.* **2008**, *14(5-6)*, 629–654.

(30) Xu, Z.; Chang, X.; Xu, F.; Zhang, H. L-1/2 regularization: a thresholding representation theory and a fast solver. *IEEE Trans. Neural Netw. Learn. Syst*., **2012**, *135*,1013–1027.

(31) Cao, W.; Sun, J.; Xu, Z. Fast image deconvolution using closed-form thresholding fromulas of $L_q$ ($q = 2/3, 1/2$) regularization. *J. Vis. Commun. Image. Represent.***2013**, *24(1)*, 31-41.

(32) Nadisic, N., Vandaele, A., Gillis, N., Cohen, J. Exact Sparse Nonnegative Least Squares- In: Proceeding of 2020 *IEEE International Conference on Acoustics, Speech and Signal Processing (ICASSP)*, pp. 5395-5399, 2020.

(33) Candes, E. J.; Walkin, M. B.; Boyd, S. P. Enhancing Sparsity by reweighted $\ell_1$ minimization. *J. Fourier Anal. and Appl.* **2008**, *14(5)*, 877-905.

(34) Chartrand, R.; Yin, W. Iteratively reweighted algorithms for compressive sensing,” in *Proc. IEEE Int. Conf. Acoust., Speech, Signal Process. (ICASSP)*, 2008, pp. 3869–3872.

(35) Lu, Z. Iterative reweighted minimization methods for $\ell_p$ regularized unconstrained nonlinear programming. *Math. Programm.* **2014**,*147(1-2)*, 277–307.

(36) Chen, L.; Gu, X. The Convergence Guarantees of a Non-Convex Approach for Sparse Recovery. *IEEE Trans. Sig. Proc.* **2014**, *62(15)*, 3754-3767.

(37) Malek-Mohammadi, M.; Koochakzadeh, A.; Babaie-Zadeh, M.; Jansson, M.; Rojas, C. R. Successive Concave Sparsity Approximation for Compressed Sensing. *IEEE Trans. Sig. Proc.* **2016**, *64 (21)*, 5657-5671.

(38) Kopriva, I. Data-Adaptive Proximal Operator: Demonstration on Low-Rank Sparse Subspace Clustering. In: *2026 IEEE International Conference on Acoustics, Speech and Signal Processing (ICASSP 2026)*, 2026, pp. 5501-5505.

(39) Benjamini, Y.; Hochberg, Y. Controlling the false discovery rate: A Practical and Powerful Approach to Multiple Testing. *Journal of the Royal Statistical Society B* **1995**, *57*, 289-300.

(40) Long, J.; Yang, Z.; Wang, L.; Han, Y.; Peng, C.; Yan, C.; Yan, D. Metabolite biomarkers of type 2 diabetes mellitus and pre-diabetes: a systematic review and meta-analysis. *BMC Endocrine Disorders* **2020**, *20(1)*, No. 174.

(41) Friedrich, N.; Budde, K.; Suhre, K.; Völker, U.; John, U.; Felix, S. B.; Kroemer, H. K.; Grabe, H.; Völzke, H.; Nauck, M.; Wallaschofski, H. Sex differences in urine metabolites related with risk of diabetes using NMR spectroscopy: results of the study of health in pomerania. *Metabolomics* **2015**, *11*,1405–1415.

(42) Ogawa, S.; Shimizu, M.; Nako, K.; Okamura, M.; Ito, S. Decreased Glycaemia with Renal Failure in Diabetes Betides in Relation to the Change in Renal Glutamate Metabolism. *J Clin Exp Nephrol* **2018**, *3*, 1:04.

(43) Lefort, G.; Liaubert, L.; Canlet, C.; Tardivel, P.; Pere, M. Ch.; Quesnel, H.; Paris, A.; Iannuccelli, N.; Vialaneix, N.; Servien, R. ASICS: an R package for a whole analysis workflow of 1D $^1H$ NMR spectra. *Bioinformatics* **2019**, 35, 4356-4363.

(44) López-Hernández, Y.; Oropeza-Valdez, J. J.; Maeda-Gutiérrez,V.; Zheng, J.; Mandal, R.; López-Ramos, J.E.; de la Cruz Moreira Hernández, J.:, Jaime-Sánchez, E.; Romo-García, M. F.;

Enciso Moreno, J. A.; Wishart, D. S. Comprehensive and quantitative urinary metabolomic profiling for improved characterization of diabetic nephropathy. *Metabolomics* **2025**, *21*, No. 163

(45) Shao, M.; Lu, H.; Yang, M; Liu, Y.; Yin, P.; Li, G.; Wang, Y.; Chen, L.; Chen, Q.; Zhao, C.; Lu, Q.; Wu, T.; Ji, G. Serum and urine metabolomics reveal potential biomarkers of T2DM patients with nephropathy. *Annals of Trans. Med.***2020**, *8(5)*, No. 199.

(46) Würtz, P.; Soininen, P.; Kangas, A.; Rönnemaa, T.; Lehtimäki, T.; Kahonen, M.; Viikari, J.S.; Raitakari, O.T.; Ala-Korpela, M. Branched-Chain and Aromatic Amino Acids Are Predictors of Insulin Resistance in Young Adults. *Diabetes Care* **2013**, *36*, 648–655.

(47) Wang, J.; Zhou, C.; Zhang, Q.; Liu, Z. Metabolomic profiling of amino acids study reveals a distinct diagnostic model for diabetic kidney disease. *Amino Acids* **2023**, *55(11)*, 1563–1572.

(48) Temmerman, L.; De Livera, A. M.; Bowne, J. B.; Sheedy, J. R.; Callahan, D. L.; Nahid, A.; De Souza, D. P.; Schoofs, L.; Tull, D.; McConville, M. J.; Roessner, U.; Wentworth, J. Cross-Platform Urine Metabolomics of Experimental Hyperglycemia in Type 2 Diabetes. *J. Diabetes & Metabolism*, **2012** *6*, 1–7.

(49) Tillin, T.; Hughes, A.; Wang, Q.; Würtz, P.; Ala-Korpela, M.; Sattar, N.; Forouhi, N.G.; Godsland, I.F.; Eastwood, S.V.; McKeigue, P.M.; et al. Diabetes risk and amino acid profiles: Cross-sectional and prospective analyses of ethnicity, amino acids and diabetes in a South Asian and European cohort from the SABRE (Southall And Brent REvisited) Study. *Diabetologia*, **2015**, *58*, 968–979.

(50) Hameed, A.; Mojsak, P.; Buczynska, A.; Suleria, H. A. R; Kretowski, A.; M. Ciborowski. Altered Metabolome of Lipids and Amino Acids Species: A Source of Early Signature Biomarkers of T2DM. *Journal. Clinical Medicine*, **2020**, *9(7)*, No. 2257.

(51) Wu, J.; Jin, Z.; Zheng, H.; Yan, L. J. Sources and implications of NADH/NAD(+) redox imbalance in diabetes and its complications. *Diabetes Metab Syndr Obes*, **2016**, *9*, 145–153.

(52) Theron, I. J.; Mason, S.; van Reenen, M.; Stander, Z., Kleynhans, L.; Ronacher, K.; Loots, D. T.: Characterizing poorly controlled type 2 diabetes using $^1H$-NMR metabolomics. *Metabolomics*, **2024**, *20*, No. 54.

(53) Lucio-Gutiérrez, J. R.; et al. Using nuclear magnetic resonance urine metabolomics to develop a prediction model of early stages of renal disease in subjects with type 2 diabetes. *J. Pharmaceutical Biomed. Analysis*, **2022**, *219*, No. 114885.

(54) Shi, C.; Wan, Y.; He, A.; Wu, X.; Shen, X.; Zhu, X.; Yang, J.; Zhou, Y. Urinary metabolites associate with the presence of diabetic kidney disease in type 2 diabetes and mediate the effect of inflammation on kidney complication, *Acta Diabetologica*, **2023**, *60*,1199–1207.

(55) Mathew, A. V.; Kayampilly, P.; Byun, J.;Nair, V.; Afshinnia, F.; Chai, B.; Brosius 3rd, F. C.; Kretzler, M.; Pennathur, S. Tubular dysfunction impairs renal excretion of pseudouridine in diabetic kidney disease. *Am J Physiol Renal Physiol*, **2024**, *326*: F30–F38.

(56) Zhang et al. Human serum metabolomic analysis reveals progression for high blood pressure in type 2 diabetes mellitus. *BMJ Open Diab Res Care*, **2021**, *9,* e002337.

(57) Burgos-Morón, E.; Abad-Jiménez Z.; Martínez de Marañón, A.; Iannantuoni, F.; Escribano-López, I.; López-Domènech, S.; Salom, C.; Jover, A.; Mora, V.; Roldan, I.; Solá, E.; Rocha, M.; Víctor, V. M. Relationship Between Oxidative Stress, ER Stress, and Inflammation in Type 2 Diabetes: The Battle Continues. *Journal of Clinical Medicine,* 2019, *8(9), No. 1385.*

(58) Rodriguez-Niño, A.; Gant, C. M.; Braun, J. D.; Li, X.; Zhang, S.; Albrecht, T.; Qiu, J.; Bakker, S. J. L.; Laverman, G. D.; Krämer, B. K.; Herold, A.; Hauske, S. J.; Yard, B. A. Detection of carnosinase-1 in urine of healthy individuals and patients with type 2 diabetes: correlation with albuminuria and renal function. *Amino Acids*, **2019**, *15(1)*, 17-25.

(59) Ma, T.; Liu, T.; Xie, P.; Jiang, S.; Yi, W.; Dai, P.; Guo, X**.** UPLC-MS-based urine nontargeted metabolic profiling identifies dysregulation of pantothenate and CoA biosynthesis pathway in diabetic kidney disease. *Life Sciences*, **2020**, *258*, No. 11816.

(60) Siptroth, J.; Moskalenko, O.; Krumbiegel, C.; Ackermann, J.; Koch, I.; Pospisil, H. Variation of butyrate production in the gut microbiome in type 2 diabetes patients. *International Microbiology*, **2023**, *26(3)*, 601-610.

(61) Vital, M.; Chuang Howe, A.; Tiedje, J. M. Revealing the bacterial butyrate synthesis pathways by analyzing (meta)genomic data. *mBio,* **2014**, *5(2)*, e00889-14.

(62) Fukuda, S.; Ohno, H. *Gut microbiome and metabolic diseases. Seminars in Immunopathology,* **2014**, *36(1)*, 103-114.

(63) Jones, L. A.; Sun, E. W.; Martin, A. M.; Keating, D. J. The ever-changing roles of serotonin. *Int. J. Biochem. Cell Biol.,* **2020***, 125*, No. 105776.

(64) Martin, A. M.; Young, R. L.; Leong, L.; Rogers, G. B.; Spencer, N. J.; Jessup, C. F.; Keating, D. J. *Cellular regulation of peripheral serotonin.* In Serotonin: The Mediator that Spans Evolution; P. Pilowsky, Ed.; Academic Press, 2019, pp. 137–153.

"Supporting Information"

# Maximum A-Posteriori Data Adaptive Sparse Nonnegative Least Squares for Untargeted Metabolic Profiling of $^1H$ Nuclear Magnetic Resonance Spectra of Human Urine

*Ivica Kopriva[1*], Ivanka Jerić[2], Marijana Popović Hadžija[3], and Lidija Brkljačić[2]*

[1]Division of Computing and Data Science

[2]Division of Organic Chemistry and Biochemistry

[3]Division of Molecular Medicine

Ruđer Bošković Institute, Bijenička cesta 54, HR-10000, Zagreb, Croatia

[*]ikopriva@irb.hr; Tel.: +385-1-4571-286. Fax: +385-1-4680-104 .

**Table of contents:**

**Table S1**. List of 348 pure components with recorded $^1H$ NMR spectra. Highlighted in yellow: pure components expected / known to be present in urine sample positive on T2DM. Highlighted in "brown": pure components suspected to be present in urine sample positive on T2DM.

| No. | Metabolite | No. | Metabolite |
|---|---|---|---|
| **1.** | 1,3-dihydroxyacetone | | The new part of the library recorded 2024 - 2026. All metabolites are related to T2DM. |
| **2.** | 1,3-dimethyluric acid | **211.** | 2-octenoic acid |
| **3.** | 1,6-anhydroglucose | **212.** | 4-hydroybenzonic acid |
| **4.** | 2,5-dihydroxybenzoic acid | **213.** | 4-methylpentanoic acid |
| **5.** | 2,5-diaminopimelic acid | **214.** | Decanoic acid |
| **6.** | 2’-deoxyadenosine | **215.** | Fumaric acid |
| **7.** | 2’-deoxycytidine | **216.** | Glutaric acid |
| **8.** | 2’-deoxyguanosine | **217.** | Hexanoic acid |
| **9.** | 2’-deoxyinosine | **218.** | Isobutyric acid |
| **10.** | 2’-deoxyuridine | **219.** | Isovaleric acid |
| **11.** | 2-aminoadipic acid | **220.** | N-acetly-L-aspartic acid |
| **12.** | 2-aminobutyric acid | **221.** | Pyrimidine |
| **13.** | 2-furoic acid | **222.** | Pyrocatechol |
| **14.** | 2-Hydroxyisocaptoic acid | **223.** | Quinaldic acid |
| **15.** | 2-hydroxyphenilacetic acid | **224.** | Trans-ferulic acid |
| **16.** | 2-methylgularic acid | **225.** | 1-methyladenosine |
| **17.** | 2-oxogularic acid | **226.** | 2'-deoxyadenosine-5' monophosphate |
| **18.** | 2-phenylglycine | **227.** | 3,4 dihydroxybenzonic acid |
| **19.** | 3,4-dihydroxyphenylacetic acid | **228.** | 4 methyl 2-oxovaleric acid |
| **20.** | 3-aminoisobutyric acid | **229.** | beta nicotinamide adenin dinucleotide hydrate |
| **21.** | 3-aminosalicylic acid | **230.** | Glutathione |
| **22.** | 3-hydroxy-5-methoxymandelic acid | **231.** | Glutathione oxidized |
| **23.** | 3-hydroxyanthranilic acid | **232.** | Histamine |
| **24.** | 3-hydroxycinnamic acid | **233.** | Homocysteine |
| **25.** | 3-hydroxyphenylacetic acid | **234.** | L-homocitruline |
| **26.** | 3-keto-3-phenylpropionic acid | **235.** | N-acetylcysteine |
| **27.** | 3-methyladipic acid | **236.** | N-acetly-D-mannosamin |
| **28.** | 3-methylglutaric acid | **237.** | N-eta-acetyl-L-lysine |
| **29.** | 3-methylsalicylic acid | **238.** | NADPH |
| **30.** | 3-methylxanthine | **239.** | Phenylacetic acid |
| **31.** | 3-phenyllactic acid | **240.** | Putrescine |
| **32.** | 3-phenylpropionic acid | **241.** | Pyruvic acid |
| **33.** | 4-acetamiclophenol | **242.** | Serotonin |
| **34.** | 4-aminoantipyrine | **243.** | 1,2-propandiol |
| **35.** | 4-aminobutyric acid | **244.** | Galactaric acid |
| **36.** | 4-aminohippuric acid | **245.** | Guanidoacetic acid |
| **37.** | 4-hydroxycinnamic acid | **246.** | Methylhydantoin |
| **38.** | 4-hydroxyproline | **247.** | NADH disodium salt |
| **39.** | 4-methoxycinnamic acid | **248.** | NADP monosodium salt |
| **40.** | 4-methoxylcatechol | **249.** | Nicotine |
| **41.** | 4-nitrocatechol | **250.** | Nicotinuric acid |
| **42.** | 4-nitrophenol | **251.** | N-methylnicotinamide |
| **43.** | 5-hydroxyindoleacetic acid | **252.** | p-cresol |
| **44.** | 5-hydroxytryptophan | **253.** | Ethylmalonic acid |
| **45.** | 5-methoxysalicylic acid | **254.** | Homovanillinic acid |
| **46.** | 6-hydroxynicotinic acid | **255.** | Hydroxyphenylacetic acid |
| **47.** | 6-mercaptopurine | **256.** | Hypoxanthine |
| **48.** | 6-methylmercaptopurine | **257.** | Kynurenic acid |
| **49.** | Acetamide | **258.** | Methylmalonic acid |
| **50.** | acetic acid | **259.** | Methylsuccinic acid |
| **51.** | Acetophenone | **260.** | N-acetylglycine |
| **52.** | adenine | **261.** | N-isovalerylglycine |
| **53.** | adenosine | **262.** | Nicotinic acid |
| **54.** | adenosine-5"-monophosphate | **263.** | Phtalic acid |
| **55.** | adipic acid | **264.** | Quinolinic acid |
| **56.** | alantoin | **265.** | Sebacic acid |
| **57.** | alloxan | **266.** | Ureidopropionic acid |
| **58.** | alpha-methylserine | **267.** | 1,7-Dimethylxanthine |
| **59.** | Arginine | **268.** | 1-Methyilnicotineamide |
| **60.** | ascorbic acid | **269.** | 2-Furoylglycine |
| **61.** | Asparagine | **270.** | 2-Hidroxy-3-methylbutyric acid |
| **62.** | Aspartic acid | **271.** | 5-Hydroxylysine |
| **63.** | benzoic acid | **272.** | Adenosine-5'-triphosphate |
| **64.** | beta alanine | **273.** | Choline chloride |
| **65.** | beta fructose | **274.** | corticosterone |
| **66.** | betaine | **275.** | Coumarin |
| **67.** | butyric acid | **276.** | cytidine-5-monophosphate |
| **68.** | caffeic acid | **277.** | D-Desthiobiotin |
| **69.** | caffeine | **278.** | Dopamine |
| **70.** | caprylic acid | **279.** | Guanosine-5'-monophosphate |
| **71.** | carnitine | **280.** | Isoferulic acid (P) |
| **72.** | carnosine | **281.** | L-allo-Isoleucine |
| **73.** | cholic acid | **282.** | L-Anserine |
| **74.** | cinnamaldehyde | **283.** | Methylamine |
| **75.** | cinnamic acid | **284.** | N-Methylguanidine |
| **76.** | citric acid | **285.** | Oxypurinol |
| **77.** | citruline | **286.** | Scyllo-Inositol |
| **78.** | creatine | **287.** | 2,3-Dihydroxypropanoic_acid |
| **79.** | cyanocobalamin | **288.** | 2'-Deohyguanosine-5'-monophosphate |
| **80.** | cysteine | **289.** | 2-Oxohexanoic acid |
| **81.** | cytidine | **290.** | 4-(2-Amino-ethyl)-2-methoxy-phenol |
| **82.** | cytosine | **291.** | 4-(Aminomethyl)-5-(hydroxymethyl)-2-methylpiridine-3-ol |
| **83.** | D-arabinose | **292.** | Adenosine-5'-diphosphate |
| **84.** | D-galactose | **293.** | D-Gluconic Acid |
| **85.** | D-glucosamine | **294.** | Flavin Adenine Dinucleotide |
| **86.** | D-glucose | **295.** | gamma-Glutamyl phenylalanine |
| **87.** | D-glucuronolactone | **296.** | Isocitric acid |
| **88.** | D-mannose | **297.** | L-O-Phosphoserine |
| **89.** | D-xylose | **298.** | L-$\alpha$-Hydroxyglutaric acid |
| **90.** | ethanol | **299.** | N-(2-Phyenyl acetyl)glycine |
| **91.** | ethanolamine | **300.** | N-Acetyl-L-tyrosine |
| **92.** | ethionine | **301.** | N-Glycylyproline |
| **93.** | formic acid | **302.** | Phosphorylethanolamine |
| **94.** | glycerol | **303.** | Pyridoxal-5'-Phosphate |
| **95.** | glucuronic acid | **304.** | Salicyrulic acid |
| **96.** | glutamic acid | **305.** | Thymidine-5'-Triphosphate |
| **97.** | glutamine | **306.** | 3,4-dihydromandelic acid |
| **98.** | glycogen | **307.** | 3-hydroxy-3-methylglutaric acid |
| **99.** | glycylglycine | **308.** | 3-Hydroxy-kynurenine |
| **100.** | glycyl-tyrosine | **309.** | 4-acetamidobutanoic acid |
| **101.** | guanine | **310.** | 5-aminolevulinica acid |
| **102.** | guanosine | **311.** | 6-dimethylaminopurine |
| **103.** | hippuric acid | **312.** | Adenosine 3,5-cyclic monophosphate |
| **104.** | histidine | **313.** | cis-acotinic acid |
| **105.** | imidazole | **314.** | cystathionine |
| **106.** | indol-3-acetic acid | **315.** | Cytidine 5-diphosphate |
| **107.** | isoleucine | **316.** | Dopamine |
| **108.** | isopropanol | **317.** | Glycolocholic acid |
| **109.** | L-cysteic acid | **318.** | Guanosine-5-diphosphate |
| **110.** | Lysine | **319.** | N-acetyl serine |
| **111.** | maleic acid | **320.** | N-acetyl-L-glutamine |
| **112.** | malic acid | **321.** | N-Acetylneuraminic acid |
| **113.** | maltose | **322.** | N-acetylornithine |
| **114.** | methanol | **323.** | N-acetylserotonin |
| **115.** | methionine | **324.** | Alanine |
| **116.** | methylethylketone | **325.** | Cotinine |
| **117.** | myo-inositol | **326.** | Glycine |
| **118.** | N,N-dimethylglycine | **327.** | Glycolic acid |
| **119.** | N-acetyl-D-glucosamine | **328.** | Leucine |
| **120.** | N-acetylglutamic acid | **329.** | L-pyroglutamate |
| **121.** | N-acetyl-tryptophan | **330.** | Trigonelline |
| **122.** | naphthoic acid | **331.** | Valine |
| **123.** | nicotinamide | **332.** | 2-hydrohy butanoic acid |
| **124.** | NN-dimethlyformamide | **333.** | 2-oxadipic acid |
| **125.** | norvaline | **334.** | pseudouridine |
| **126.** | o-cresol | **335.** | vildagliptin |
| **127.** | ornithine | **336.** | 3-hydroxyhippuric acid |
| **128.** | panthothenic acid | **337.** | 2-hydroxy-4-methylpenatonic acid |
| **129.** | phenol | **338.** | 2-hydroxy-5-metohybenzonic acid |
| **130.** | picolinic acid | **339.** | 2-hydrohyisobutiric acid |
| **131.** | pimelic acid | **340.** | 2-propilpenatonic acid |
| **132.** | proline | **341.** | 3,4 dihydroxybenzonic acid |
| **133.** | propionic acid | **342.** | 3-hydroxymandelic acid |
| **134.** | pyridoxine | **343.** | 4-imidazoleeacrylic acid |
| **135.** | riboflavin | **344.** | anthranilic acid |
| **136.** | ribose | **345.** | monomethly glutarate |
| **137.** | salicylic acid | **346.** | theophylline |
| **138.** | sarcosine | **347.** | tyamine |
| **139.** | serine | **348.** | tyramine |
| **140.** | S-metyl-L-cysteine | | |
| **141.** | sorbitol | | |
| **142.** | succinic acid | | |
| **143.** | sucrose | | |
| **144.** | tartaric acid | | |
| **145.** | theophylline | | |
| **146.** | thiamine | | |
| **147.** | threonine | | |
| **148.** | thymine | | |
| **149.** | thymol | | |
| **150.** | triethanolamine | | |
| **151.** | tryptophan | | |
| **152.** | uracil | | |
| **153.** | urea | | |
| **154.** | uric acid | | |
| **155.** | uricline | | |
| **156.** | vanylic acid | | |
| **157.** | vanillylmandelic acid | | |
| **158.** | Z-prolyl-phenylalanine | | |
| **159.** | Z-valyl-glycyl-glycine | | |
| **160.** | 4-methyl-2-oxovalenic-acid | | |
| **161.** | 1-O-metyl-D-galactopyranoside | | |
| **162.** | 2,3,4,6-tetramethyl-D-glucose | | |
| **163.** | 2-deoxy-D-glucose | | |
| **164.** | D-Leu-Tyr | | |
| **165.** | D-salicin | | |
| **166.** | galactosamine | | |
| **167.** | gentiobiose | | |
| **168.** | glucomannan | | |
| **169.** | glucose-1-posphate | | |
| **170.** | glucose-6-posphate | | |
| **171.** | glycyl-L-glutamic acid | | |
| **172.** | Gly-Gly-Gly-Gly | | |
| **173.** | leucinamide | | |
| **174.** | Leu-Trp | | |
| **175.** | L-Methionine-sulfoxide | | |
| **176.** | L-Methionine-tetrabutylester | | |
| **177.** | melanic acid | | |
| **178.** | methyl-D-glucopyranoside | | |
| **179.** | N-chloroacetyl-Ser | | |
| **180.** | Phe-Gly | | |
| **181.** | p-Hydrophenylpyruvic acid | | |
| **182.** | Z-Ala-OH | | |
| **183.** | Z-Met-OH | | |
| **184.** | Z-Ser-OH | | |
| **185.** | 1-methyl-L-histidine | | |
| **186.** | 1-methylnicotinic acid | | |
| **187.** | 2-deoxycitidine-5-monophosphate hydrate | | |
| **188.** | 2-hydroxy-3-methylbutiric acid | | |
| **189.** | 2-hydroxycinnamic acid | | |
| **190.** | 2-hydroxysobutyric acid | | |
| **191.** | 2-ketobutyric acid | | |
| **192.** | 3,4,5-timethoxycinnamic acid | | |
| **193.** | 3-nitro-L-tyrosine | | |
| **194.** | 4-guanidinobutiric acid | | |
| **195.** | 4-pyridoxic acid | | |
| **196.** | 5,6-dihydro-5-methyluracil | | |
| **197.** | 5-acetamido-2-nitrobenzoic acid | | |
| **198.** | Acetylcholine chloride | | |
| **199.** | Acetylsalicylic acid | | |
| **200.** | azelaic acid | | |
| **201.** | biotin | | |
| **202.** | cadaverine | | |
| **203.** | hexanoic acid | | |
| **204.** | ocetnoic acid | | |
| **205.** | quercetin | | |
| **206.** | 2-hydropiridine-3-carboxclic-acid | | |
| **207.** | 3hydroxybutric acid | | |
| **208.** | 3-methylhistidine | | |
| **209.** | 4-heptanone | | |
| **210.** | Acetoacetate | | |

# Maximum A-Posteriori Data Adaptive Sparse Nonnegative Least Squares (NNLS) Algorithm

Standard nonnegative least squares (NNLS) problem is based on the following signal model:

$$\mathbf{y} = \mathbf{A}\mathbf{x} + \mathbf{v} \tag{1}$$

where in (1) $\mathbf{y} \in \mathbb{R}^{N}$ is the measurement, $\mathbf{A} \in \mathbb{R}^{N \times M}$ is known design matric, $\mathbf{x} \in \mathbb{R}_{0+}^{M}$ is assumed to be nonnegative, and $\mathbf{v} \sim \mathcal{N}\left(0, \sigma^2 \mathbf{I}\right)$ represents zero mean Gaussian noise with uncorrelated entries [1]. Recovering $\mathbf{x}$ using the signal model in equation (1) is known as the NNLS problem. The maximum likelihood solution of the problem (1) is obtained as:

$$\hat{\mathbf{x}} = \underset{\mathbf{x} \geq \mathbf{0}}{\arg\min} \tfrac{1}{2} \left\| \mathbf{y} - \mathbf{A}\mathbf{x} \right\|_2^2 . \tag{2}$$

In many applications $N < M$ and equation (1) is under-determined, i.e., there are more unknowns than equations in which case the unique solution of problem (2) may not exist. However, if the solution vector is sparse, i.e., contains a few non-zero elements unique solution can be obtained [2, 3]. The sparest solution of problem (2) can be obtained from:

$$\hat{\mathbf{x}} = \underset{\mathbf{x} \geq \mathbf{0}}{\arg\min} \tfrac{1}{2} \left\| \mathbf{y} - \mathbf{A}\mathbf{x} \right\|_2^2 + \alpha \left\| \mathbf{x} \right\|_0 \tag{3}$$

where $\left\|\mathbf{x}\right\|_0$ stands for the $\ell_0$ quasi-norm of vector **x**, i.e., it represents cardinality function that counts number of non-zero entries of vector **x** [4], and $\alpha$ represents regularization constant. Optimization problem (3) is nonconvex, combinatorial and highly sensitive to the presence of noise [5, 6]. Therefore, the original penalty factor $\left\|\mathbf{x}\right\|_0$ is usually replaced by surrogate $f(\mathbf{x})$ [6]:

$$\hat{\mathbf{x}} = \underset{\mathbf{x}\geq\mathbf{0}}{\arg\min} \tfrac{1}{2}\left\|\mathbf{y}-\mathbf{A}\mathbf{x}\right\|_2^2 + \alpha f\left(\mathbf{x}\right) \tag{4}$$

Different choices of the penalty factor $f(\mathbf{x})$ lead to different algorithms for sparse NNLS [1,2, 6-13]. Typically, $\ell_0$ is substituted by its convex relaxation in terms of $\ell_1$ which yields:

$$\hat{\mathbf{x}} = \underset{\mathbf{x}\geq\mathbf{0}}{\arg\min} \tfrac{1}{2}\left\|\mathbf{y}-\mathbf{A}\mathbf{x}\right\|_2^2 + \alpha\left\|\mathbf{x}\right\|_1. \tag{5}$$

Equation (5) is known as LASSO problem [8]. It is, however, known that $\ell_1$ norm over-penalizes large entries of vector **x** which yields suboptimal solution of the original problem (2). One common approach to cope with this issue involves using $\ell_p$ norms for $p>0$ [13]. However, closed-form expressions for corresponding proximal operators exist only for specific values: $p=1/2$ [14], $p=2/3$ [15], and $p=1$ [16]. The over-penalization effect deteriorates as $p\rightarrow 0$, see Figure S1. Consequently, optimization with $p=1/2$ or $p=2/3$ is preferred [14].

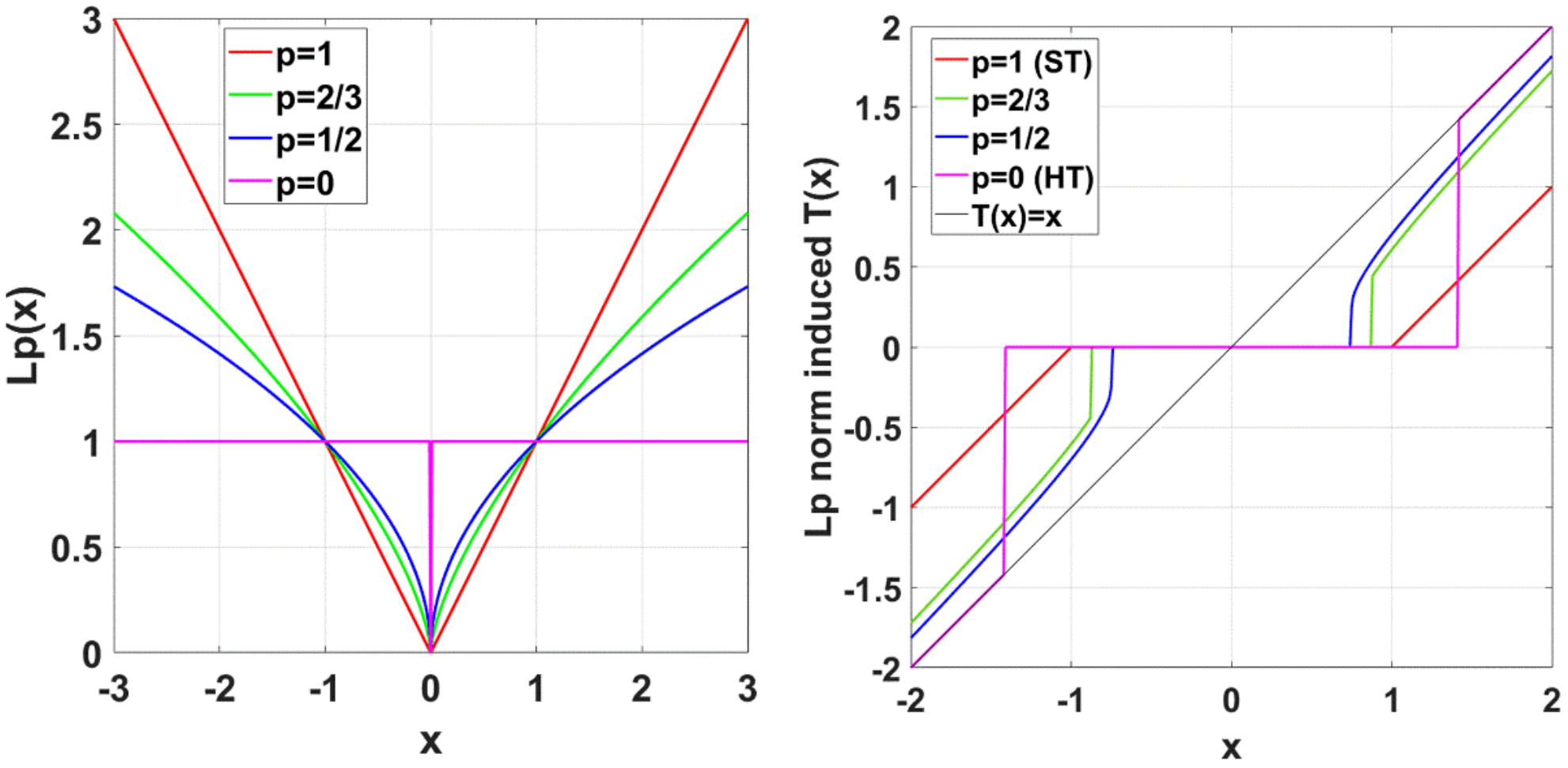

**Figure S1**. (Left) $\ell_p$ norms, $p \in \{0, 1/2, 2/3, 1\}$. (Right) Corresponding proximal operators $prox_{\ell_p}^{\alpha}\left(x\right)$ for $\alpha=1$, see equation (15).

To bridge the gap in the interval $0<p<1$, numerous non-convex surrogates of the $\ell_0$ quasi-norm have been proposed (see, for example, Table 1 in [4]). However, existing surrogate functions generally lack adaptability to data. Nevertheless, as shown in [6, 7], selection of penalization function $f(\mathbf{x})$ in sparse NNLS problem can be approached from Bayesian evidence maximization framework, i.e., maximum a-posteriori (MAP) approach, in which case it becomes obvious that selected penalization functions $f(\mathbf{x})$ imply certain statistical properties of the solution vector $\mathbf{x}$. The MAP estimator of $\mathbf{x}$ is obtained from equation (1) as:

$$
\begin{aligned}
\hat{\mathbf{x}} &= \underset{\mathbf{x}}{\arg\max}\; p\left(\mathbf{x}|\mathbf{y}\right) = \underset{\mathbf{x}}{\arg\max}\; p\left(\mathbf{y}|\mathbf{x}\right) p\left(\mathbf{x}\right) \\
&= \underset{\mathbf{x}}{\arg\max} \left[ \log p\left(\mathbf{y}|\mathbf{x}\right) + \log p\left(\mathbf{x}\right) \right]
\end{aligned}
\tag{6}
$$

where $p\left(\mathbf{x}|\mathbf{y}\right)$ is the posterior, $p\left(\mathbf{y}|\mathbf{x}\right)$ is the likelihood related to data fidelity term and $p(\mathbf{x})$ is prior distribution that reflects our statistical knowledge on the solution vector $\mathbf{x}$. Under Gaussian noise assumption and separable prior distribution $p\left(\mathbf{x}\right) = \prod_{m=1}^{M} p\left(x_m\right)$, implying that random variables $\left\{x_m\right\}_{m=1}^{M}$ are statistically independent, the MAP estimate is obtained as solution of the optimization problem:

$$
\hat{\mathbf{x}} = \underset{\mathbf{x} \geq \mathbf{0}}{\arg\min}\; \tfrac{1}{2} \left\| \mathbf{y} - \mathbf{A}\mathbf{x} \right\|_2^2 + \alpha \sum_{m=1}^{M} f\left(x_m\right) \tag{7}
$$

where $f(x)=log\ p(x)$. To enforce sparsity in $\mathbf{x}$ super-gaussian distributions should be enforced on $p(x)$ [17]. As shown in [4], $f\left(\cdot\right)$ which are symmetric, concave and nondecreasing function on $[0, \infty)$ are useful choices in this context. For example, enforcing Laplacian prior $p\left(x\right) = \tfrac{1}{2}\exp\left(-\left|x\right|\right)$ in (7) reproduces LASSO optimization problem (5). In untargeted metabolic profiling problem $\mathbf{x}$ represents proportions of metabolites present in $^1H$ NMR spectra of human urine [18]. Therefore, the exact prior $p(\mathbf{x})$ is unknown. Hence, the meaningful approach is to select a family of super-gaussian priors and using MAP approach (6)/(7) to formulate corresponding deterministic optimization problems. However, for some selected priors corresponding penalty functions $f\left(x\right) = \log p(x)$ may not be easy to calculate in a closed-form expression. On the other side, the sparsity induced penalty functions should correspond with $\ell_p$-norms, $0 \le p \le 1$, where with the slight abuse of notation we also included $\ell_0$ quasi-norm. Nevertheless, it has been pointed out before that closed-form expressions for corresponding proximal operators, necessary in related optimization algorithms, exist only for specific values: $p=1/2$ [14], $p=2/3$ [15], and $p=1$ [16]. This represents motivation to formulate sparse data adaptive NNLS problem:

$$\min_{\mathbf{x} \ge \mathbf{0}} \frac{1}{2} \left\| \mathbf{y} - \mathbf{A}\mathbf{x} \right\|_2^2 + \alpha f_{\sigma,n}(\mathbf{x}) \tag{8}$$

where we propose the following surrogate function for the $\ell_0$ quasi-norm:

$$f_{\sigma,n}(x) = 1 - \mathrm{e}^{-\sigma |x|^n} \; n \ge 1, \sigma > 0. \tag{9}$$

For $n=1$, function (1) was proposed in [4], surrogate function no. 3, as a weakly convex surrogate for the $\ell_0$ quasi-norm. Different than NNLS algorithms [19, 1], the NNLS method (8) imposes sparsity constraint on $\mathbf{x}$, in a form of (9) which is also data-adaptive through selection of parameters $\sigma$ and $n$. To implement nonnegativity constraint on $\mathbf{x}$ we introduce an indicator function in (8):

$$\min_{\mathbf{x}} \frac{1}{2} \left\| \mathbf{y} - \mathbf{A}\mathbf{x} \right\|_2^2 + \iota_C(\mathbf{x}) + \alpha f_{\sigma,n}(\mathbf{x}) \tag{10}$$

with $C = \mathbb{R}_+^M$ and:

$$\iota_C(\mathbf{x}) = \begin{cases} 0 & \mathbf{x} \in \mathbb{R}_+^M \\ \infty & \mathbf{x} \notin \mathbb{R}_+^M \end{cases}. \tag{11}$$

Optimization problem (10) can be solved efficiently using the proximal gradient method (PGM), [20], yielding objective:

$$\begin{aligned} &\min_{\mathbf{x},\mathbf{y}} \frac{1}{2} \left\| \mathbf{y} - \mathbf{A}\mathbf{x} \right\|_2^2 + \alpha f_{\sigma,n}(\mathbf{x}) + \iota_C(\mathbf{z}) \\ &s.t. \; \mathbf{x} = \mathbf{z}. \end{aligned} \tag{12}$$

The general update step of the PGM for solving (12) takes the form:

$$\mathbf{x}^{k+1} = P_C \left( prox_{f_{\delta,n}}^{\alpha} \left( \mathbf{x}^k - t_k \nabla h \left( \mathbf{x}^k \right) \right) \right) \tag{13}$$

where in (13) $h(\mathbf{x}) = \frac{1}{2}\left\|\mathbf{Ax}-\mathbf{y}\right\|_2^2$ and $\nabla h(\mathbf{x}) = \mathbf{Ax}-\mathbf{y}$. $t_k$ is fixed step size that is set as [20]:

$$t_k = t = \frac{1}{L}, \quad L = \lambda_{\max}\left(\mathbf{A}^{\mathrm{T}}\mathbf{A}\right) \tag{14}$$

where $L$ represents the Lipschitz constant of $h(\mathbf{x}) = \frac{1}{2}\left\|\mathbf{Ax}-\mathbf{y}\right\|_2^2$. We now define the proximity operator of closed proper lower semi-continuous function $f:\mathbb{R}^M \rightarrow \mathbb{R} \cup \infty$ as [20, 21, 22]:

$$prox_f^{\alpha}(\mathbf{x}) = \underset{\mathbf{u}}{\arg\min}\left(\alpha f(\mathbf{u}) + \frac{1}{2}\left\|\mathbf{u}-\mathbf{x}\right\|^2\right) \tag{15}$$

To simplify notation, we use $T_f(x,\alpha) \triangleq prox_f^{\alpha}(x)$. Since in (12) we imposed nonnegativity constraint on $\mathbf{z}$, by using (15) projection (13) becomes:

$$\mathbf{x}^{k+1} = \max\left(0, T_{f_{\sigma,n}}\left(\mathbf{x}^k - t_k \nabla h\left(\mathbf{x}^k\right), \alpha\right)\right) \tag{16}$$

For $n=1$, an analytical expression for proximal operator $T_{f_{\sigma,1}}(x,\alpha)$ is provided in [23]. Because $\lim\limits_{|x|\to\infty} f_{\sigma,n}(x) = 1$, the proximal operator $T_{f_{\sigma,1}}(x,\alpha)$ is unbiased. For $n>1$, no closed-form solution exists for the corresponding proximal operator. To address this, we derived a novel numerical method for its computation in [24]. The algorithm is stopped when the following stopping criteria are satisfied:

$$\frac{\left\|\mathbf{x}^{k+1}-\mathbf{x}^k\right\|}{\left\|\mathbf{x}^k\right\|} \leq \varepsilon \tag{17}$$

where $\varepsilon$ is the small positive constant. In our setting we set $\varepsilon=10^{-10}$. The optimization procedure of PGM-based data-adaptive nonnegative least squares is summarized in the Algorithm S1. We coin the algorithm PGM-DA-NNLS.

**Algorithm S1**. The PGMM-DA-NNLS algorithm.

*Inputs*: $\mathbf{y} \in \mathbb{R}^N$, $\mathbf{A} \in \mathbb{R}^{N \times M}$, $\alpha$, $\varepsilon=10^{-10}$, $\sigma$, $n$

1. Set $k=1$. step size in (14): $t = 1/\lambda_{\max}\left(\mathbf{A}^{\mathrm{T}}\mathbf{A}\right)$. $\mathbf{y} \leftarrow \mathbf{y}/\left\|\mathbf{y}\right\|$.

2. Calculate residual $\mathbf{r}^k=\mathbf{Ax}^k-\mathbf{y}$.

3. Calculate gradient $\nabla h\left(\mathbf{x}^k\right) = \mathbf{A}^{\mathrm{T}}\mathbf{r}^k$.

4. Calculate step $\mathbf{s}^k = \mathbf{x}^k - t\nabla h\left(\mathbf{x}^k\right)$.

5. Calculate $\mathbf{x}^{k+1}$ from nonnegative projection with proximal mapping in (16):

$$\mathbf{x}^{k+1}=\max\left(0, T_{f_{\sigma,n}}\left(\mathbf{s}^k, \alpha\right)\right)$$

6. **if** $\frac{\left\|\mathbf{x}^{k+1}-\mathbf{x}^k\right\|}{\left\|\mathbf{x}^k\right\|} \leq \varepsilon$

   Go to step 7.

   **else**

   Update $k=k+1$

   Go to step 2.

   **end**

7. Output: $\mathbf{x}_{opt} = \mathbf{x}^{k+1}$ .

Fast proximal gradient method (FISTA), [20], can be used to speed up the PGM-DA-NNLS algorithm. With reference to problem (10)/(12) we generate solution at iteration $k+1$ as:

$$\mathbf{x}^{k+1}=\max\left(0, T_{f_{\sigma,n}}\left(\mathbf{z}^k - \frac{1}{L}\nabla h\left(\mathbf{z}^k\right), \alpha\right)\right) \tag{18}$$

where $\mathbf{z}^0=\mathbf{0}$. We now set:

$$t_{k+1} = \frac{1+\sqrt{1+4t_k^2}}{2} \tag{19}$$

where $t_1=t_0=1$. We compute $\mathbf{z}^{k+1}$ as:

$$\mathbf{z}^{k+1} = \mathbf{x}^{k+1} + \left(\frac{t_{k-1}}{t_{k+1}}\right)\left(\mathbf{x}^{k+1} - \mathbf{x}^k\right) . \tag{20}$$

We summarize the FISTA-DA-S-NNLS in Algorithm S2.

**Algorithm S2**. The FISTA-DA-S-NNLS algorithm.

*Inputs*: $\mathbf{y} \in \mathbb{R}^N$ , $\mathbf{A} \in \mathbb{R}^{N \times M}$, $\alpha$, $\varepsilon=10^{-10}$, $\sigma$, $n$

1. Set $k=0$. $t_1=t_0=1$. $\mathbf{x}^0=\mathbf{z}^0=\mathbf{0}$. Step size in (11): $1/L = 1/\lambda_{\max}\left(\mathbf{A}^{\mathrm{T}}\mathbf{A}\right)$. $\mathbf{y} \leftarrow \mathbf{y}/\left\|\mathbf{y}\right\|$.

2. Calculate residual $\mathbf{r}^k=\mathbf{A}\mathbf{y}^k\mathbf{-y}$.

3. Calculate gradient $\nabla h\left(\mathbf{z}^k\right) = \mathbf{A}^{\mathrm{T}}\mathbf{r}^k$.

4. Calculate step $\mathbf{s}^k = \mathbf{z}^k - \frac{1}{L}\nabla h\left(\mathbf{z}^k\right)$.

5. Calculate $\mathbf{x}^{k+1}$ from nonnegative projection with proximal mapping in (18).

6. Set: $t_{k+1} = \frac{1+\sqrt{1+4t_k^2}}{2}$.

7. Compute $\mathbf{z}^{k+1}$ according to (20).

8. ***if*** $\frac{\left\| \mathbf{x}^{k+1} - \mathbf{x}^{k} \right\|}{\left\| \mathbf{x}^{k} \right\|} \leq \varepsilon$

   Go to step 7.

   **else**

   Update $k=k+1$

   Go to step 2.

   **end**

9. *Output*: $\mathbf{z}_{opt} = \mathbf{z}^{k+1}$ .

## References

1. R. Lawson and C. Hanson. Solving least squares problems. SIAM Classics in Applied Mathematics, 1987.

2. A. M. Bruckstein, M. Elad, and M. Zibulevsky, "On the uniqueness of nonnegative sparse solutions to underdetermined systems of equations," *IEEE Transactions on Information Theory,* vol. 54, no. 11, pp. 4813–4820, 2008.

3. D. L. Donoho and J. Tanner, "Sparse nonnegative solution of underdetermined linear equations by linear programming," *Proceedings of the National Academy of Sciences of the United States of America*, vol. 102, no. 27, pp. 9446–9451. 2005. [PubMed: 15976026]

4. L. Chen, X. Gu, "The Convergence Guarantees of a Non-Convex Approach for Sparse Recovery," *IEEE Trans. Sig. Proc.*, vol. 62, no. 15, pp. 3754-3767, 2014.

5. E. J. Candes, M. B. Walkin, S. P. Boyd, "Enhancing Sparsity by reweighted $\ell_1$ minimization," *J. Fourier Anal. and Appl.*, vol. 14, no. 5, pp. 877-905, 2008.

6. R. Giri and B. Rao, "Type I and Type II Bayesian Methods for Sparse Signal Recovery Using Scale Mixtures," *IEEE Transactions on Signal Processing*, vol. 64, no. 13, pp. 3418-3428, 2016.

7. A. Nalci, I. Fedorov, M. Al-Shoukairi, T. T. Liu, and B. D. Rao, "Rectified Gaussian Scale Mixtures and the Sparse Non-Negative Least Squares Problem," *IEEE Trans Signal Process.*, vol. 66, no. 12, pp. 3124–3139, 2018. doi:10.1109/tsp.2018.2824286.

8. R. Tibshirani, “Regression shrinkage and selection via the Lasso,” *J. Roy. Statist. Soc. B (Methodol.)*, pp. 267–288, 1996.

9. D. L. Donoho, “For most large underdetermined systems of linear equations the minimal $\ell_1$-norm solution is also the sparsest solution,” *Commun. Pure Appl. Math.*, vol. 59, no. 6, pp. 797–829, 2006.

10. N. Nadisic, A. Vandaele, N. Gillis and J. Cohen, "Exact Sparse Nonnegative Least Squares," in: Proceeding of 2020 *IEEE International Conference on Acoustics, Speech and Signal Processing (ICASSP)*, pp. 5395-5399, 2020.

11. E. J. Candes, M. B. Walkin, S. P. Boyd, "Enhancing Sparsity by reweighted $\ell_1$ minimization," *J. Fourier Anal. and Appl.*, vol. 14, no. 5, pp. 877-905, 2008.

12. R. Chartrand and W. Yin, “Iteratively reweighted algorithms for compressive sensing,” in *Proc. IEEE Int. Conf. Acoust., Speech, Signal Process. (ICASSP)*, 2008, pp. 3869–3872.

13. Z. Lu, “Iterative reweighted minimization methods for $\ell_p$ regularized unconstrained nonlinear programming,” *Math. Programm.*, vol. 147, no. 1–2, pp. 277–307, 2014.

14. Z. Xu, X. Chang, F. Xu, and H. Zhang, "L-1/2 regularization: a thresholding representation theory and a fast solver", *IEEE Trans. Neural Netw. Learn. Syst*., vol. 135, pp. 1013–1027, 2012.

15. W. Cao, J. Sun, and Z. Xu, "Fast image deconvolution using closed-form thresholding fromulas of $L_q$ ($q = 2/3, 1/2$) regularization," *J. Vis. Commun. Image. Represent.*, vol. ++24, no. 1, pp. 31-41, 2013.

16. F. Chen, L. Shen, and B. W. Suter, “Computing the proximity operator of the $\ell_p$ norm with $0<p<1$,” *IET Signal Process.*, vol. 10, no. 5, pp. 557–565, 2016.

17. M. Filipović, I. Kopriva, "A comparison of dictionary based approaches to inpainting and denoising with an emphasis to independent component analysis learned dictionaries," *Inverse Problems and Imaging*, vol. 5, No. 4, pp. 815-841, 2011.

18. I. Kopriva, I. Jerić, M. P. Hadžija, M. Hadžija, M. Vučić Lovrenčić, "Nonnegative Least Squares Approach to Quantification of $^1H$ Nuclear Magnetic Resonance Spectra of Human Urine," *Analytical Chemistry*, vol. 93, no. 2, pp. 745-751, 2021. https://dx.doi.org/10.1021/acs.analchem.0c02837

19. M. H. van Benthem and M. R. Keenan, "Fast algorithm for the solution of large-scale nonnegativity constrained least squares problem," J. Chemometrics, vol. 18, pp. 441-450, 2004.

20. Beck. A., [First-Order Methods in Optimization], SIAM (2017), Chapter 10 "The Proximal Gradient Method".

21. N. Parikh and S. Boyd, "Proximal algorithms," *Foundations and Trends in Optimization*, vol. 1, pp. 123-231, 2013.

22. J. Bolte, S. Sabach, and M. Teboulle, "Proximal alternating linearized minimization for nonconvex and nonsmooth problems," *Math. Program*., vol. 146, nos. 1–2, pp. 459–494, 2014.

23. M. Malek-Mohammadi, A. Koochakzadeh, M. Babaie-Zadeh, M. Jansson, and C. R. Rojas, "Successive Concave Sparsity Approximation for Compressed Sensing," *IEEE Trans. Sig. Proc.*, vol. 64, no. 21, pp. 5657-5671, 2016.

24. I. Kopriva, “Data-Adaptive Proximal Operator: Demonstration on Low-Rank Sparse Subspace Clustering,” In: *2026 IEEE International Conference on Acoustics, Speech and Signal Processing (ICASSP 2026)*, pp. 5501-5505, May 4-8, Barcelona, Spain. doi.org/10.1109/ICASSP55912.2026.11462628

25. M. Slawski and M. Hein, " Non-negative least squares for high-dimensional linear models: Consistency and sparse recovery without regularization", *Electronic Journal of Statistics,* vol. 7, pp. 3004-3056, 2013.

26. D. Kim, S. Sra, and I. S. Dhilon, "Tackling Box-Constrained Optimization via a New Projected Quasi-Newton Approach", *SIAM Journal of Scientific Computing*, vol. 32, pp. 3548-3563, 2010.

# SCENARIOS TO VALIDATE

We consider data adapted sparse nonnegative least squares (DA-S-NNLS) problem (8) with data adaptable constraint $f_{\sigma,n}(x)$ in (9). In related untargeted metabolic profiling problem, we consider the two criteria that have to be satisfied by proposed DA-S-NNLS algorithm implemented by Algorithm S2 (FISTA-DA-S-NNLS):

**Criterion 1**. T2DM discriminative metabolites selected by any specific scenario of the FISTA-DA-S-NNLS algorithm must contain hippuric acid, thiamine and 2,5-dihydroxybenzonic acid because their presence in $1^H$ NMR spectra of urine was confirmed by independent HPLC-MS/MS method in [18].

**Criterion 2**. T2DM discriminative metabolites selected by any specific scenario of the FISTA-DA-S-NNLS algorithm must increase the value of total fit when compared with the total fits using Lawson-Hanson (LH) S-NNLS algorithm [1], positive modification of the LARS algorithm (PLARS) [25], and projected quasi-Newton (PQN) algorithm [26], on the old version of the library with 210 pure components (with 70 of the related to T2DM). The total fit must also increase when LH, PLARS and PQN versions of the S-NNLS algorithm are applied with the new library of 348 pure components (with approximately 208 related to T2DM). The reason is that new library was specifically expanded with the pure components (metabolite) known to be related to T2DM and contained in human urine. Thus, classical S-NNLS algorithms such as LH, PLARS and PQN as well as newly proposed DA-S-NNLS have to identify new metabolites related to T2DM which in return have to increase the value of total fit. This will demonstrate experimental confirmation that proposed library-based approach to untargeted profiling is theoretically sound.

Proper tuning of the regularization constant $\alpha$ in (8) is important for performance of DA-S-NNLS algorithm. We propose two options: (1) tune value of $\alpha$ for all selected regularization functions $f_{\sigma,n}(x)$ in (9) and all data samples ($^1H$ NMR spectra of huma urine of T2DM group and control group) such that:

$$\alpha = \alpha_0 \left\| \mathbf{y} \right\|_2 \tag{21}$$

and $\alpha_0$ is a constant to be tuned; (2) $\alpha$ is constant to be tuned and every sample is normalized:

$$\begin{array}{l} \alpha = const. \\ \mathbf{y} \leftarrow \mathbf{y} / \left\| \mathbf{y} \right\|_2 \end{array}. \tag{22}$$

Regarding selection of $\sigma$ and $n$ we consider several interesting scenarios. Our motivation is to select them such that corresponding penalties $f_{\sigma,n}(x)$ interpolate between $\ell_0$ quasi-norm and $\ell_1$ norm. Corresponding proximal operators $T_{f_{\sigma,n}}(x,\alpha) \triangleq prox_{f_{\sigma,n}}^{\alpha}(x)$ obtained as solutions of the variational equations (15) should then threshold small values of $x$ according to prior distribution $p(x)$ which induced $f_{\sigma,n}(x)$ in (9) but it is actually unknown.

**Scenario 1**. The assertion is that in general the regularization constant $\alpha$ can also be a function of $\sigma$. Let us suppose that $\alpha(\sigma) = \alpha \times 1/\sigma$. That yields modified version of the DA-S-NNLS problem (10) with the regularization function $\left(\frac{1}{\sigma}\right) f_{\sigma,n}(x)$. It is easy to show that $\lim_{\sigma \to 0} \left(\frac{1}{\sigma}\right) f_{\sigma,1}(x) = |x|$. Thus, $\lim_{\sigma \to 0} prox_{\frac{1}{\sigma} f_{\sigma,1}}^{\alpha}(x) = \text{sign}(x) \max(|x| - \alpha, 0)$ which is the soft-thresholding operator. Thus, in scenario 1 we propose regularization with $\left(\frac{1}{\sigma}\right) f_{\sigma,n}(x)$, $n=1$, $\sigma \rightarrow 0$. This scenario is equivalent to $\ell_1$-norm constrained NNLS. Note, however, that $\alpha$ can be tuned using two strategies explained above.

**Scenario 2**. Also:

$$\lim_{\sigma \to \infty} \left(\tfrac{1}{\sigma}\right) f_{\sigma,1}(x) = \begin{cases} 0 & x = 0 \\ \approx \frac{1}{\sigma} \to 0 & x \neq 0 \end{cases}.$$

Thus, $\lim_{\sigma \to \infty} prox^{\alpha}_{\frac{1}{\sigma} f_{\sigma,1}}(x)$ behaves like hard thresholding operator with thresholding region that is dependent on $\sigma$ such that $prox^{\alpha}_{\frac{1}{\sigma} f_{\sigma,1}}(x) \approx x$ for $\sigma >> 0$.

**Scenario 3**. $\lim_{\sigma \to \infty} prox^{\alpha}_{f_{\sigma,1}}(x) = \begin{cases} 0 & x = 0 \\ 1 & x \neq 0 \end{cases}$ represents hard-thresholding operator.

**Scenarios 4 to 8**. Interpolations between soft thresholding and hard thresholding. As can be seen in Figure S2 scenarios 4 to 6 yield biased (over-penalized) estimates of $x$.

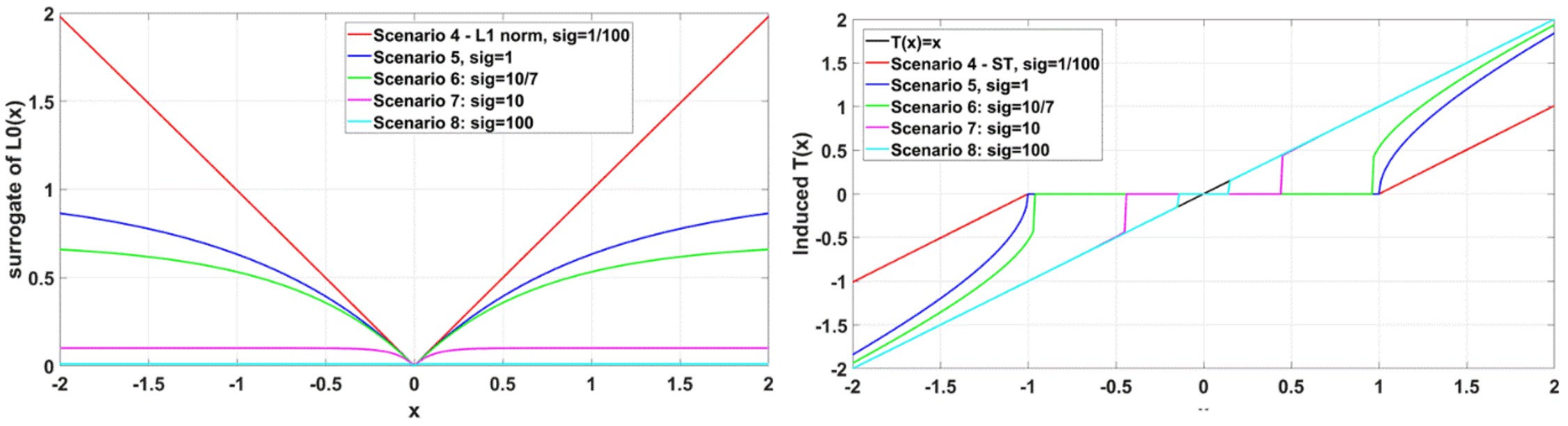

**Figure S2**. (Left) Surrogate function $(1/\sigma) f_{\sigma,1}(x)$. (Right) Proximity operators $T(x) = prox^{\alpha}_{\frac{1}{\sigma} f_{\sigma,1}}(x)$, $\alpha$=1, corresponding to $\frac{1}{\sigma} f_{\sigma,1}(x)$ surrogate functions. $\sigma \in$ {1/100, 1, 10/7, 10, 100}.

**Scenarios 9 and 10**. Interpolations between hard thresholding and $\ell_p$-norm thresholding operators. As can be seen in Figure S3 scenarios 4 to 6 yield biased (over-penalized) estimates of $x$.

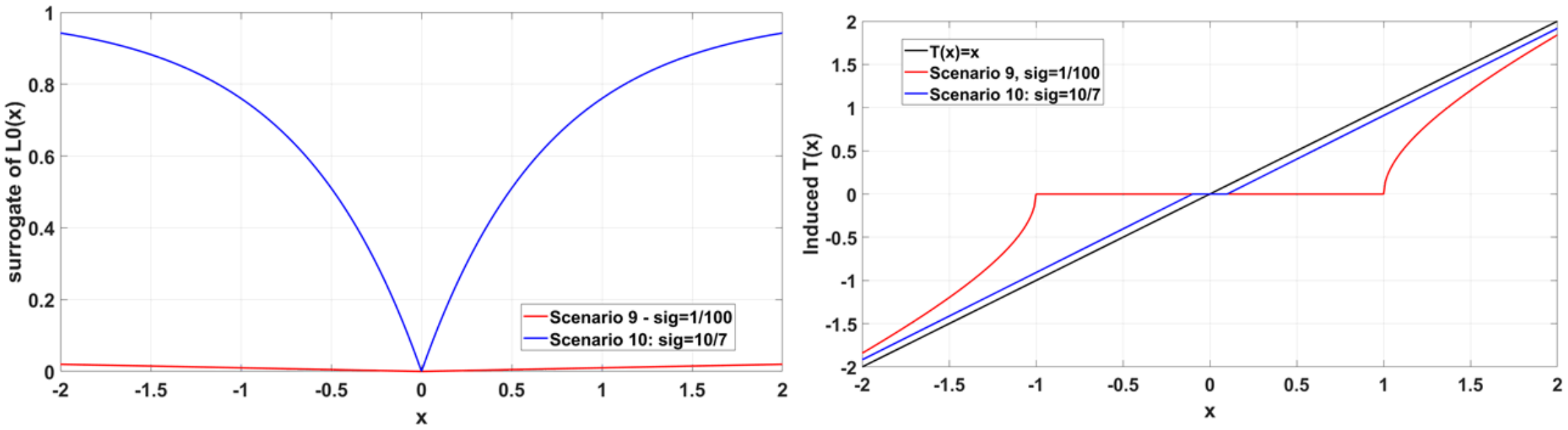

**Figure S3**. (Left) Surrogate function $f_{\sigma,1}(x)$. (Right) Proximity operators $T(x) = prox_{f_{\sigma,1}}^{\alpha}(x)$ corresponding to $f_{\sigma,1}(x)$ surrogate functions left. $\alpha$=1. $\sigma \in$ {1/100, 10/7}.

**Scenarios 11 to 16**. As can be seen from Figures 2 and 3, $f_{\sigma,1}(x)$ stands for the robust surrogate of the $\ell_0$ quasi-norm, i.e., $\lim_{|x| \to \infty} f_{\sigma,1}(x) = const.$. It is also seen that by changing $\sigma$ we control "the stopband" of the proximity operator $prox_{f_{\sigma,1}}^{\tau}(x)$. However, within "the stopband" the proximity operator $prox_{f_{\sigma,1}}^{\alpha}(x)$ eliminates all the values completely. It can be seen that for smaller values of $\sigma$, $f_{\sigma,1}(x)$ amplifies less the non-zero values, and "the stopband" of the corresponding proximity operator $prox_{f_{\sigma,1}}^{\alpha}(x)$ is narrower. For $\frac{1}{\sigma} f_{\sigma,1}(x)$ such behavior is obtained by the increased values of $\sigma$. This is good behavior for sparse corruptions such as those distributed according to the Laplace distribution. We illustrate this situation in Figure S4 for: normal distribution with probability density function (pdf) $p(x) = \frac{1}{\sigma\sqrt{2\pi}} \exp\left(-\frac{(x-\mu)^2}{2\sigma^2}\right)$ and $\mu$=0, $\sigma$=1; Laplace distribution $p(x) = \frac{1}{2b} \exp\left(-\frac{|x-\mu|}{b}\right)$ and $\mu$=0, $b$=1; and Cauchy distribution for $p(x) = \frac{1}{\pi\gamma} \left(\frac{\gamma^2}{(x-\mu)^2+\gamma^2}\right)$ and $\mu$=0, $\gamma$=1. That could be a good candidate for the robust surrogate of the $\ell_0$ quasi-norm, because the $\ell_0$ quasi-norm is too sensitive to the presence of small noisy values. In other words, $prox_{f_{\sigma,1}}^{\alpha}(x)$ or $prox_{\frac{1}{\sigma} f_{\sigma,1}}^{\alpha}(x)$ will suppress less the larger values, which in case of the sparsely distributed corruptions are less probable to occur. On the other side, if the corruptions are normally distributed one would like to change the value of $\sigma$ in the opposite direction in order to increase "the stopband" of the proximity operators. As can be seen from the Figure S2, that can be achieved very efficiently with $prox_{\frac{1}{\sigma} f_{\sigma,1}}^{\alpha}(x)$.

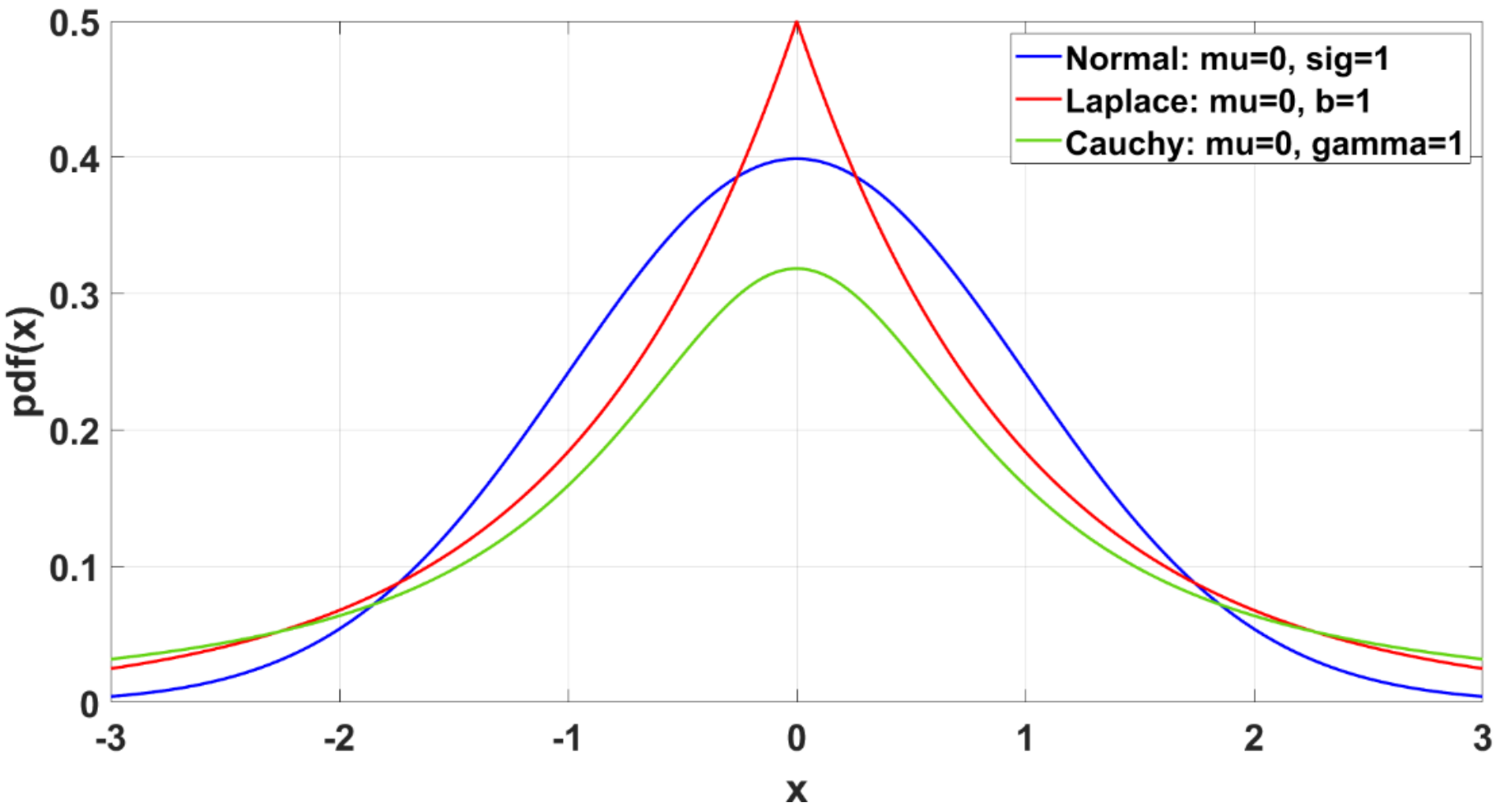

**Figure S4**. Probability density functions (pdf's) of normal, Laplace and Cauchy distributions in respective order: $pdf(x)=\frac{1}{\sigma\sqrt{2\pi}}\exp\left(-\frac{(x-\mu)^2}{2\sigma^2}\right)$, $pdf(x)=\frac{1}{2b}\exp\left(-\frac{|x-\mu|}{b}\right)$ and $pdf(x)=\frac{1}{\pi\gamma}\left(\frac{\gamma^2}{(x-\mu)^2+\gamma^2}\right)$.

As can be seen from Figure S4, probabilities for values of $x$ are continuous. However, as can be seen from Figures S2 and S3, the character of the various proximity operators is discrete. That is especially the case in "the stopband" regions. Hence, one would like to have continuous character of the proximity operators such that the suppression level is, if possible, proportional to the probability of occurrence of the values of the random variable $x$. The question is whether such proximity operator can be designed (learned)? Herein, we offer the affirmative answer to this question. We provide in Figure S5 illustrations for several "interesting cases". Scenario 11 to 14 could be appropriate for suppression of errors with distributions ranging from normal to Cauchy, as it is illustrated in Figure S4. Scenario 15 could be appropriate for highly sparse (spiky) distribution such as the Laplace distribution shown in Figure S4. Scenario 16 could be appropriate for less sparse (spiky) distribution such as the Cauchy distribution shown in Figure S4.

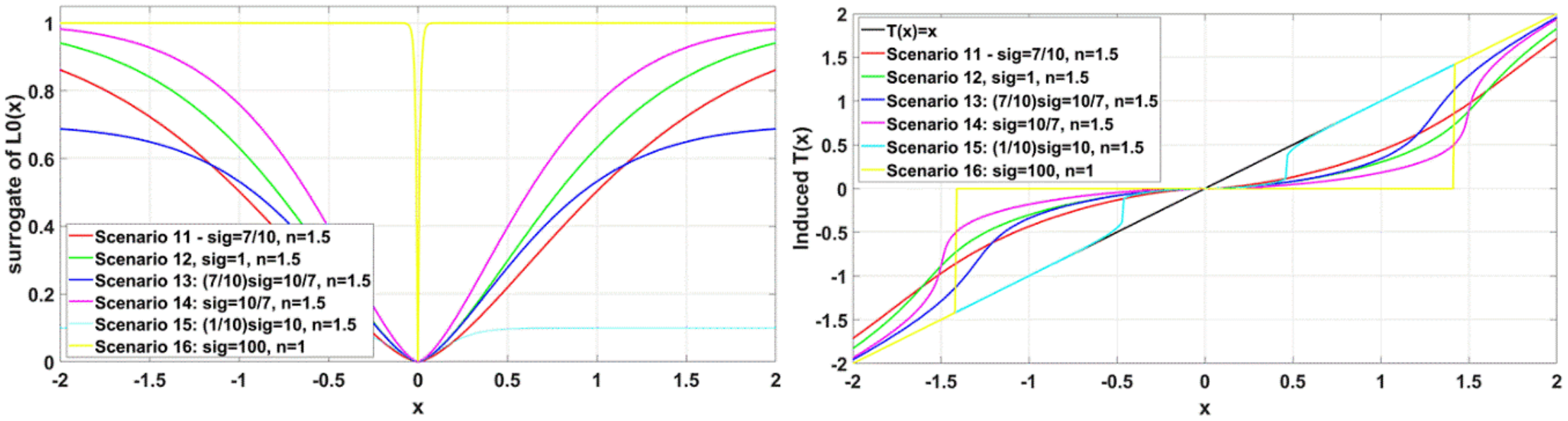

**Figure S5**. Scenarios 11 to 16 refer respectively to $\ell_0$-surrogate functions $f_{\frac{7}{10},1.5}(x)$, $f_{1,1.5}(x)$, $\frac{7}{10} f_{\frac{10}{7},1.5}(x)$, $f_{\frac{10}{7},1.5}(x)$, $\frac{1}{10} f_{10,1.5}(x)$ and $f_{100,1}(x)$.

**Scenarios 17 to 22**. The surrogate function $f_{\sigma,n}(x)$ is further shown in Figure 6 for several combinations of $\sigma$ and $n$. As can be seen by $\sigma$ the width of the approximation is controlled and by $n$ the slope of the approximation is controlled. The surrogate function $f_{\sigma,n}(x)$ suppresses small values around zero and thereby reduces sensitivity to the noise which is the weakness of the $\ell_0$. The surrogate function $f_{\sigma,n}(x)$ also suppresses influence of large errors by limiting them to 1. In comparison with the surrogate functions shown in Fig. S3, $f_{\sigma,n}(x)$ can better suppress small values around zero and faster suppress larger values.

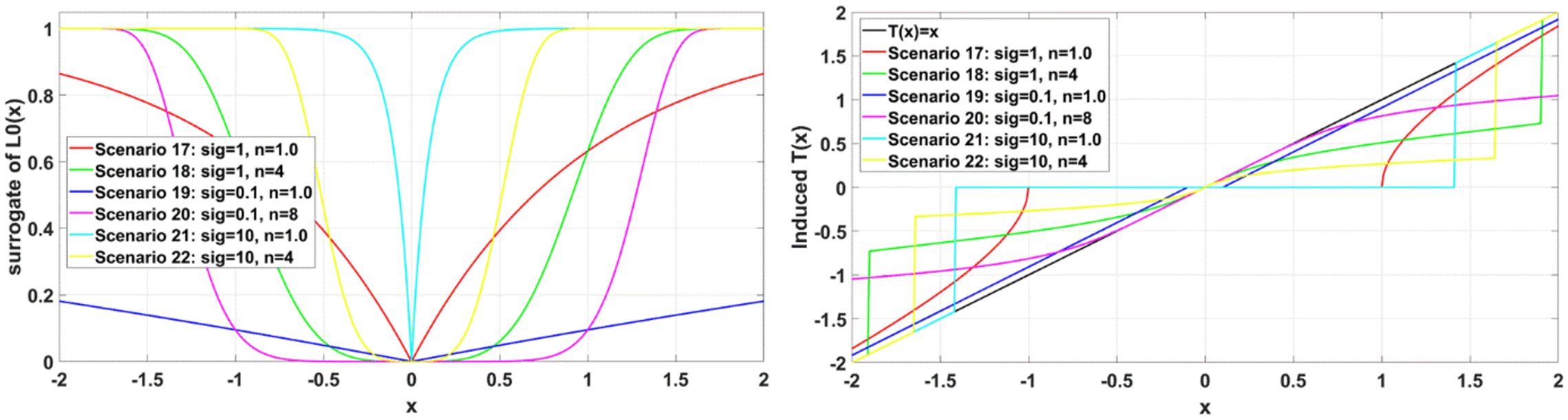

**Figure S6.** (Left) $f_{\sigma,n}(x)$: proposed surrogate function for $\ell_0$; (Right) corresponding proximal operators.

In all scenarios outlined above regularization constant in (1) was set to $\alpha$=1. However, it is clear that "bandwidth" of proximal operator $prox_{f_{\sigma,n}}^{\alpha}(x)$ is, in addition to $\sigma$ and $n$, also determined by $\alpha$, see step 5 and equation (18) in Algorithm S2. To provide wide range of adaptability we evaluated value of the regularization constant $\alpha_0$ in (21) and $\alpha$ in (22) the set $\alpha \in \{10^{-20}, 10^{-19}, ..., 10^{-1}, 1\}$ when solving (8)/(10). According to Table S2, $\alpha_0=10^{-10}$ in (21) and $\alpha=10^{-20}$ in (22).

**Table S2**. Validation of DANNLS algorithm under 22 scenarios and two choices of regularization constant.

| **Scenario** | $\alpha$ | Total fit | Targets found |
|---|---|---|---|
| 1 | $10^{-20}$ | T2DM: 14.55±5.92<br>Control: 11.01±3.50 | hippuric acid<br>thiamine<br>2,5-dihydroxybenzoic acid |
| 1 | $10^{-10}\times\lvert\mathbf{y}\rvert_2$ | T2DM: 14.46±5.90<br>Control: 10.91±3.48 | hippuric acid<br>thiamine<br>2,5-dihydroxybenzoic acid |
| 2 | $10^{-20}$ | T2DM: 14.55±5.92<br>Control: 11.01±3.50 | hippuric acid<br>thiamine<br>2,5-dihydroxybenzoic acid |
| 2 | $10^{-10}\times\lvert\mathbf{y}\rvert_2$ | T2DM: 14.46±5.91<br>Control: 10.97±3.49 | hippuric acid<br>thiamine<br>2,5-dihydroxybenzoic acid |
| 3 | $10^{-20}$ | T2DM: 14.55±5.92<br>Control: 11.01±3.50 | hippuric acid<br>thiamine<br>2,5-dihydroxybenzoic acid |
| 3 | $10^{-10}\times\lvert\mathbf{y}\rvert_2$ | T2DM: 14.46±5.91<br>Control: 10.97±3.49 | hippuric acid<br>thiamine<br>2,5-dihydroxybenzoic acid |
| 4 | $10^{-20}$ | T2DM: 14.55±5.92<br>Control: 11.01±3.50 | hippuric acid<br>thiamine<br>2,5-dihydroxybenzoic acid |
| 4 | $10^{-10}\times\lvert\mathbf{y}\rvert_2$ | T2DM: 14.46±5.90<br>Control: 10.91±3.48 | hippuric acid<br>thiamine<br>2,5-dihydroxybenzoic acid |
| 5 | $10^{-20}$ | T2DM: 14.55±5.92<br>Control 11.01±3.50 | hippuric acid<br>thiamine<br>2,5-dihydroxybenzoic acid |
| 5 | $10^{-10}\times\lvert\mathbf{y}\rvert_2$ | T2DM: 14.45±5.90<br>Control: 10.92±3.48 | hippuric acid<br>thiamine<br>2,5-dihydroxybenzoic acid |
| 6 | $10^{-20}$ | T2DM: 14.55±5.92<br>Control: 11.01±3.50 | hippuric acid<br>thiamine<br>2,5-dihydroxybenzoic acid |
| 6 | $10^{-10}\times\lvert\mathbf{y}\rvert_2$ | T2DM: 14.46±5.90<br>Control: 10.93±3.48 | hippuric acid<br>thiamine<br>2,5-dihydroxybenzoic acid |
| 7 | $10^{-20}$ | T2DM: 14.55±5.92<br>Control: 11.01±3.50 | hippuric acid<br>thiamine<br>2,5-dihydroxybenzoic acid |
| 7 | $10^{-10}\times\lvert\mathbf{y}\rvert_2$ | T2DM: 14.46±5.90 | hippuric acid |
| | | Control: 10.95±3.48 | thiamine<br>2,5-dihydroxybenzoic acid |
| 8 | $10^{-20}$ | T2DM: 14.55±5.92<br>Control: 11.01±3.50 | hippuric acid<br>thiamine<br>2,5-dihydroxybenzoic acid |
| 8 | $10^{-10}\times\lvert\mathbf{y}\rvert_2$ | T2DM: 14.46±5.91<br>Control: 10.96±3.49 | hippuric acid<br>thiamine<br>2,5-dihydroxybenzoic acid |
| 9 | $10^{-20}$ | T2DM: 14.55±5.92<br>Control: 11.01±3.50 | hippuric acid<br>thiamine<br>2,5-dihydroxybenzoic acid |
| 9 | $10^{-10}\times\lvert\mathbf{y}\rvert_2$ | T2DM: 14.46±5.90<br>Control: 10.92±3.48 | hippuric acid<br>thiamine<br>2,5-dihydroxybenzoic acid |
| 10 | $10^{-20}$ | T2DM: 14.55±5.92<br>Control: 11.01±3.50 | hippuric acid<br>thiamine<br>2,5-dihydroxybenzoic acid |
| 10 | $10^{-10}\times\lvert\mathbf{y}\rvert_2$ | T2DM: 14.46±5.90<br>Control: 10.92±3.48 | hippuric acid<br>thiamine<br>2,5-dihydroxybenzoic acid |
| 11 | $10^{-20}$ | T2DM: 14.55±5.92<br>Control: 11.01±3.50 | hippuric acid<br>thiamine<br>2,5-dihydroxybenzoic acid |
| 11 | $10^{-10}\times\lvert\mathbf{y}\rvert_2$ | T2DM: 14.55±5.92<br>Control: 11.01±3.50 | hippuric acid<br>thiamine<br>2,5-dihydroxybenzoic acid |
| 12 | $10^{-20}$ | T2DM: 14.55±5.92<br>Control: 11.01±3.50 | hippuric acid<br>thiamine<br>2,5-dihydroxybenzoic acid |
| 12 | $10^{-10}\times\lvert\mathbf{y}\rvert_2$ | T2DM: 14.55±5.92<br>Control: 11.01±3.50 | hippuric acid<br>thiamine<br>2,5-dihydroxybenzoic acid |
| 13 | $10^{-20}$ | T2DM: 14.55±5.92<br>Control: 11.01±3.50 | hippuric acid<br>thiamine<br>2,5-dihydroxybenzoic acid |
| 13 | $10^{-10}\times\lvert\mathbf{y}\rvert_2$ | T2DM: 14.55±5.92<br>Control 11.01±3.50 | hippuric acid<br>thiamine<br>2,5-dihydroxybenzoic acid |
| 14 | $10^{-20}$ | T2DM: 14.55±5.96<br>Control:11.01±3.53 | hippuric acid<br>thiamine<br>2,5-dihydroxybenzoic acid |
| 14 | $10^{-10}\times\lvert\mathbf{y}\rvert_2$ | T2DM: 14.55±5.96<br>Control:11.01±3.53 | hippuric acid<br>thiamine<br>2,5-dihydroxybenzoic acid |
| 15 | $10^{-20}$ | T2DM: 14.55±5.92<br>Control: 11.01±3.50 | hippuric acid<br>thiamine<br>2,5-dihydroxybenzoic acid |
| 15 | $10^{-10}\times\lvert\mathbf{y}\rvert_2$ | T2DM: 14.55±5.92<br>Control: 11.01±3.50 | hippuric acid<br>thiamine<br>2,5-dihydroxybenzoic acid |
| 16 | $10^{-20}$ | T2DM: 14.55±5.92<br>Control: 11.01±3.50 | hippuric acid<br>thiamine<br>2,5-dihydroxybenzoic acid |
| 16 | $10^{-10}\times\lvert\mathbf{y}\rvert_2$ | T2DM: 14.45±5.90 | hippuric acid |
| | | Control: 10.96±3.49 | thiamine<br>2,5-dihydroxybenzoic acid |
| 17 | $10^{-20}$ | T2DM: 14.55±5.92<br>Control: 11.01±3.50 | hippuric acid<br>thiamine<br>2,5-dihydroxybenzoic acid |
| 17 | $10^{-10}\times\lvert\mathbf{y}\rvert_2$ | T2DM: 14.45±5.90<br>Control: 10.92±3.48 | hippuric acid<br>thiamine<br>2,5-dihydroxybenzoic acid |
| 18 | $10^{-20}$ | T2DM: 14.55±5.92<br>Control: 11.01±3.50 | hippuric acid<br>thiamine<br>2,5-dihydroxybenzoic acid |
| 18 | $10^{-10}\times\lvert\mathbf{y}\rvert_2$ | T2DM: 14.55±5.92<br>Control: 11.01±3.50 | hippuric acid<br>thiamine<br>2,5-dihydroxybenzoic acid |
| 19 | $10^{-20}$ | T2DM: 14.55±5.92<br>Control: 11.01±3.50 | hippuric acid<br>thiamine<br>2,5-dihydroxybenzoic acid |
| 19 | $10^{-10}\times\lvert\mathbf{y}\rvert_2$ | T2DM: 14.46±5.90<br>Control: 10.91±3.48 | hippuric acid<br>thiamine<br>2,5-dihydroxybenzoic acid |
| 20 | $10^{-20}$ | T2DM: 14.55±5.92<br>Control: 11.01±3.50 | hippuric acid<br>thiamine<br>2,5-dihydroxybenzoic acid |
| 20 | $10^{-10}\times\lvert\mathbf{y}\rvert_2$ | T2DM: 14.55±5.92<br>Control: 11.01±3.50 | hippuric acid<br>thiamine<br>2,5-dihydroxybenzoic acid |
| 21 | $10^{-20}$ | T2DM: 14.46±5.92<br>Control: 11.01±3.50 | hippuric acid<br>thiamine<br>2,5-dihydroxybenzoic acid |
| 21 | $10^{-10}\times\lvert\mathbf{y}\rvert_2$ | T2DM: 14.46±5.90<br>Control: 10.95±3.48 | hippuric acid<br>thiamine<br>2,5-dihydroxybenzoic acid |
| 22 | $10^{-20}$ | T2DM: 14.46±5.92<br>Control: 11.01±3.50 | hippuric acid<br>thiamine<br>2,5-dihydroxybenzoic acid |
| 22 | $10^{-10}\times\lvert\mathbf{y}\rvert_2$ | T2DM: 14.55±5.92<br>Control: 11.01±3.50 | hippuric acid<br>thiamine<br>2,5-dihydroxybenzoic acid |

**Table S3.** Total fits and paired *rank sum* test of statistical significance at 95% confidence level ($p \leq 0.05$) for LH, PLARS and PQN S-NNLS algorithms on old library (210 pure components) and new (348 pure components) library.

| **Library** | **Group** | **LH** | **PLARS** | **PQN** |
| --- | --- | --- | --- | --- |
| New | T2DM | 12.48±5.48 | 14.35±6.20 | 14.61±5.99 |
| | Control | 8.78±3.69 | 10.87±3.74 | 11.10±3.56 |
| Old | T2DM | 12.50±5.40 | 12.50±5.40 | 12.50±5.40 |
| | Control | 8.42±3.21 | 8.41±3.22 | 8.43±3.20 |
| *p*-value | T2DM | 0.9572 | 0.0895 | **0.0409** |
| | Control | 0.2383 | **0.0372** | $\mathbf{2.94×10^{-6}}$ |

**Table S4**. Paired *rank sum* tests of statistical significance for total fits at 95% confidence level ($p \leq 0.05$) between DA-S-NNLS algorithms (22 scenarios for penalty function and 2 scenarios for regularization constant) on new library (348 pure components) and PQN S-NNLS algorithm on old library (210 pure components).

| | **Group** | $\alpha=10^{-10}×\lvert\mathbf{y}\rvert$ | $\alpha=10^{-20}$ |
| --- | --- | --- | --- |
| Scenario 1 | T2DM | $5.77×10^{-2}$ | $4.59×10^{-2}$ |
| | Control | $9.64×10^{-6}$ | $5.11×10^{-6}$ |
| Scenario 2 | T2DM | $5.77×10^{-2}$ | $4.60×10^{-2}$ |
| | Control | $6.63×10^{-6}$ | $5.11×10^{-6}$ |
| Scenario 3 | T2DM | $5.77×10^{-2}$ | $4.60×10^{-2}$ |
| | Control | $6.63×10^{-6}$ | $5.11×10^{-6}$ |
| Scenario 4 | T2DM | $5.77×10^{-2}$ | $4.60×10^{-2}$ |
| | Control | $9.64×10^{-6}$ | $5.11×10^{-6}$ |
| Scenario 5 | T2DM | $5.77×10^{-2}$ | $4.60×10^{-2}$ |
| | Control | $8.78×10^{-6}$ | $5.11×10^{-6}$ |
| Scenario 6 | T2DM | $5.77×10^{-2}$ | $4.60×10^{-2}$ |
| | Control | $8.58×10^{-6}$ | $5.11×10^{-6}$ |
| Scenario 7 | T2DM | $5.77×10^{-2}$ | $4.60×10^{-2}$ |
| | Control | $7.63×10^{-6}$ | $5.11×10^{-6}$ |
| Scenario 8 | T2DM | $5.77×10^{-2}$ | $4.60×10^{-2}$ |
| | Control | $6.95×10^{-6}$ | $5.11×10^{-6}$ |
| Scenario 9 | T2DM | $5.77×10^{-2}$ | $4.60×10^{-2}$ |
| | Control | $9.64×10^{-6}$ | $5.11×10^{-6}$ |
| Scenario 10 | T2DM | $5.77×10^{-2}$ | $4.60×10^{-2}$ |
| | Control | $8.58×10^{-6}$ | $5.11×10^{-6}$ |
| Scenario 11 | T2DM | $4.60×10^{-2}$ | $4.60×10^{-2}$ |
| | Control | $5.11×10^{-6}$ | $5.11×10^{-6}$ |
| Scenario 12 | T2DM | $4.60×10^{-2}$ | $4.60×10^{-2}$ |
| | Control | $5.11×10^{-6}$ | $5.11×10^{-6}$ |
| Scenario 13 | T2DM | $4.60×10^{-2}$ | $4.60×10^{-2}$ |
| | Control | $5.11×10^{-6}$ | $5.11×10^{-6}$ |
| Scenario 14 | T2DM | $4.60×10^{-2}$ | $4.60×10^{-2}$ |
| | Control | $5.11×10^{-6}$ | $5.11×10^{-6}$ |
| Scenario 15 | T2DM | $4.60×10^{-2}$ | $4.60×10^{-2}$ |
| | Control | $5.36×10^{-6}$ | $5.11×10^{-6}$ |
| Scenario 16 | T2DM | $5.77×10^{-2}$ | $4.60×10^{-2}$ |
| | Control | $6.95×10^{-6}$ | $5.11×10^{-6}$ |
| Scenario 17 | T2DM | $5.77×10^{-2}$ | $4.60×10^{-2}$ |
| | Control | $8.78×10^{-6}$ | $5.11×10^{-6}$ |
| Scenario 18 | T2DM | $4.60×10^{-2}$ | $4.60×10^{-2}$ |
| | Control | $5.11×10^{-6}$ | $5.11×10^{-6}$ |
| Scenario 19 | T2DM | $5.77×10^{-2}$ | $4.60×10^{-2}$ |
| | Control | $9.10×10^{-6}$ | $5.11×10^{-6}$ |
| Scenario 20 | T2DM | $4.60×10^{-2}$ | $4.60×10^{-2}$ |
| | Control | $5.11×10^{-6}$ | $5.11×10^{-6}$ |
| Scenario 21 | T2DM | $5.77×10^{-2}$ | $4.60×10^{-2}$ |
| | Control | $7.64×10^{-6}$ | $5.11×10^{-6}$ |
| Scenario 22 | T2DM | $4.60×10^{-2}$ | $4.60×10^{-2}$ |
| | Control | $5.11×10^{-6}$ | $5.11×10^{-6}$ |

**Table S5.** Overlap between metabolites found at intersection of LH, PLARS and PQN NNLS algorithms (86 metabolites) and DA-S-NNLS algorithm with 22 scenarios and sampled adaptive regularization constant: 83 metabolites.

| **Diabetes discriminative** | | | |
|---|---|---|---|
| **pure component** | **p-value** | **proportion mean [%]** | **proportion std [%]** |
| 1,2-propandiol | 1.0933e-05 | 0.02999 | 0.08064 |
| 1,3-dihydroxyacetone | 5.1044e-05 | 0.05014 | 0.11435 |
| 1-methlyadenosine | 9.8876e-06 | 0.31769 | 0.84099 |
| 2-deoxyadenosine-5’-monophosphate | 6.5390e-07 | 0.19614 | 0.64492 |
| 2’-deoxyinosine | 6.0882e-07 | 2.2389 | 4.53210 |
| 2’-deoxyuridine | 1.3591e-06 | 0.73531 | 1.85790 |
| 2,3,4,6-tetramethyl-D-glucose | 5.5234e-03 | 2.59310 | 6.05500 |
| 2,5-diaminopimelic acid | 2.9238e-05 | 0.33037 | 0.56294 |
| 2,5-dihydroxybenzoic acid | 1.5038e-04 | 0.10275 | 0.23880 |
| 2-Deoxyguanosin-5-monophosphate | 6.4119e-03 | 0.15898 | 0.36062 |
| 2-furoic acid | 8.8900e-03 | 0.05602 | 0.17914 |
| 2-ocetonic acid | 6.5229e-06 | 0.09036 | 0.25733 |
| 2-oxogularic acid | 3.3196e-04 | 0.22173 | 0.89136 |
| 3,4 dihydroxybenzonic acid | 8.9917e-08 | 0.01037 | 0.02405 |
| 3-aminoisobutyric acid | 2.6998e-05 | 0.95356 | 2.67600 |
| 3-hydroxy-5-methoxymandelic acid | 1.9099e-03 | 0.13996 | 0.26193 |
| 3-methylsalicylic acid | 1.6730e-05 | 0.09111 | 0.18563 |
| 3-methylxanthine | 1.5535e-03 | 0.89108 | 2.09510 |
| 4-acetamidobutanoic acid | 1.7001e-03 | 1.06080 | 2.61980 |
| 4-aminohippuric acid | 2.4637e-02 | 0.05257 | 0.29937 |
| 4-midazoleacrylic acid | 1.2401e-03 | 0.01459 | 0.02133 |
| 4-methyl-2-oxovalenic acid | 2.5999e-05 | 0.06604 | 0.11411 |
| 5-Hydroxylysine | 2.4802e-06 | 0.94582 | 2.14920 |
| Acetophenone | 7.2790e-03 | 0.39683 | 2.11500 |
| Asparagine | 1.3404e-02 | 0.03758 | 0.16612 |
| Aspartic acid | 2.8235e-02 | 0.11471 | 0.49812 |
| Cysthatione | 1.6303e-02 | 0.03268 | 0.11852 |
| D-arabinose | 3.5623e-05 | 0.10243 | 0.24398 |
| D-galactose | 1.3404e-02 | 0.20933 | 1.29160 |
| D-glucose | 3.9677e-03 | 0.06464 | 0.21994 |
| D-mannose | 1.0918e-02 | 0.06019 | 0.26123 |
| Dopamine | 3.5249e-06 | 0.11828 | 0.25361 |
| Fumaric acid | 1.5706e-02 | 0.07860 | 0.21686 |
| Glycine | 2.4519e-06 | 0.01728 | 0.03653 |
| Homocysteine | 9.3968e-07 | 0.12667 | 0.38500 |
| Isoferulic acid (P) | 5.4122e-05 | 0.12505 | 0.37423 |
| L-allo-Isoleucine | 1.0451e-04 | 0.03573 | 0.08490 |
| L-cysteic acid | 1.5035e-02 | 0.10619 | 0.26233 |
| L-homocitruline | 4.5492e-02 | 0.04405 | 0.26886 |
| Leu-Trp | 5.7211e-04 | 0.27603 | 0.72741 |
| Methylamine | 9.6405e-03 | 0.00700 | 0.01334 |
| N-eta-acetyl-L-lysine | 1.4820e-04 | 0.28024 | 0.57552 |
| N-Acetylneuraminic acid | 7.2530e-05 | 0.25269 | 0.65050 |
| N-acetylcisteine | 6.1179e-06 | 0.11984 | 0.19102 |
| NADH disodium salt | 1.7946e-03 | 0.00968 | 0.04526 |
| NADH monosodium salt | 6.7791e-04 | 0.80550 | 1.74220 |
| NADPH | 3.9509e-05 | 0.50126 | 1.53800 |
| Nicotinuric acid | 6.8948e-04 | 0.19220 | 0.35037 |
| Pyruvic acid | 3.1867e-07 | 0.05647 | 0.09743 |
| S-metyl-L-cysteine | 6.0766e-04 | 0.09302 | 0.51354 |
| Z-Ser-OH | 2.1467e-03 | 0.27691 | 0.86197 |
| Z-prolyl-phenylalanine | 1.6199e-05 | 0.47382 | 0.95740 |
| Z-valyl-glycyl-glycine | 1.2606e-03 | 0.22216 | 0.92751 |
| adip acid | 6.2245e-04 | 0.03096 | 0.08576 |
| alantoin | 9.2480e-05 | 0.02277 | 0.08563 |
| alloxan | 8.2299e-05 | 0.12511 | 0.33961 |
| beta alanine | 3.9252e-04 | 0.16169 | 0.61259 |
| beta fructose | 3.3196e-04 | 0.16119 | 0.42964 |
| betaine | 1.8002e-04 | 0.60404 | 1.96150 |
| biotin | 4.6700e-02 | 0.02980 | 0.13482 |
| caprylic acid | 1.1600e-03 | 0.10281 | 0.33669 |
| carnitine | 3.2319e-05 | 0.17790 | 0.70497 |
| cholic acid | 4.0767e-04 | 0.22034 | 0.58806 |
| cinnamaldehyde | 2.6050e-02 | 0.39328 | 1.32570 |
| ethanol | 3.1923e-05 | 0.22712 | 0.49241 |
| ethionine | 3.8017e-04 | 0.11425 | 0.24040 |
| glucose-1-posphate | 3.9772e-07 | 0.67362 | 1.39770 |
| glutathione | 1.2606e-03 | 0.03246 | 0.12809 |
| glutamine | 6.7387e-03 | 0.55528 | 1.31020 |
| hexaonic acid | 3.1493e-03 | 0.01264 | 0.05489 |
| hippuric acide | 5.6868e-09 | 0.11367 | 0.25704 |
| imidazole | 4.6339e-02 | 0.08534 | 0.39530 |
| isobutyric acid | 1.6914e-04 | 0.00552 | 0.01329 |
| maltose | 4.8262e-05 | 0.68957 | 1.59320 |
| pyridoxine | 4.3514e-06 | 0.05777 | 0.11234 |
| quercetin | 3.8578e-05 | 0.44741 | 1.11570 |
| tartaric acid | 6.8047e-05 | 0.17074 | 0.35774 |
| thiamine | 5.6428e-04 | 0.01926 | 0.05102 |
| threonine | 2.4442e-02 | 0.03231 | 0.10712 |
| thymine | 2.1721e-02 | 0.04631 | 0.18725 |
| thymol | 5.5831e-04 | 0.05920 | 0.14028 |
| uric acid | 1.8327e-07 | 1.09500 | 2.64560 |
| vanillylmandelic acid | 5.5243e-06 | 0.22225 | 0.45805 |

**Table S6.** Metabolites found only at intersection of LH, PLARS and PQN NNLS algorithms (3 metabolites).

| pure component | p-value | proportion mean [%] | proportion std [%] |
|---|---|---|---|
| 3-phenylpropionic acid | 1.9787e-03 | 0.11260 | 0.38342 |
| Ethylmalonic acid | 9.3738e-04 | 0.04154 | 0.06023 |
| glycogen | 5.5743e-05 | 0.89420 | 2.16720 |

**Table S7.** Metabolites found only by DA-S-NNLS algorithms, i.e., 22 scenarios (15 metabolites).

| pure component | p-value | proportion mean [%] | proportion std [%] |
|---|---|---|---|
| 2,3-Dihydroxypropanoic acid | 2.0076e-07 | 0.23929 | 0.65213 |
| 3-methyladipic acid | 1.6330e-06 | 0.26384 | 0.37598 |
| Isocitric acid | 5.7344e-05 | 0.15398 | 0.25851 |
| L-Methionine-sulfoxide | 5.7344e-05 | 0.51038 | 0.48031 |
| L-pyroglutamate | 1.6407e-04 | 0.01947 | 0.03775 |
| N-acetyl serine | 2.3595e-04 | 0.04063 | 0.09023 |
| Trigonelline | 5.0729e-04 | 0.00951 | 0.01682 |
| adenosine | 8.4404e-04 | 0.34846 | 0.39627 |
| formic acid | 2.6167e-03 | 0.02832 | 0.07060 |
| glutamic acid | 3.2492e-03 | 0.01177 | 0.00824 |
| histidine | 4.4813e-03 | 0.25291 | 0.34033 |
| isovaleric acid | 4.8595e-03 | 0.47256 | 0.77460 |
| methanol | 5.4079e-03 | 0.07164 | 0.08209 |
| urea | 1.3472e-02 | 0.25620 | 0.25239 |
| vildagliptin | 1.5269e-02 | 0.00759 | 0.00806 |

**Table S8**. Metabolites found only by scenario 1 with sample adaptive regularization constant and without 15 common metabolites: 14 metabolites. Highlighted metabolites are not identified by algorithms with fixed regularization constant.

| Diabetes discriminative | | | |
|---|---|---|---|
| **pure component** | **p-value** | **proportion mean [%]** | **proportion std [%]** |
| 1,3-dimethyluric acid | 2.9904e-02 | 0.35081 | 0.39347 |
| 2-ketobutyric acid | 1.6108e-02 | 0.14249 | 0.15939 |
| 3-phenyllactic acid | 1.4276e-02 | 0.6799 | 0.60128 |
| 3-phenylpropionic acid | 2.6762e-03 | 0.27567 | 0.55989 |
| Acetamide | 3.5248e-02 | 0.026924 | 0.03656 |
| D-glucosamine | 5.8221e-03 | 0.99498 | 1.76410 |
| D-xylose | 4.2106e-02 | 0.85276 | 1.31930 |
| Glutaric acid | 4.1033e-02 | 0.016709 | 0.02568 |
| Methylmalonic acid | 4.8989e-02 | 0.093112 | 0.13464 |
| carnosine | 1.3095e-02 | 0.9154 | 1.05910 |
| glycogen | 6.1876e-03 | 1.5844 | 1.55380 |
| methylethylketone | 2.7011e-02 | 0.20313 | 0.22290 |
| naphthoic acid | 4.8614e-02 | 0.74223 | 1.05510 |
| serotonin | 2.1737e-02 | 0.014509 | 0.01320 |

**Table S9.** Metabolites found only by scenario 2 with sample adaptive regularization constant and without 15 common metabolites (6 metabolites). Highlighted metabolites are not identified by algorithms with fixed regularization constant.

| Diabetes discriminative | | | |
|---|---|---|---|
| **pure component** | **p-value** | **proportion mean [%]** | **proportion std [%]** |
| 2-hydrohyisobutiric_acid | 4.1214e-02 | 0.00118 | 0.00459 |
| 2-ketobutyric acid | 1.2230e-02 | 0.14231 | 0.15921 |
| D-glucosamine | 1.8819e-02 | 0.99515 | 1.76380 |
| Galactaric acid | 4.4212e-02 | 0.00791 | 0.00998 |
| Ureidopropionic acid | 1.5237e-02 | 0.03795 | 0.06087 |
| Valine | 3.8148e-02 | 0.00347 | 0.01001 |

**Table S10.** Metabolites found only by scenario 3 with sample adaptive regularization constant without 15 common metabolites (6 metabolites). Highlighted metabolites are not identified by algorithms with fixed regularization constant.

| Diabetes discriminative | | | |
|---|---|---|---|
| **pure component** | **p-value** | **proportion mean [%]** | **proportion std [%]** |
| 2-hydrohyisobutiric_acid | 4.1214e-02 | 0.00118 | 0.00460 |
| 2-ketobutyric acid | 1.2230e-02 | 0.14231 | 0.15921 |
| D-glucosamine | 1.8819e-02 | 0.99515 | 1.76380 |
| Galactaric acid | 4.4212e-02 | 0.00791 | 0.00998 |
| Ureidopropionic acid | 1.5237e-02 | 0.03795 | 0.06087 |
| Valine | 3.8148e-02 | 0.00347 | 0.01001 |

**Table S11.** Metabolites found only by scenario 4 with sample adaptive regularization constant and without 15 common metabolites (14 metabolites). Highlighted metabolites are not identified by algorithms with fixed regularization constant.

| Diabetes discriminative | | | |
|---|---|---|---|
| **pure component** | **p-value** | **proportion mean [%]** | **proportion std [%]** |
| 1,3-dimethyluric acid | 2.9904e-02 | 0.35083 | 0.39349 |
| 2-ketobutyric acid | 1.6108e-02 | 0.14243 | 0.15935 |
| 3-phenyllactic acid | 1.4276e-02 | 0.67996 | 0.60129 |
| 3-phenylpropionic acid | 2.6762e-03 | 0.27570 | 0.55987 |
| Acetamide | 3.4925e-02 | 0.02692 | 0.03656 |
| D-glucosamine | 5.7520e-03 | 0.99516 | 1.76390 |
| D-xylose | 3.2820e-02 | 0.85314 | 1.31940 |
| Glutaric acid | 4.0660e-02 | 0.01671 | 0.02568 |
| Methylmalonic acid | 4.8989e-02 | 0.09311 | 0.13464 |
| carnosine | 1.3095e-02 | 0.91537 | 1.05890 |
| glycogen | 6.1140e-03 | 1.58440 | 1.55400 |
| methylethylketone | 2.7011e-02 | 0.20313 | 0.22289 |
| naphthoic acid | 4.8989e-02 | 0.74213 | 1.05510 |
| serotonin | 2.1737e-02 | 0.01451 | 0.01320 |

**Table S12.** Metabolites found only by scenario 5 with sample adaptive regularization constant and without 15 common metabolites (14 metabolites). Highlighted metabolites are not identified by algorithms with fixed regularization constant.

| Diabetes discriminative | | | |
|---|---|---|---|
| **pure component** | **p-value** | **proportion mean [%]** | **proportion std [%]** |
| 1,3-dimethyluric acid | 3.5611e-02 | 0.35085 | 0.39349 |
| 2-hydrohyisobutiric acid | 2.7538e-02 | 0.00119 | 0.00459 |
| 2-ketobutyric acid | 1.4464e-02 | 0.14238 | 0.15929 |
| 3-phenyllactic acid | 1.3977e-02 | 0.67989 | 0.60116 |
| 3-phenylpropionic acid | 2.7888e-03 | 0.27570 | 0.55987 |
| Acetamide | 3.5929e-02 | 0.02694 | 0.03658 |
| D-glucosamine | 6.2265e-03 | 0.99515 | 1.76380 |
| D-xylose | 3.6109e-02 | 0.85313 | 1.31940 |
| Methylmalonic acid | 4.5760e-02 | 0.09308 | 0.13460 |
| carnosine | 1.4847e-02 | 0.91538 | 1.05890 |
| glycogen | 1.4443e-02 | 1.58470 | 1.55420 |
| methylethylketone | 2.7291e-02 | 0.20313 | 0.22289 |
| naphthoic acid | 4.8802e-02 | 0.74209 | 1.05500 |
| serotonin | 2.0768e-02 | 0.01451 | 0.01320 |

**Table S13.** Metabolites found only by scenario 6 with sample adaptive regularization constant and without 15 common metabolites (14 metabolites). Highlighted metabolites are not identified by algorithms with fixed regularization constant.

| **Diabetes discriminative** | | | |
|---|---|---|---|
| **pure component** | **p-value** | **proportion mean [%]** | **proportion std [%]** |
| 1,3-dimethyluric acid | 3.6109e-02 | 0.35087 | 0.39350 |
| 2-hydrohyisobutiric acid | 2.7538e-02 | 0.00119 | 0.00459 |
| 2-ketobutyric acid | 1.4213e-02 | 0.14236 | 0.15926 |
| 3-phenyllactic acid | 1.4479e-02 | 0.67987 | 0.60112 |
| 3-phenylpropionic acid | 2.9230e-03 | 0.27570 | 0.55987 |
| Acetamide | 3.6109e-02 | 0.02694 | 0.03659 |
| D-glucosamine | 6.3086e-03 | 0.99515 | 1.76380 |
| D-xylose | 3.6109e-02 | 0.85313 | 1.31940 |
| Methylmalonic acid | 4.4591e-02 | 0.09306 | 0.13459 |
| carnosine | 1.5222e-02 | 0.91538 | 1.05890 |
| glycogen | 1.7662e-02 | 1.58490 | 1.55430 |
| methylethylketone | 2.6749e-02 | 0.20314 | 0.22290 |
| naphthoic acid | 4.9423e-02 | 0.74206 | 1.05500 |
| serotonin | 2.1773e-02 | 0.01451 | 0.01320 |

**Table S14.** Metabolites found only by scenario 7 with sample adaptive regularization constant and without 15 common metabolites (12 metabolites). Highlighted metabolites are not identified by algorithms with fixed regularization constant.

| **Diabetes discriminative** | | | |
|---|---|---|---|
| **pure component** | **p-value** | **proportion mean [%]** | **proportion std [%]** |
| 2-hydrohyisobutiric acid | 4.0971e-02 | 0.00119 | 0.00459 |
| 2-ketobutyric acid | 8.9131e-03 | 0.14203 | 0.15889 |
| 3-phenyllactic acid | 2.6790e-02 | 0.67946 | 0.60035 |
| 3-phenylpropionic acid | 3.6663e-03 | 0.27570 | 0.55987 |
| Acetamide | 4.4501e-02 | 0.02697 | 0.03664 |
| D-glucosamine | 4.4267e-03 | 0.99515 | 1.76380 |
| Ureidopropionic acid | 3.5827e-02 | 0.03795 | 0.06087 |
| carnosine | 2.2892e-02 | 0.91538 | 1.05890 |
| cinnamic acid | 3.2430e-02 | 0.23900 | 0.59846 |
| methylethylketone | 3.5827e-02 | 0.20315 | 0.22290 |
| serotonin | 2.9176e-02 | 0.014489 | 0.01319 |
| triethanolamine | 4.9844e-02 | 0.24443 | 0.37839 |

**Table S15.** Metabolites found only by scenario 8 with sample adaptive regularization and without 15 common metabolites (10 metabolites). Highlighted metabolites are not identified by algorithms with fixed regularization constant.

| **Diabetes discriminative** | | | |
| --- | --- | --- | --- |
| **pure component** | **p-value** | **proportion mean [%]** | **proportion std [%]** |
| 2-hydrohyisobutiric acid | 4.1357e-02 | 0.00119 | 0.00459 |
| 2-ketobutyric acid | 8.0560e-03 | 0.14224 | 0.15913 |
| 3-phenylpropionic acid | 3.6758e-02 | 0.27570 | 0.55987 |
| D-glucosamine | 1.9776e-02 | 0.99515 | 1.76380 |
| Methylmalonic acid | 4.6289e-02 | 0.09259 | 0.13410 |
| Ureidopropionic acid | 1.6651e-02 | 0.03795 | 0.06087 |
| Valine | 3.9845e-02 | 0.00347 | 0.01001 |
| butyric acid | 4.8508e-02 | 1.64480 | 2.66730 |
| serotonin | 4.7838e-02 | 0.01448 | 0.01318 |
| triethanolamine | 4.1439e-02 | 0.24443 | 0.37839 |

**Table S16.** Metabolites found only by scenario 9 with sample adaptive regularization and without 15 common metabolites (14 metabolites). Highlighted metabolites are not identified by algorithms with fixed regularization constant.

| **Diabetes discriminative** | | | |
| --- | --- | --- | --- |
| **pure component** | **p-value** | **proportion mean [%]** | **proportion std [%]** |
| 1,3-dimethyluric acid | 2.9904e-02 | 0.35083 | 0.35087 |
| 2-ketobutyric acid | 1.6108e-02 | 0.14243 | 0.00119 |
| 3-phenyllactic acid | 1.4276e-02 | 0.67996 | 0.14236 |
| 3-phenylpropionic acid | 2.6762e-03 | 0.27570 | 0.67987 |
| Acetamide | 3.4925e-02 | 0.02692 | 0.27570 |
| D-glucosamine | 5.7520e-03 | 0.99516 | 0.02694 |
| D-xylose | 3.2820e-02 | 0.85314 | 0.99515 |
| Glutaric acid | 4.0660e-02 | 0.01671 | 0.85313 |
| Methylmalonic acid | 4.8989e-02 | 0.09311 | 0.09306 |
| carnosine | 1.3095e-02 | 0.91537 | 0.91538 |
| glycogen | 6.1140e-03 | 1.58440 | 1.58490 |
| methylethylketone | 2.7011e-02 | 0.20313 | 0.20314 |
| naphthoic acid | 4.8989e-02 | 0.74213 | 0.74206 |
| serotonin | 2.1737e-02 | 0.01451 | 0.01451 |

**Table S17.** Metabolites found only by scenario 10 with sample adaptive regularization constant and without 15 common metabolites (14 metabolites). Highlighted metabolites are not identified by algorithms with fixed regularization constant.

| **Diabetes discriminative** | | | |
| --- | --- | --- | --- |
| **pure component** | **p-value** | **proportion mean [%]** | **proportion std [%]** |
| 1,3-dimethyluric acid | 2.9904e-02 | 0.35087 | 0.39350 |
| 2-hydrohyisobutiric_acid | 1.6108e-02 | 0.00119 | 0.00459 |
| 2-ketobutyric acid | 1.4276e-02 | 0.14236 | 0.15926 |
| 3-phenyllactic acid | 2.6762e-03 | 0.67987 | 0.60112 |
| 3-phenylpropionic acid | 3.4925e-02 | 0.2757 | 0.55987 |
| Acetamide | 5.7520e-03 | 0.02694 | 0.03659 |
| D-glucosamine | 3.2820e-02 | 0.99515 | 1.76380 |
| D-xylose | 4.0660e-02 | 0.85313 | 1.31940 |
| Methylmalonic acid | 4.8989e-02 | 0.09306 | 0.13459 |
| carnosine | 1.3095e-02 | 0.91538 | 1.05890 |
| glycogen | 6.1140e-03 | 1.58490 | 1.55430 |
| methylethylketone | 2.7011e-02 | 0.20314 | 0.22290 |
| naphthoic acid | 4.8989e-02 | 0.74206 | 1.05500 |
| serotonin | 2.1737e-02 | 0.01451 | 0.01320 |

**Table S18.** Metabolites found only by scenario 11 with sample adaptive regularization constant and without 15 common metabolites (8 metabolites). Highlighted metabolites are not identified by algorithms with fixed regularization constant.

| **Diabetes discriminative** | | | |
| --- | --- | --- | --- |
| **pure component** | **p-value** | **proportion mean [%]** | **proportion std [%]** |
| 3-hydroxy-3-methylglutaric acid | 4.1213e-02 | 0.05690 | 0.04000 |
| 3-phenyllactic acid | 6.2720e-03 | 0.49089 | 0.36676 |
| 3-phenylpropionic acid | 2.4813e-03 | 0.37224 | 0.48569 |
| Acetamide | 5.7751e-03 | 0.02357 | 0.02656 |
| Glycolocholic acid | 4.5917e-02 | 0.00114 | 0.00507 |
| Methylmalonic acid | 4.9745e-02 | 0.05551 | 0.08166 |
| glycogen | 8.0057e-03 | 1.12030 | 0.86202 |
| pseudouridine | 1.0237e-4 | 17.4800 | 7.64870 |

**Table S19.** Metabolites found only by scenario 12 with sample adaptive regularization constant and without 15 common metabolites (8 metabolites). Highlighted metabolites are not identified by algorithms with fixed regularization constant.

| **Diabetes discriminative** | | | |
| --- | --- | --- | --- |
| **pure component** | **p-value** | **proportion mean [%]** | **proportion std [%]** |
| 3-hydroxy-3-methylglutaric acid | 4.1213e-02 | 0.05690 | 0.04000 |
| 3-phenyllactic acid | 6.4583e-03 | 0.49089 | 0.36676 |
| 3-phenylpropionic acid | 2.4813e-03 | 0.37225 | 0.48568 |
| Acetamide | 5.6767e-03 | 0.02357 | 0.02656 |
| Glycolocholic acid | 4.5917e-02 | 0.00114 | 0.00507 |
| Methylmalonic acid | 4.9745e-02 | 0.05551 | 0.08167 |
| glycogen | 7.6240e-03 | 1.120300 | 0.86199 |
| pseudouridine | 1.8844e-04 | 17.48100 | 7.64950 |

**Table S20.** Metabolites found only by scenario 13 with sample adaptive regularization constant and without 15 common metabolites (8 metabolites). Highlighted metabolites are not identified by algorithms with fixed regularization constant.

| **Diabetes discriminative** | | | |
|---|---|---|---|
| **pure component** | **p-value** | **proportion mean [%]** | **proportion std [%]** |
| 3-hydroxy-3-methylglutaric acid | 4.1213e-02 | 0.05690 | 0.04000 |
| 3-phenyllactic acid | 6.2639e-03 | 0.49089 | 0.36675 |
| 3-phenylpropionic acid | 2.3936e-03 | 0.37226 | 0.48567 |
| Acetamide | 5.6448e-03 | 0.02358 | 0.02656 |
| Glycolocholic acid | 4.5917e-02 | 0.00114 | 0.00507 |
| Methylmalonic acid | 4.9745e-02 | 0.05551 | 0.08166 |
| glycogen | 8.0057e-03 | 1.12040 | 0.86206 |
| pseudouridine | 1.9237e-04 | 17.4810 | 7.64940 |

**Table S21.** Metabolites found only by scenario 14 with sample adaptive regularization constant and without 15 common metabolites (8 metabolites). Highlighted metabolites are not identified by algorithms with fixed regularization constant.

| **Diabetes discriminative** | | | |
|---|---|---|---|
| **pure component** | **p-value** | **proportion mean [%]** | **proportion std [%]** |
| 3-hydroxy-3-methylglutaric acid | 4.1213e-02 | 0.05690 | 0.04000 |
| 3-phenyllactic acid | 6.2639e-03 | 0.49089 | 0.36675 |
| 3-phenylpropionic acid | 2.3936e-03 | 0.37226 | 0.48567 |
| Acetamide | 5.6448e-03 | 0.02358 | 0.02656 |
| Glycolocholic acid | 4.5917e-02 | 0.00114 | 0.00507 |
| Methylmalonic acid | 4.9745e-02 | 0.05551 | 0.08166 |
| glycogen | 8.0057e-03 | 1.12040 | 0.86206 |
| pseudouridine | 1.9237e-04 | 17.48100 | 7.64940 |

**Table S22.** Metabolites found only by scenario 15 with sample adaptive regularization constant and without 15 common metabolites (7 metabolites). Highlighted metabolites are not identified by algorithms with fixed regularization constant.

| **Diabetes discriminative** | | | |
|---|---|---|---|
| **pure component** | **p-value** | **proportion mean [%]** | **proportion std [%]** |
| 3-phenyllactic acid | 6.6973e-03 | 0.49087 | 0.36673 |
| 3-phenylpropionic acid | 2.3714e-03 | 0.37225 | 0.48568 |
| Acetamide | 4.8595e-03 | 0.02357 | 0.02656 |
| Glycolocholic acid | 4.5921e-02 | 0.00114 | 0.00507 |
| Methylmalonic acid | 4.9745e-02 | 0.05551 | 0.08166 |
| glycogen | 7.6789e-03 | 1.12030 | 0.86200 |
| pseudouridine | 1.9454e-04 | 17.4810 | 7.64920 |

**Table S23.** Metabolites found only by scenario 16 with sample adaptive regularization constant and without 15 common metabolites (10 metabolites). Highlighted metabolites are not identified by algorithms with fixed regularization constant.

| Diabetes discriminative | | | |
| --- | --- | --- | --- |
| **pure component** | **p-value** | **proportion mean [%]** | **proportion std [%]** |
| 2-hydrohyisobutiric acid | 4.1357e-02 | 0.00119 | 0.00459 |
| 2-ketobutyric acid | 8.0560e-03 | 0.14224 | 0.15913 |
| 3-phenylpropionic acid | 3.6758e-02 | 0.27570 | 0.55987 |
| D-glucosamine | 1.9776e-02 | 0.99515 | 1.76380 |
| Methylmalonic acid | 4.6289e-02 | 0.09259 | 0.13410 |
| Ureidopropionic acid | 1.6651e-02 | 0.03795 | 0.06087 |
| Valine | 3.9845e-02 | 0.00347 | 0.01001 |
| butyric acid | 4.8508e-02 | 1.64480 | 2.66703 |
| serotonin | 4.7838e-02 | 0.01448 | 0.01318 |
| triethanolamine | 4.1439e-02 | 0.24443 | 0.37839 |

**Table S24.** Metabolites found only by scenario 17 with sample adaptive regularization constant and without 15 common metabolites (14 metabolites). Highlighted metabolites are not identified by algorithms with fixed regularization constant.

| Diabetes discriminative | | | |
| --- | --- | --- | --- |
| **pure component** | **p-value** | **proportion mean [%]** | **proportion std [%]** |
| 1,3-dimethyluric acid | 3.5611e-02 | 0.35085 | 0.39349 |
| 2-hydrohyisobutiric acid | 2.7538e-02 | 0.00119 | 0.00459 |
| 2-ketobutyric acid | 1.4464e-02 | 0.14238 | 0.15929 |
| 3-phenyllactic acid | 1.3977e-02 | 0.67989 | 0.60116 |
| 3-phenylpropionic acid | 2.7888e-03 | 0.27570 | 0.55987 |
| Acetamide | 3.5929e-02 | 0.02694 | 0.03658 |
| D-glucosamine | 6.2265e-03 | 0.99515 | 1.76380 |
| D-xylose | 3.6109e-02 | 0.85313 | 1.31940 |
| Methylmalonic acid | 4.5760e-02 | 0.09308 | 0.13460 |
| carnosine | 1.4847e-02 | 0.91538 | 1.05890 |
| glycogen | 1.4443e-02 | 1.58470 | 1.55420 |
| methylethylketone | 2.7291e-02 | 0.20313 | 0.22289 |
| naphthoic acid | 4.8802e-02 | 0.742090 | 1.05500 |
| serotonin | 2.0768e-02 | 0.01451 | 0.01320 |

**Table S25.** Metabolites found only by scenario 18 with sample adaptive regularization constant and without 15 common metabolites (8 metabolites). Highlighted metabolites are not identified by algorithms with fixed regularization constant.

| **Diabetes discriminative** | | | |
| --- | --- | --- | --- |
| **pure component** | **p-value** | **proportion mean [%]** | **proportion std [%]** |
| 3-hydroxy-3-methylglutaric acid | 4.1213e-02 | 0.05670 | 0.04000 |
| 3-phenyllactic acid | 6.2639e-03 | 0.49088 | 0.36674 |
| 3-phenylpropionic acid | 2.4813e-03 | 0.37224 | 0.48569 |
| Acetamide | 5.6767e-03 | 0.02357 | 0.02656 |
| Glycolocholic acid | 4.5917e-02 | 0.00114 | 0.00507 |
| Methylmalonic acid | 4.9745e-02 | 0.05551 | 0.08166 |
| glycogen | 8.0927e-03 | 1.120300 | 0.86201 |
| pseudouridine | 1.8844e-04 | 17.48100 | 7.64920 |

**Table S26.** Metabolites found only by scenario 19 with sample adaptive regularization constant and without 15 common metabolites (14 metabolites). Highlighted metabolites are not identified by algorithms with fixed regularization constant.

| **Diabetes discriminative** | | | |
| --- | --- | --- | --- |
| **pure component** | **p-value** | **proportion mean [%]** | **proportion std [%]** |
| 1,3-dimethyluric acid | 3.1584e-02 | 0.35083 | 0.39349 |
| 2-ketobutyric acid | 1.6108e-02 | 0.14243 | 0.15935 |
| 3-phenyllactic acid | 1.4479e-02 | 0.67996 | 0.60128 |
| 3-phenylpropionic acid | 2.6762e-03 | 0.27572 | 0.55986 |
| Acetamide | 3.4925e-02 | 0.02693 | 0.03656 |
| D-glucosamine | 5.7520e-03 | 0.99515 | 1.76380 |
| D-xylose | 3.2820e-02 | 0.85313 | 1.31940 |
| Glutaric acid | 4.0106e-02 | 0.01671 | 0.02568 |
| Methylmalonic acid | 4.8796e-02 | 0.09311 | 0.13464 |
| carnosine | 1.3195e-02 | 0.91538 | 1.05890 |
| glycogen | 6.5538e-03 | 1.58440 | 1.55400 |
| methylethylketone | 2.7011e-02 | 0.20312 | 0.22288 |
| naphthoic acid | 4.8802e-02 | 0.74214 | 1.05510 |
| serotonin | 1.9420e-02 | 0.01451 | 0.01320 |

**Table S27.** Metabolites found only by scenario 20 with sample adaptive regularization constant and without 15 common metabolites (8 metabolites). Highlighted metabolites are not identified by algorithms with fixed regularization constant.

| **Diabetes discriminative** | | | |
| --- | --- | --- | --- |
| **pure component** | **p-value** | **proportion mean [%]** | **proportion std [%]** |
| 3-hydroxy-3-methylglutaric acid | 4.2209e-02 | 0.05690 | 0.04000 |
| 3-phenyllactic acid | 6.3951e-03 | 0.49088 | 0.36673 |
| 3-phenylpropionic acid | 2.4813e-03 | 0.37224 | 0.48569 |
| Acetamide | 5.7751e-03 | 0.02357 | 0.02656 |
| Glycolocholic acid | 4.5917e-02 | 0.00114 | 0.00507 |
| Methylmalonic acid | 4.9745e-02 | 0.05551 | 0.08166 |
| glycogen | 8.6211e-03 | 1.12030 | 0.86201 |
| pseudouridine | 1.2450e-04 | 17.4810 | 7.64920 |

**Table S28.** Metabolites found only by scenario 21 with sample adaptive regularization constant and without 15 common metabolites (12 metabolites). Highlighted metabolites are not identified by algorithms with fixed regularization constant.

| Diabetes discriminative | | | |
|---|---|---|---|
| **pure component** | **p-value** | **proportion mean [%]** | **proportion std [%]** |
| 2-hydrohyisobutiric acid | 4.0971e-02 | 0.00119 | 0.00459 |
| 2-ketobutyric acid | 8.9131e-03 | 0.14203 | 0.15889 |
| 3-phenyllactic acid | 2.6790e-02 | 0.67946 | 0.60035 |
| 3-phenylpropionic acid | 3.6663e-03 | 0.27570 | 0.55987 |
| Acetamide | 4.4501e-02 | 0.02697 | 0.03664 |
| D-glucosamine | 4.4267e-03 | 0.99515 | 1.76380 |
| Ureidopropionic acid | 3.5827e-02 | 0.03795 | 0.06087 |
| carnosine | 2.2892e-02 | 0.91538 | 1.05890 |
| cinnamic acid | 3.2430e-02 | 0.23900 | 0.59846 |
| methylethylketone | 3.5827e-02 | 0.20315 | 0.22290 |
| serotonin | 2.9176e-02 | 0.01449 | 0.01319 |
| triethanolamine | 4.9844e-02 | 0.24443 | 0.37839 |

**Table S29.** Metabolites found only by scenario 22 with sample adaptive regularization constant and without 15 common metabolites (8 metabolites). Highlighted metabolites are not identified by algorithms with fixed regularization constant.

| Diabetes discriminative | | | |
|---|---|---|---|
| **pure component** | **p-value** | **proportion mean [%]** | **proportion std [%]** |
| 3-hydroxy-3-methylglutaric acid | 4.1213e-02 | 0.05690 | 0.04000 |
| 3-phenyllactic acid | 6.2639e-03 | 0.49088 | 0.36673 |
| 3-phenylpropionic acid | 2.4813e-03 | 0.37224 | 0.48569 |
| Acetamide | 5.6767e-03 | 0.02357 | 0.02656 |
| Glycolocholic acid | 4.5917e-02 | 0.00114 | 0.00507 |
| Methylmalonic acid | 4.9745e-02 | 0.05551 | 0.08166 |
| glycogen | 7.9732e-03 | 1.12030 | 0.862010 |
| pseudouridine | 1.9636e-04 | 17.4810 | 7.64920 |

# Results obtained by algorithms with fixed regularization constant

**Table S30.** Overlap between metabolites found at intersection of LH, PLARS and PQN NNLS algorithms (86 metabolites) and DA-S-NNLS algorithm with 22 scenarios and fixed regularization constant (85 metabolites).

| **Diabetes discriminative** | | | |
|---|---|---|---|
| **pure component** | **p-value** | **proportion mean [%]** | **proportion std [%]** |
| 1,2-propandiol | 1.0933e-05 | 0.02999 | 0.08064 |
| 1,3-dihydroxyacetone | 5.1044e-05 | 0.05014 | 0.11435 |
| 1-methlyadenosine | 9.8876e-06 | 0.31769 | 0.84099 |
| 2’-deoxyadenosine 5’- monophosphate | 6.5390e-07 | 0.19614 | 0.64492 |
| 2’-deoxyinosine | 6.0882e-07 | 2.23890 | 4.53210 |
| 2’-deoxyuridine | 1.3591e-06 | 0.73531 | 1.85790 |
| 2,3,4,6-tetramethyl-D-glucose | 5.5234e-03 | 2.59310 | 6.05500 |
| 2,5-diaminopimelic acid | 2.9238e-05 | 0.33037 | 0.56294 |
| 2,5-dihydroxybenzoic acid | 1.5038e-04 | 0.10275 | 0.23880 |
| 2’-Deoxyguanosine-5’-monophosphate | 6.4119e-03 | 0.15898 | 0.36062 |
| 2-furoic acid | 8.8900e-03 | 0.05602 | 0.17914 |
| 2-ocetonic acid | 6.5229e-06 | 0.09036 | 0.25733 |
| 2-oxogularic acid | 3.3196e-04 | 0.22173 | 0.89136 |
| 3,4 dihydroxybenzonic acid | 8.9917e-08 | 0.01037 | 0.02405 |
| 3-aminoisobutyric acid | 2.6998e-05 | 0.95356 | 2.67600 |
| 3-hydroxy-5-methoxymandelic acid | 1.9099e-03 | 0.13996 | 0.26193 |
| 3-methylsalicylic acid | 1.6730e-05 | 0.09111 | 0.18563 |
| 3-methylxanthine | 1.5535e-03 | 0.89108 | 2.09510 |
| 3-phenylpropionic acid | 1.9787e-03 | 0.11260 | 0.38342 |
| 4-acetamidobutanoic acid | 1.7001e-03 | 1.06080 | 2.61980 |
| 4-aminohippuric acid | 2.4637e-02 | 0.05257 | 0.29937 |
| 4-imidazoleeacrylica cid | 1.2401e-03 | 0.01459 | 0.02133 |
| 4-methyl-2-oxovalenic acid | 2.5999e-05 | 0.06604 | 0.11411 |
| 5-Hydroxylysine | 2.4802e-06 | 0.94582 | 2.14920 |
| Acetophenone | 7.2790e-03 | 0.39683 | 2.11500 |
| Asparagine | 1.3404e-02 | 0.03758 | 0.16612 |
| Aspartic acid | 2.8235e-02 | 0.11471 | 0.49812 |
| Cysthatione | 1.6303e-02 | 0.03268 | 0.11852 |
| D-arabinose | 3.5623e-05 | 0.10243 | 0.24398 |
| D-galactose | 1.3404e-02 | 0.20933 | 1.29160 |
| D-glucose | 3.9677e-03 | 0.06464 | 0.21994 |
| D-mannose | 1.0918e-02 | 0.06019 | 0.26123 |
| Dopamine | 3.5249e-06 | 0.11828 | 0.25361 |
| Fumaric acid | 1.5706e-02 | 0.07860 | 0.21686 |
| Glycine | 2.4519e-06 | 0.01728 | 0.03653 |
| Homocysteine | 9.3968e-07 | 0.12667 | 0.38500 |
| Isoferulic acid (P) | 5.4122e-05 | 0.12505 | 0.37423 |
| L-allo-Isoleucine | 1.0451e-04 | 0.03573 | 0.08490 |
| L-cysteic acid | 1.5035e-02 | 0.10619 | 0.26233 |
| L-homocitruline | 4.5492e-02 | 0.04405 | 0.26886 |
| Leu-Trp | 5.7211e-04 | 0.27603 | 0.72741 |
| Methylamine | 9.6405e-03 | 0.00700 | 0.01334 |
| N-eta-acetyl-L-lysine | 1.4820e-04 | 0.28024 | 0.57552 |
| N-acetylneuraminic acid | 7.2530e-05 | 0.25269 | 0.65050 |
| N-acetylcisteine | 6.1179e-06 | 0.11984 | 0.19102 |
| NADH disodium salt | 1.7946e-03 | 0.00968 | 0.04526 |
| NADH monosodium salt | 6.7791e-04 | 0.80550 | 1.74220 |
| NADPH | 3.9509e-05 | 0.50126 | 1.53800 |
| Nicotinuric acid | 6.8948e-04 | 0.19220 | 0.35037 |
| Pyruvic acid | 3.1867e-07 | 0.05647 | 0.09743 |
| S-metyl-L-cysteine | 6.0766e-04 | 0.09302 | 0.51354 |
| Z-Ser-OH | 2.1467e-03 | 0.27691 | 0.86197 |
| Z-prolyl-phenylalanine | 1.6199e-05 | 0.47382 | 0.95740 |
| Z-valyl-glycyl-glycine | 1.2606e-03 | 0.22216 | 0.92751 |
| adipic acid | 6.2245e-04 | 0.03096 | 0.08576 |
| alantoin | 9.2480e-05 | 0.02277 | 0.08563 |
| alloxan | 8.2299e-05 | 0.12511 | 0.33961 |
| beta alanine | 3.9252e-04 | 0.16169 | 0.61259 |
| beta fructose | 3.3196e-04 | 0.16119 | 0.42964 |
| betaine | 1.8002e-04 | 0.60404 | 1.96150 |
| biotin | 4.6700e-02 | 0.02980 | 0.13482 |
| caprylic acid | 1.1600e-03 | 0.10281 | 0.33669 |
| carnitine | 3.2319e-05 | 0.17790 | 0.70497 |
| cholic acid | 4.0767e-04 | 0.22034 | 0.58806 |
| cinnamaldehyde | 2.6050e-02 | 0.39328 | 1.32570 |
| ethanol | 3.1923e-05 | 0.22712 | 0.49241 |
| ethionine | 3.8017e-04 | 0.11425 | 0.24040 |
| glucose-1-posphate | 3.9772e-07 | 0.67362 | 1.39770 |
| glutathione | 1.2606e-03 | 0.03246 | 0.12809 |
| glutamine | 6.7387e-03 | 0.55528 | 1.31020 |
| glycogen | 5.5743e-05 | 0.89420 | 2.16720 |
| hexaonic acid | 3.1493e-03 | 0.01264 | 0.05489 |
| hippuric acid | 5.6868e-09 | 0.11367 | 0.25704 |
| imidazole | 4.6339e-02 | 0.08534 | 0.39530 |
| isobutyric acid | 1.6914e-04 | 0.00552 | 0.01329 |
| maltose | 4.8262e-05 | 0.68957 | 1.59320 |
| pyridoxine | 4.3514e-06 | 0.05777 | 0.11234 |
| quercetin | 3.8578e-05 | 0.44741 | 1.11570 |
| tartaric acid | 6.8047e-05 | 0.17074 | 0.35774 |
| thiamine | 5.6428e-04 | 0.01926 | 0.05102 |
| threonine | 2.4442e-02 | 0.03231 | 0.10712 |
| thymine | 2.1721e-02 | 0.04631 | 0.18725 |
| thymol | 5.5831e-04 | 0.05920 | 0.14028 |
| uric acid | 1.8327e-07 | 1.09500 | 2.64560 |
| vanillylmandelic acid | 5.5243e-06 | 0.22225 | 0.45805 |

**Table S31**. Metabolites found only by intersection of LH, PLARS and PQN NNLS algorithms (1 metabolite).

| pure component | p-value | proportion mean [%] | proportion std [%] |
|---|---|---|---|
| Ethylmalonic acid | 9.3738e-04 | 0.04154 | 0.06023 |

**Table S32.** Metabolites found only by DA-S-NNLS algorithms with fixed regularization constant, i.e., 22 scenarios (21 metabolites). Highlighted in yellow: metabolites in Table S-7 specific to 22 scenarios of DA-S-NNLS algorithm with sample adaptive regularization constant (all contained here).

| pure component | p-value | proportion mean [%] | proportion std [%] |
|---|---|---|---|
| 2,3-Dihydroxypropanoic acid | 5.0749e-08 | 0.04414 | 0.06640 |
| 3-hydroxy-3-methylglutaric acid | 1.3638e-06 | 0.23209 | 0.32322 |
| 3-methyladipic acid | 2.4989e-06 | 0.20433 | 0.34310 |
| 3-phenyllactic acid | 5.6359e-06 | 0.31741 | 0.32057 |
| Acetamide | 1.1754e-05 | 0.04561 | 0.06966 |
| Glycolocholic acid | 6.6858e-05 | 0.27741 | 0.44414 |
| Isocitric acid | 1.5616e-04 | 0.01947 | 0.03775 |
| L-Methionine-sulfoxide | 1.6890e-04 | 0.17599 | 0.21065 |
| L-pyroglutamate | 2.3010e-04 | 0.01846 | 0.04178 |
| Methylmalonic acid | 2.6615e-04 | 0.02724 | 0.04626 |
| N-acetyl serine | 3.1330e-04 | 0.06106 | 0.06592 |
| Trigonelline | 9.8636e-04 | 0.08148 | 0.14518 |
| adenosine | 1.7627e-03 | 0.62771 | 0.62937 |
| formic acid | 4.5790e-03 | 0.25292 | 0.34033 |
| glutamic acid | 4.9633e-03 | 0.47257 | 0.77460 |
| histidine | 6.1514e-03 | 0.41693 | 0.32849 |
| isovaleric acid | 7.9732e-03 | 1.12030 | 0.86201 |
| methanol | 9.0362e-03 | 1.01540 | 1.49870 |
| pseudouridine | 1.1771e-02 | 0.05454 | 0.13054 |
| urea | 3.3686e-02 | 0.098926 | 0.10182 |
| vildagliptin | 4.5917e-02 | 0.005387 | 0.028621 |

# Comments

- 15 metabolites in Table S6, that are overlap of 22 norm-regulated scenarios and not contained in Table S4, are also contained in Table S31 (it contains 21 metabolites that are overlap of 22 scenarios with fixed regularization constant).
- Six metabolites in Table S31 (**3-hydroxy-3-methylglutaric acid**, **3-phenyllactic acid**, **acetamide**, **glycolocholic acid**, **methylmalonic acid**, **pseudouridine**) are also found by norm-regulated algorithms for specific scenarios only.
- All six aforementioned metabolites are contained in Tables S17 to S20, S24, S26 and S28 (scenarios 11 to 14, 18, 20 and 22). Interestingly, all these scenarios correspond with a special shape of proximal operator computed numerically.
- Algorithm with fix regularization constant did not discover any scenario-specific metabolite. It means they all discover the same metabolites.
- We want to identify metabolites that are scenario specific, which can be achieved by sample norm-regulated algorithms only, and were not found by algorithms with fixed regularization constant (Tables S29, S30, S31). Table S33 contains list of these metabolites per scenario. Note that some of them are repeatedly found by several scenarios. There are **sixteen metabolites**, highlighted in yellow, which are unique to sample norm-regulated algorithms only: 1,3-dimethyluric acid, 2-ketobutyric acid, D-glucosamine, D-xylose, glutaric acid, carnosine, methylethylketone, naphthoic acid, serotonin, 2-hydrohyisobutiric acid, galactaric acid, 3-ureidopropionic acid, valine, cinnamic acid, triethanolamine, butyric acid.

**Table S33.** Metabolites found only by algorithms with sample adaptive regularization constant in 22 scenarios: 16 metabolites are unique. Highlighted in yellow are not repeated metabolites.

| pure component | p-value | proportion mean [%] | proportion std [%] |
| --- | --- | --- | --- |
| **Scenario 1** | | | |
| 1,3-dimethyluric acid | 2.9904e-02 | 0.35081 | 0.39347 |
| 2-ketobutyric acid | 1.6108e-02 | 0.14249 | 0.15939 |
| D-glucosamine | 5.8221e-03 | 0.99498 | 1.76410 |
| D-xylose | 4.2106e-02 | 0.85276 | 1.31930 |
| Glutaric acid | 4.1033e-02 | 0.016709 | 0.02568 |
| carnosine | 1.3095e-02 | 0.9154 | 1.05910 |
| methylethylketone | 2.7011e-02 | 0.20313 | 0.22290 |
| naphthoic acid | 4.8614e-02 | 0.74223 | 1.05510 |
| serotonin | 2.1737e-02 | 0.014509 | 0.01320 |
| **Scenario 2** | | | |
| 2-hydrohyisobutiric acid | 4.1214e-02 | 0.00118 | 0.00459 |
| 2-ketobutyric acid | 1.2230e-02 | 0.14231 | 0.15921 |
| D-glucosamine | 1.8819e-02 | 0.99515 | 1.76380 |
| Galactaric acid | 4.4212e-02 | 0.00791 | 0.00998 |
| Ureidopropionic acid | 1.5237e-02 | 0.03795 | 0.06087 |
| Valine | 3.8148e-02 | 0.00347 | 0.01001 |
| **Scenario 3** | | | |
| 2-hydrohyisobutiric acid | 4.1214e-02 | 0.00118 | 0.00460 |
| 2-ketobutyric acid | 1.2230e-02 | 0.14231 | 0.15921 |
| D-glucosamine | 1.8819e-02 | 0.99515 | 1.76380 |
| Galactaric acid | 4.4212e-02 | 0.00791 | 0.00998 |
| Ureidopropionic acid | 1.5237e-02 | 0.03795 | 0.06087 |
| Valine | 3.8148e-02 | 0.00347 | 0.01001 |
| **Scenario 4** | | | |
| 1,3-dimethyluric acid | 2.9904e-02 | 0.35083 | 0.39349 |
| 2-ketobutyric acid | 1.6108e-02 | 0.14243 | 0.15935 |
| D-glucosamine | 5.7520e-03 | 0.99516 | 1.76390 |
| D-xylose | 3.2820e-02 | 0.85314 | 1.31940 |
| Glutaric acid | 4.0660e-02 | 0.01671 | 0.02568 |
| carnosine | 1.3095e-02 | 0.91537 | 1.05890 |
| methylethylketone | 2.7011e-02 | 0.20313 | 0.22289 |
| naphthoic acid | 4.8989e-02 | 0.74213 | 1.05510 |
| serotonin | 2.1737e-02 | 0.01451 | 0.01320 |
| **Scenario 5** | | | |
| 1,3-dimethyluric acid | 3.5611e-02 | 0.35085 | 0.39349 |
| 2-hydrohyisobutiric acid | 2.7538e-02 | 0.00119 | 0.00459 |
| 2-ketobutyric acid | 1.4464e-02 | 0.14238 | 0.15929 |
| D-glucosamine | 6.2265e-03 | 0.99515 | 1.76380 |
| D-xylose | 3.6109e-02 | 0.85313 | 1.31940 |
| carnosine | 1.4847e-02 | 0.91538 | 1.05890 |
| methylethylketone | 2.7291e-02 | 0.20313 | 0.22289 |
| naphthoic acid | 4.8802e-02 | 0.74209 | 1.05500 |
| **Scenario 6** | | | |
| 1,3-dimethyluric acid | 3.6109e-02 | 0.35087 | 0.39350 |
| 2-hydrohyisobutiric_acid | 2.7538e-02 | 0.00119 | 0.00459 |
| 2-ketobutyric acid | 1.4213e-02 | 0.14236 | 0.15926 |
| D-glucosamine | 6.3086e-03 | 0.99515 | 1.76380 |
| D-xylose | 3.6109e-02 | 0.85313 | 1.31940 |
| carnosine | 1.5222e-02 | 0.91538 | 1.05890 |
| methylethylketone | 2.6749e-02 | 0.20314 | 0.22290 |
| naphthoic acid | 4.9423e-02 | 0.74206 | 1.05500 |
| serotonin | 2.1773e-02 | 0.01451 | 0.01320 |
| **Scenario 7** | | | |
| 2-hydrohyisobutiric_acid | 4.0971e-02 | 0.00119 | 0.00459 |
| 2-ketobutyric acid | 8.9131e-03 | 0.14203 | 0.15889 |
| D-glucosamine | 4.4267e-03 | 0.99515 | 1.76380 |
| Ureidopropionic acid | 3.5827e-02 | 0.03795 | 0.06087 |
| carnosine | 2.2892e-02 | 0.91538 | 1.05890 |
| cinnamic acid | 3.2430e-02 | 0.23900 | 0.59846 |
| methylethylketone | 3.5827e-02 | 0.20315 | 0.22290 |
| serotonin | 2.9176e-02 | 0.01449 | 0.01319 |
| triethanolamine | 4.9844e-02 | 0.24443 | 0.37839 |
| **Scenario 8** | | | |
| 2-hydrohyisobutiric acid | 4.1357e-02 | 0.00119 | 0.00459 |
| 2-ketobutyric acid | 8.0560e-03 | 0.14224 | 0.15913 |
| D-glucosamine | 1.9776e-02 | 0.99515 | 1.76380 |
| Ureidopropionic acid | 1.6651e-02 | 0.03795 | 0.06087 |
| Valine | 3.9845e-02 | 0.00347 | 0.01001 |
| butyric acid | 4.8508e-02 | 1.64480 | 2.66730 |
| serotonin | 4.7838e-02 | 0.01448 | 0.01318 |
| triethanolamine | 4.1439e-02 | 0.24443 | 0.37839 |
| **Scenario 9** | | | |
| 1,3-dimethyluric acid | 2.9904e-02 | 0.35083 | 0.35087 |
| 2-ketobutyric acid | 1.6108e-02 | 0.14243 | 0.00119 |
| D-glucosamine | 5.7520e-03 | 0.99516 | 0.02694 |
| D-xylose | 3.2820e-02 | 0.85314 | 0.99515 |
| Glutaric acid | 4.0660e-02 | 0.01671 | 0.85313 |
| carnosine | 1.3095e-02 | 0.91537 | 0.91538 |
| methylethylketone | 2.7011e-02 | 0.20313 | 0.20314 |
| naphthoic acid | 4.8989e-02 | 0.74213 | 0.74206 |
| serotonin | 2.1737e-02 | 0.01451 | 0.01451 |
| **Scenario 10** | | | |
| 1,3-dimethyluric acid | 2.9904e-02 | 0.35087 | 0.39350 |
| 2-hydrohyisobutiric acid | 1.6108e-02 | 0.00119 | 0.00459 |
| 2-ketobutyric acid | 1.4276e-02 | 0.14236 | 0.15926 |
| D-glucosamine | 3.2820e-02 | 0.99515 | 1.76380 |
| D-xylose | 4.0660e-02 | 0.85313 | 1.31940 |
| carnosine | 1.3095e-02 | 0.91538 | 1.05890 |
| methylethylketone | 2.7011e-02 | 0.20314 | 0.22290 |
| naphthoic acid | 4.8989e-02 | 0.74206 | 1.05500 |
| serotonin | 2.1737e-02 | 0.01451 | 0.01320 |
| **Scenario 16** | | | |
| 2-hydrohyisobutiric_acid | 4.1357e-02 | 0.00119 | 0.00459 |
| 2-ketobutyric acid | 8.0560e-03 | 0.14224 | 0.15913 |
| D-glucosamine | 1.9776e-02 | 0.99515 | 1.76380 |
| Ureidopropionic acid | 1.6651e-02 | 0.03795 | 0.06087 |
| Valine | 3.9845e-02 | 0.00347 | 0.01001 |
| butyric acid | 4.8508e-02 | 1.64480 | 2.66703 |
| serotonin | 4.7838e-02 | 0.01448 | 0.01318 |
| triethanolamine | 4.1439e-02 | 0.24443 | 0.37839 |
| **Scenario 17** | | | |
| 1,3-dimethyluric acid | 3.5611e-02 | 0.35085 | 0.39349 |
| 2-hydrohyisobutiric_acid | 2.7538e-02 | 0.00119 | 0.00459 |
| 2-ketobutyric acid | 1.4464e-02 | 0.14238 | 0.15929 |
| D-glucosamine | 6.2265e-03 | 0.99515 | 1.76380 |
| D-xylose | 3.6109e-02 | 0.85313 | 1.31940 |
| carnosine | 1.4847e-02 | 0.91538 | 1.05890 |
| methylethylketone | 2.7291e-02 | 0.20313 | 0.22289 |
| naphthoic acid | 4.8802e-02 | 0.742090 | 1.05500 |
| serotonin | 2.0768e-02 | 0.01451 | 0.01320 |
| **Scenario 19** | | | |
| 1,3-dimethyluric acid | 3.1584e-02 | 0.35083 | 0.39349 |
| 2-ketobutyric acid | 1.6108e-02 | 0.14243 | 0.15935 |
| D-glucosamine | 5.7520e-03 | 0.99515 | 1.76380 |
| D-xylose | 3.2820e-02 | 0.85313 | 1.31940 |
| Glutaric acid | 4.0106e-02 | 0.01671 | 0.02568 |
| carnosine | 1.3195e-02 | 0.91538 | 1.05890 |
| methylethylketone | 2.7011e-02 | 0.20312 | 0.22288 |
| naphthoic acid | 4.8802e-02 | 0.74214 | 1.05510 |
| serotonin | 1.9420e-02 | 0.01451 | 0.01320 |
| **Scenario 21** | | | |
| 2-hydrohyisobutiric acid | 4.0971e-02 | 0.00119 | 0.00459 |
| 2-ketobutyric acid | 8.9131e-03 | 0.14203 | 0.15889 |
| D-glucosamine | 4.4267e-03 | 0.99515 | 1.76380 |
| Ureidopropionic acid | 3.5827e-02 | 0.03795 | 0.06087 |
| carnosine | 2.2892e-02 | 0.91538 | 1.05890 |
| cinnamic acid | 3.2430e-02 | 0.23900 | 0.59846 |
| methylethylketone | 3.5827e-02 | 0.20315 | 0.22290 |
| serotonin | 2.9176e-02 | 0.01449 | 0.01319 |
| triethanolamine | 4.9844e-02 | 0.24443 | 0.37839 |

## Experiment and materials

Urine samples for T2DM group and control group were collected during study described in ref. 5.

*Recording of $^1H$ NMR spectra of 348 pure components*

All measurements were performed on a Bruker AVANCE 600 MHz spectrometer, operating at 298 K. Samples were dissolved in 700 µL phosphate buffer (100 mM, pH 7.2 prepared with D2O) prior to NMR measurement. 3-(Trimethylsilyl)-1-propane sulfonic acid sodium salt was used as an internal standard. Water suppression using excitation sculpting with gradients was applied. $^1H$ spectra at a spectral width of 6.700 Hz with 16K data points and a digital resolution of 0.41 Hz per point were measured with 64 scans (time delay 2 sec, acquisition time 1.22 sec, pulse with 90).

## Independent analytical determination of T2DM-discriminative metabolites using HPLC-MS/MS analysis of urine samples

In this section we present experimental details related to the identification of L-valine (VAL), 3-ureidopropionic acid (UPA), serotonin (SER), carnosine (CAR) and L-allo-Isoleucine (AILE) in urine samples of diabetic patients by HPLC-MS/MS method.

*Chemicals*

L-valine was purchased from Fluka (Buchs, Swiss), 3-ureidopropionic acid, L-alloisoleucine and serotonin from Sigma Adrich (Saint Louis, USA) and carnosine from TCI (Tokyo, Japan).

LC-MS grade water and HPLC gradient-grade methanol (both VWR Chemicals, Radnor, USA) were used with analytical-grade formic acid (FA) (Acros Organics, Geel, Belgium) for mobile phase preparation. Trifluoroacetic acid (TFA) analytical grade was purchased from Sigma Adrich (Saint Louis, USA).

### *Preparation of standard solutions*

Stock solution of L-valine was prepared as 1 mg/mL solution in 0.5 M TFA. 3-ureidopropionic acid, carnosine and L-allo-Isoleucine were prepared as 1 mg/mL solutions in LC-MS grade water. 1 mg/mL stock solution of serotonin was prepared by dissolving of serotonin in mixture methanol/LC-MS grade water 1:4. Aliquots of the particular standard stock solution were diluted together in 0.5 M TFA to yield concentrations of 10 *μ*g/mL and 1 *μ*g/mL of each substance, respectively.

### *Sample preparation*

The urine samples were prepared as described previously (ref 5). Following lyophilization, 10 mg of sample was dissolved in 500 µL of 0.5 M TFA. Spiked samples were prepared by adding 5 µL of a standard mixture (10 µg/mL in 0.5 M TFA) to a 70 µL aliquot of the sample solution. Non-spiked samples were prepared using the same volume of the sample solution, with 5 µL of 0.5 M TFA added instead of the standard mixture. 5 µL of the resulting clear solution was injected onto the LC column.

### *LC-MS/MS conditions*

The LC-MS/MS analysis was performed for identification of L-valine, 3-ureidopropionic acid, serotonin, carnosine and L-alloisoleucine in urine samples of diabetic patients.

The analysis was carried out using an Agilent Technologies 1200 series HPLC system equipped with a binary pump, a vacuum membrane degasser, an automated autosampler and injector interfaced with 6420 triple quadropole mass spectrometer with electrospray ionization source (ESI) (Agilent Technologies Inc., Palo Alto, CA, USA).

The separation was performed on Zorbax XDB C18 column (75 x 4.6 mm, 3.5 *μ*m particle size) (Agilent Technologies Inc., Palo Alto, CA, USA). Solvents for the analysis were 0.1% formic acid (FA) in water (solvent A) and methanol (solvent B). The gradient was applied as follows: 0 min 100% A, 0-4 min 100% A, 4-13 min 100% A -0% A, 13-15 min 0% A, 15.1-23 min 100% A. Flow rate was 0.3 mL/min.

The electrospray ionization source was operated in a positive mode and analytes were detected in the multiple reaction monitoring (MRM) mode with a dwell time of 50 ms per MRM transition. The desolvation gas temperature was 300 $^0$C with flow rate of 8.0 L/min. The capillary voltage was 3.5 kV. The collision gas was nitrogen. The MRM transitions of precursor to product ion pairs with optimal collision energies and fragmentor voltages are shown in the

Table S34. All data acquisition and processing were performed using Agilent MassHunter software.

**Table S34**. The retention times, fragmentor voltages, MRM transitions and collision energies for particular analyte

| analyte | retention times/min | fragmentor/V | MRM transition | collision E/V |
|---|---|---|---|---|
| CAR | 3.6 | 135 | 227-156 | 10 |
| CAR | 3.6 | 135 | 227-110 | 20 |
| SER | 11.9 | 70 | 177-160 | 10 |
| SER | 11.9 | 70 | 177-132 | 20 |
| UPA | 4.3 | 70 | 133-115 | 5 |
| UPA | 4.3 | 70 | 133-72 | 5 |
| AILE | 8.1 | 70 | 132-86 | 5 |
| AILE | 8.1 | 70 | 132-44 | 20 |
| VAL | 4.1 | 70 | 118-72 | 10 |
| VAL | 4.1 | 70 | 118-55 | 10 |

### *Optimization of sample preparation, mass spectrometry and chromatography*

The identification of target analytes is conducted by comparison of retention times between MRM chromatograms of standard sample and the corresponding urine sample. Identification is confirmed by area increase of particular analytes in spiked samples. For each analyte, the ionization and collision-induced dissociation conditions were systematically optimized to achieve the highest possible detector response. Each analyte was identified based on two MRM transitions, selected according to the specificity and intensity of the corresponding product ions. Urine samples were collected after very simple cleaning procedure, without washing the matrix, and they still contain a lot of dissolved salts. It is a disadvantage for LC-MS/MS analysis, so in start we assumed in a partially lack of sensitivity. The urine samples were completely soluble in water and in diluted acid. Although partial suppression of analyte responses occurs under acidic conditions and higher responses are observed in water, the samples were dissolved in an acidic medium to increase the retention of hydrophilic analytes. An acidification of samples with trifluoroacetic acid caused formation of ion-pairs [1]. It was noted that addition of TFA increased a retention time of hydrophilic analyte, by forming ion-pair with the amino groups of molecules. On Zorbax column without using an ion-pairing reagent, hydrophilic analyte like valine was poorly retained on column and eluted in void volume.

1. B. Cai, J. Li, Analytica Chimica Acta 399 (1999) 249–258.

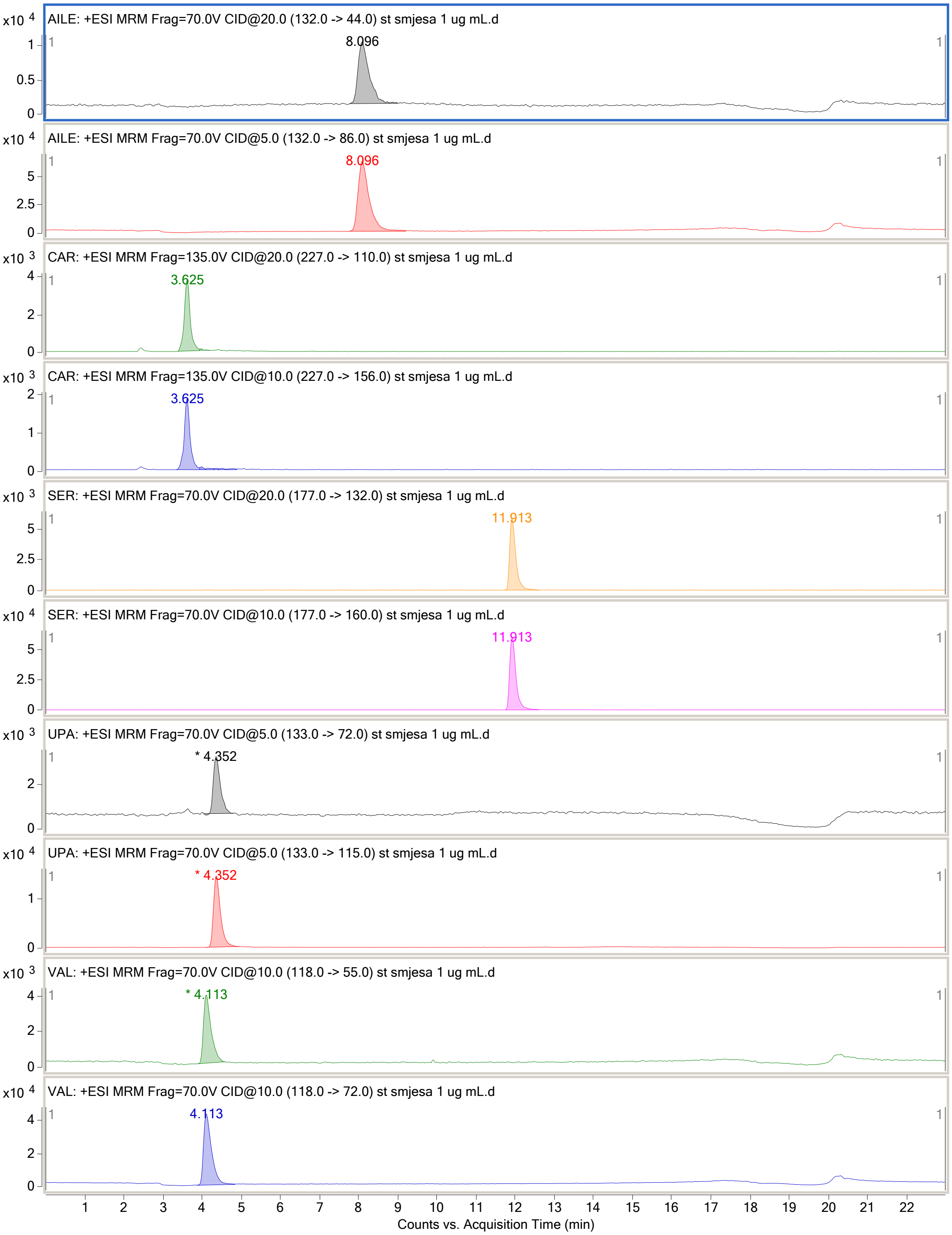

**Figure S7**. MRM chromatograms od 1 $\mu$g/mL standard sample

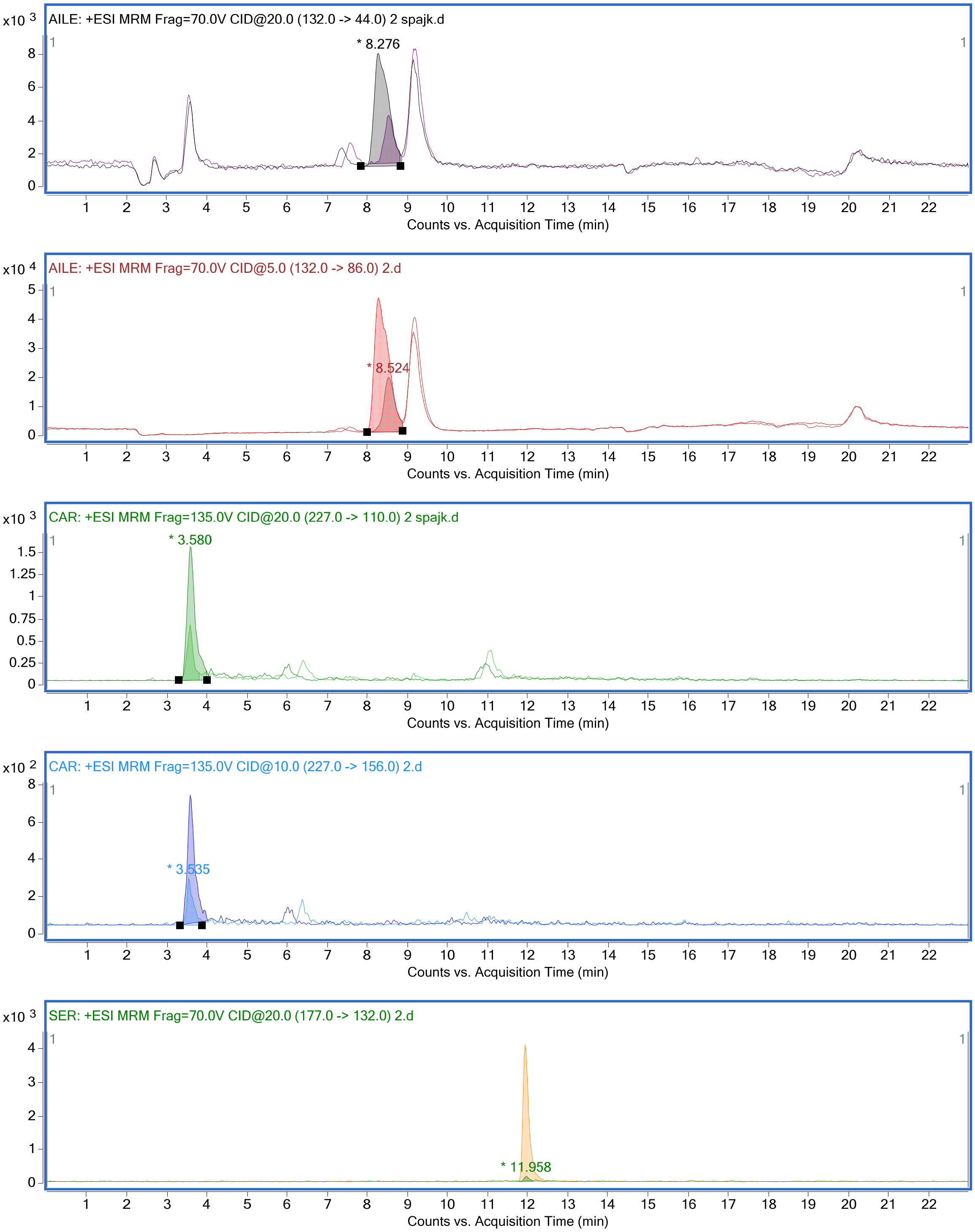

x10 3
AILE: +ESI MRM Frag=70.0V CID@20.0 (132.0 -> 44.0) 2 spajk.d
1 1
* 8.276
8
6
4
2
0
1 2 3 4 5 6 7 8 9 10 11 12 13 14 15 16 17 18 19 20 21 22
Counts vs. Acquisition Time (min)
x10 4
AILE: +ESI MRM Frag=70.0V CID@5.0 (132.0 -> 86.0) 2.d
1 1
* 8.524
5
4
3
2
1
0
1 2 3 4 5 6 7 8 9 10 11 12 13 14 15 16 17 18 19 20 21 22
Counts vs. Acquisition Time (min)
x10 3
CAR: +ESI MRM Frag=135.0V CID@20.0 (227.0 -> 110.0) 2 spajk.d
1 1
* 3.580
1.5
1.25
1
0.75
0.5
0.25
0
1 2 3 4 5 6 7 8 9 10 11 12 13 14 15 16 17 18 19 20 21 22
Counts vs. Acquisition Time (min)
x10 2
CAR: +ESI MRM Frag=135.0V CID@10.0 (227.0 -> 156.0) 2.d
1 1
* 3.535
8
6
4
2
0
1 2 3 4 5 6 7 8 9 10 11 12 13 14 15 16 17 18 19 20 21 22
Counts vs. Acquisition Time (min)
x10 3
SER: +ESI MRM Frag=70.0V CID@20.0 (177.0 -> 132.0) 2.d
1 1
* 11.958
4
3
2
1
0
1 2 3 4 5 6 7 8 9 10 11 12 13 14 15 16 17 18 19 20 21 22
Counts vs. Acquisition Time (min)

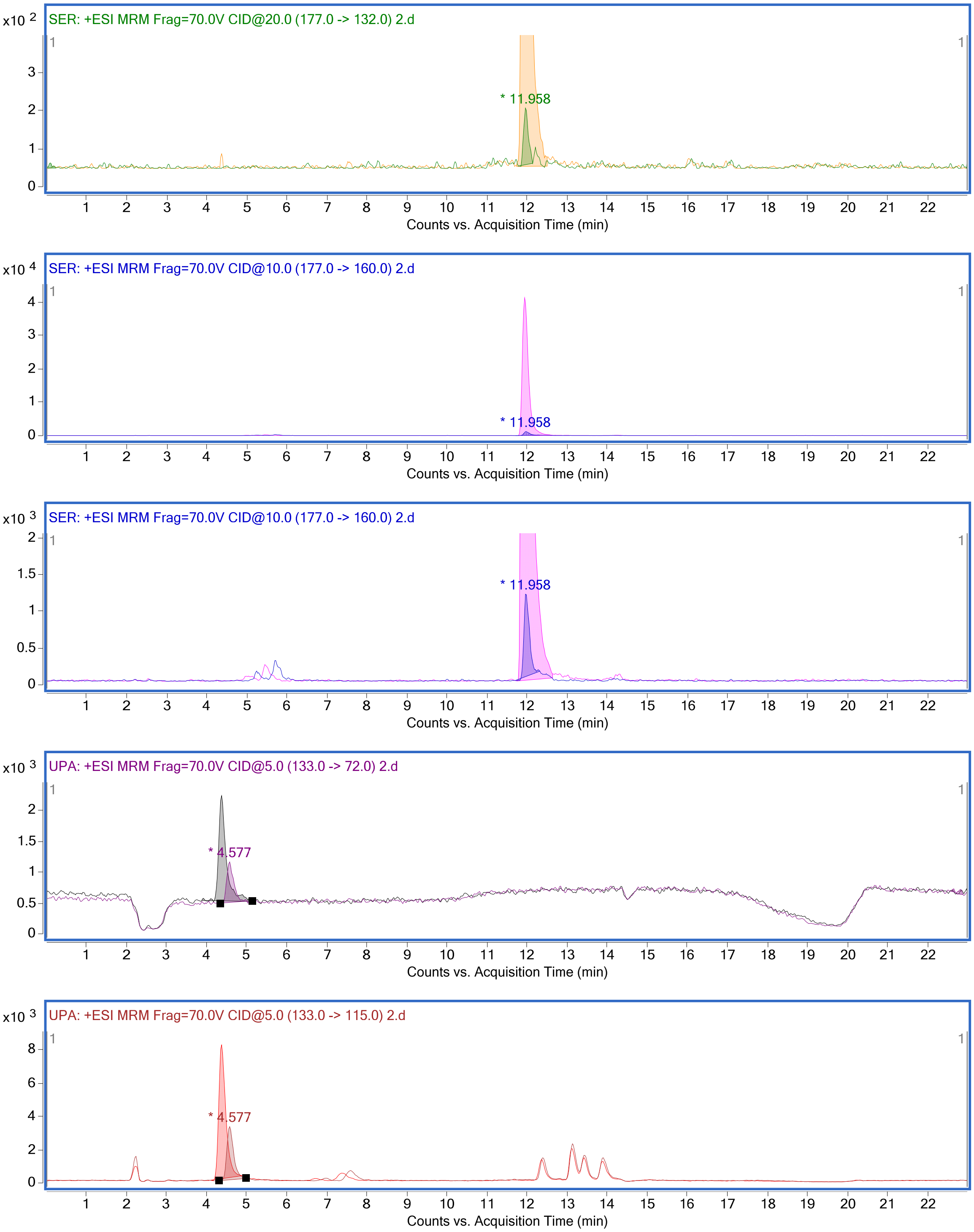

x10 2
SER: +ESI MRM Frag=70.0V CID@20.0 (177.0 -> 132.0) 2.d
1
1
* 11.958
3
2
1
0
1 2 3 4 5 6 7 8 9 10 11 12 13 14 15 16 17 18 19 20 21 22
Counts vs. Acquisition Time (min)
x10 4
SER: +ESI MRM Frag=70.0V CID@10.0 (177.0 -> 160.0) 2.d
1
1
* 11.958
4
3
2
1
0
1 2 3 4 5 6 7 8 9 10 11 12 13 14 15 16 17 18 19 20 21 22
Counts vs. Acquisition Time (min)
x10 3
SER: +ESI MRM Frag=70.0V CID@10.0 (177.0 -> 160.0) 2.d
1
1
* 11.958
2
1.5
1
0.5
0
1 2 3 4 5 6 7 8 9 10 11 12 13 14 15 16 17 18 19 20 21 22
Counts vs. Acquisition Time (min)
x10 3
UPA: +ESI MRM Frag=70.0V CID@5.0 (133.0 -> 72.0) 2.d
1
1
* 4.577
2
1.5
1
0.5
0
1 2 3 4 5 6 7 8 9 10 11 12 13 14 15 16 17 18 19 20 21 22
Counts vs. Acquisition Time (min)
x10 3
UPA: +ESI MRM Frag=70.0V CID@5.0 (133.0 -> 115.0) 2.d
1
1
* 4.577
8
6
4
2
0
1 2 3 4 5 6 7 8 9 10 11 12 13 14 15 16 17 18 19 20 21 22
Counts vs. Acquisition Time (min)

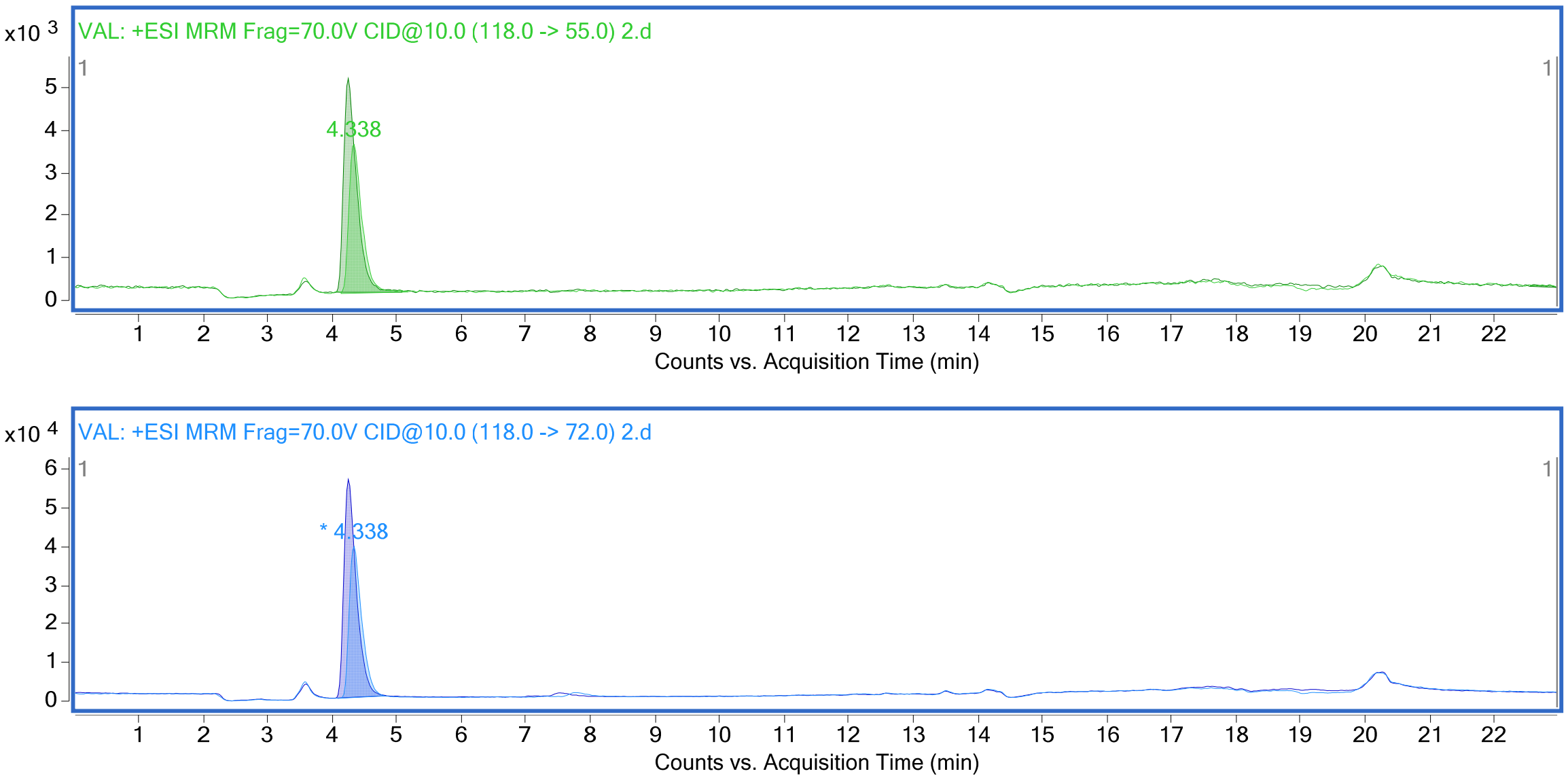

**Figure S8**. MRM chromatograms (overlaid non-spiked and spiked) of urine sample no. 2 for every MRM transition

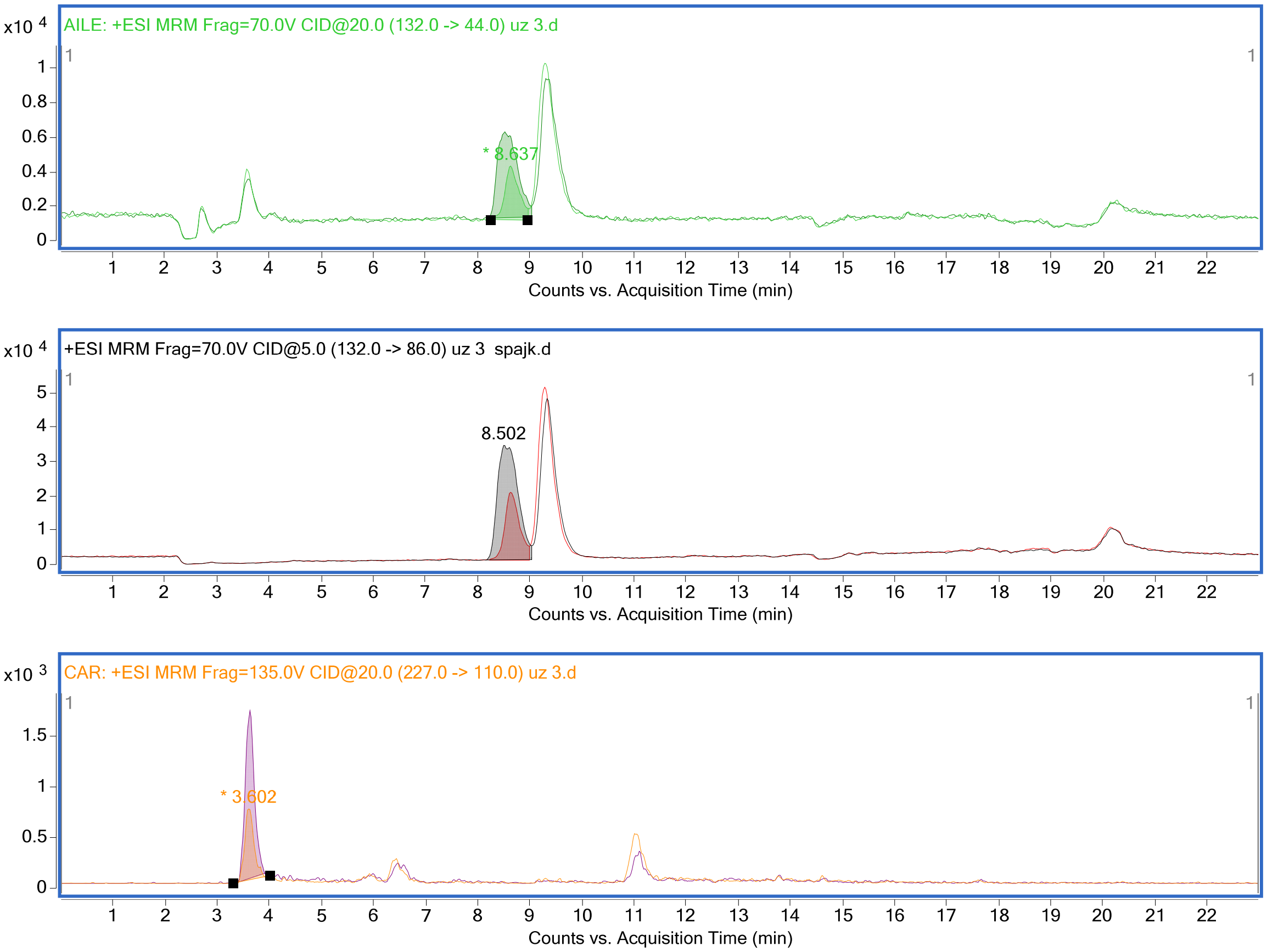

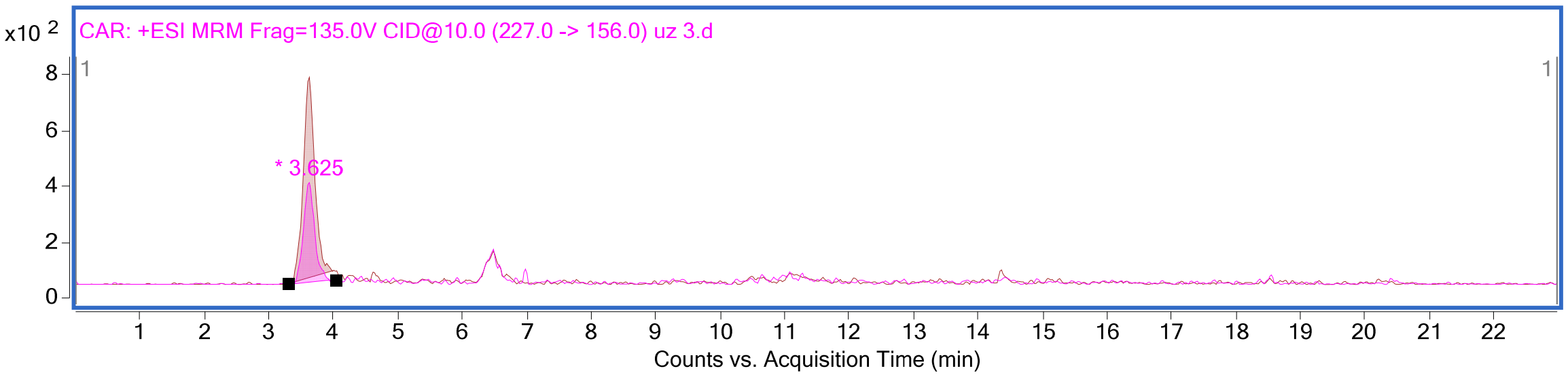

x10 2
CAR: +ESI MRM Frag=135.0V CID@10.0 (227.0 -> 156.0) uz 3.d
1 1
8 6 4 2 0
* 3.625
1 2 3 4 5 6 7 8 9 10 11 12 13 14 15 16 17 18 19 20 21 22
Counts vs. Acquisition Time (min)

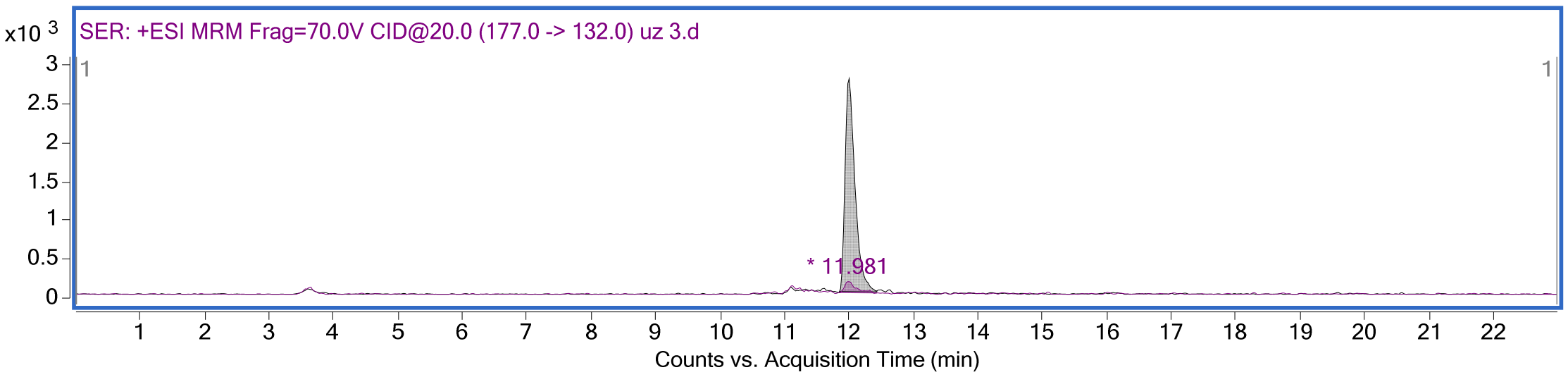

x10 3
SER: +ESI MRM Frag=70.0V CID@20.0 (177.0 -> 132.0) uz 3.d
1 1
3 2.5 2 1.5 1 0.5 0
* 11.981
1 2 3 4 5 6 7 8 9 10 11 12 13 14 15 16 17 18 19 20 21 22
Counts vs. Acquisition Time (min)

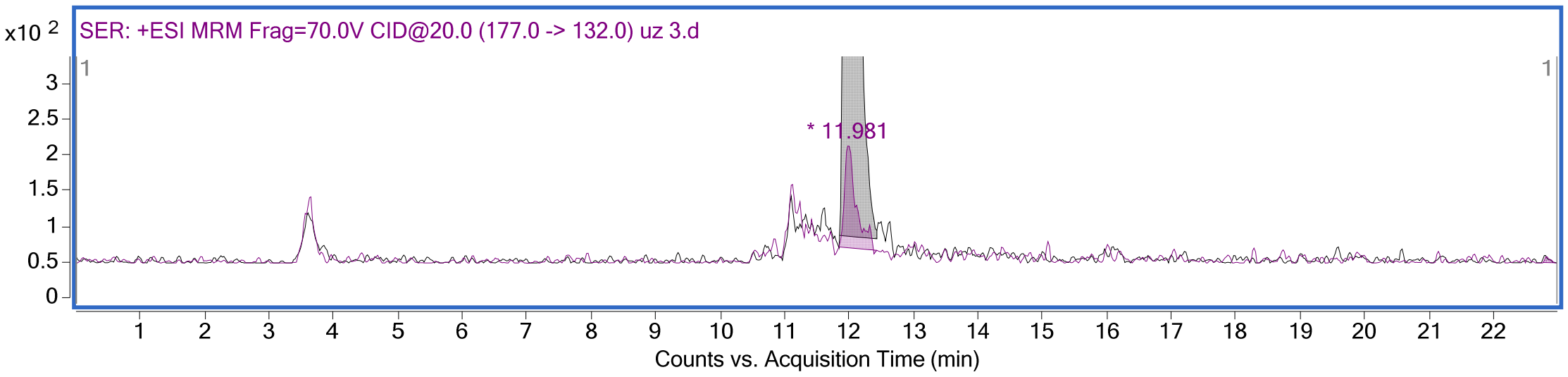

x10 2
SER: +ESI MRM Frag=70.0V CID@20.0 (177.0 -> 132.0) uz 3.d
1 1
3 2.5 2 1.5 1 0.5 0
* 11.981
1 2 3 4 5 6 7 8 9 10 11 12 13 14 15 16 17 18 19 20 21 22
Counts vs. Acquisition Time (min)

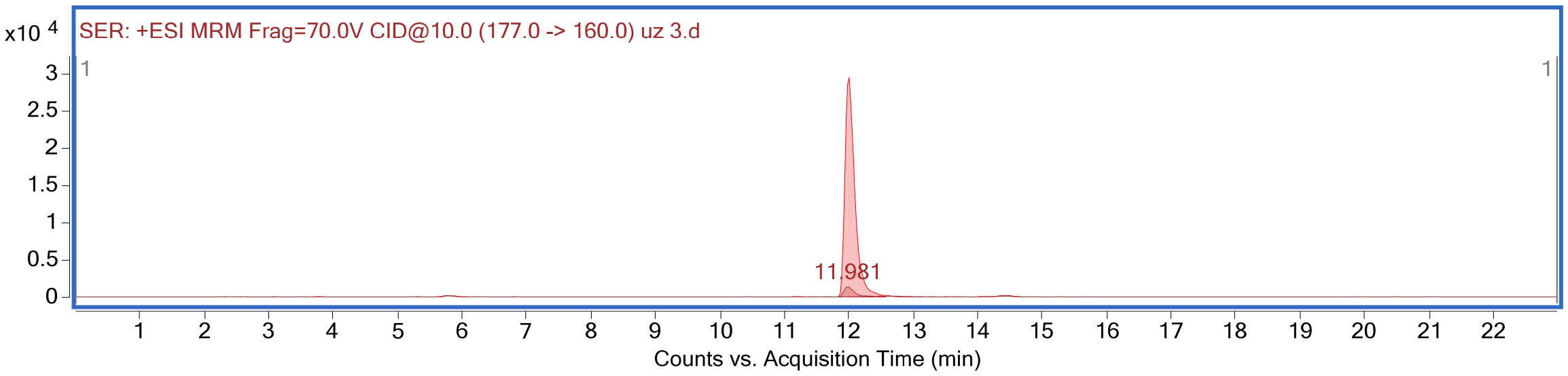

x10 4
SER: +ESI MRM Frag=70.0V CID@10.0 (177.0 -> 160.0) uz 3.d
1 1
3 2.5 2 1.5 1 0.5 0
11.981
1 2 3 4 5 6 7 8 9 10 11 12 13 14 15 16 17 18 19 20 21 22
Counts vs. Acquisition Time (min)

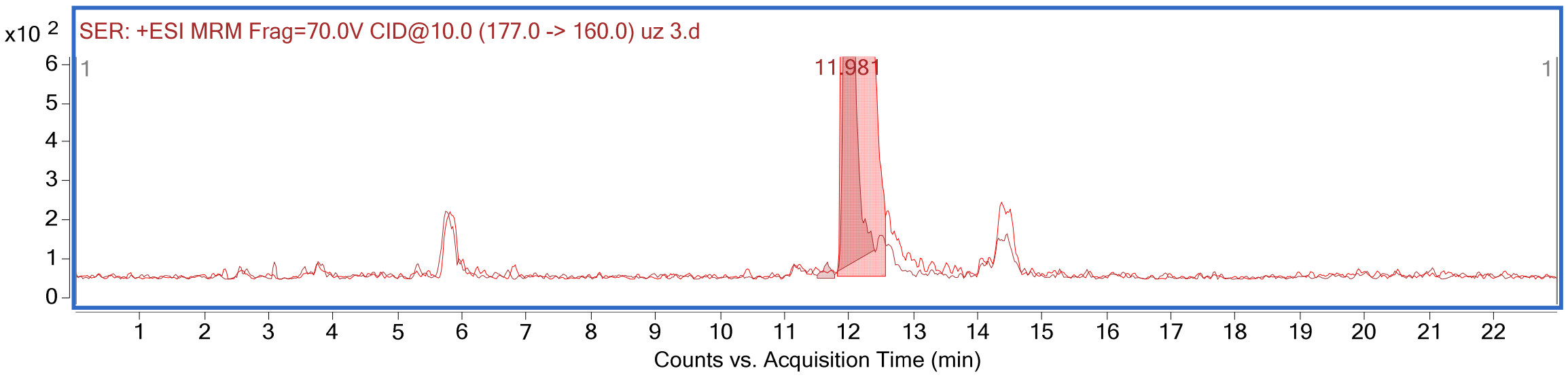

x10 2
SER: +ESI MRM Frag=70.0V CID@10.0 (177.0 -> 160.0) uz 3.d
1 1
6 5 4 3 2 1 0
11.981
1 2 3 4 5 6 7 8 9 10 11 12 13 14 15 16 17 18 19 20 21 22
Counts vs. Acquisition Time (min)

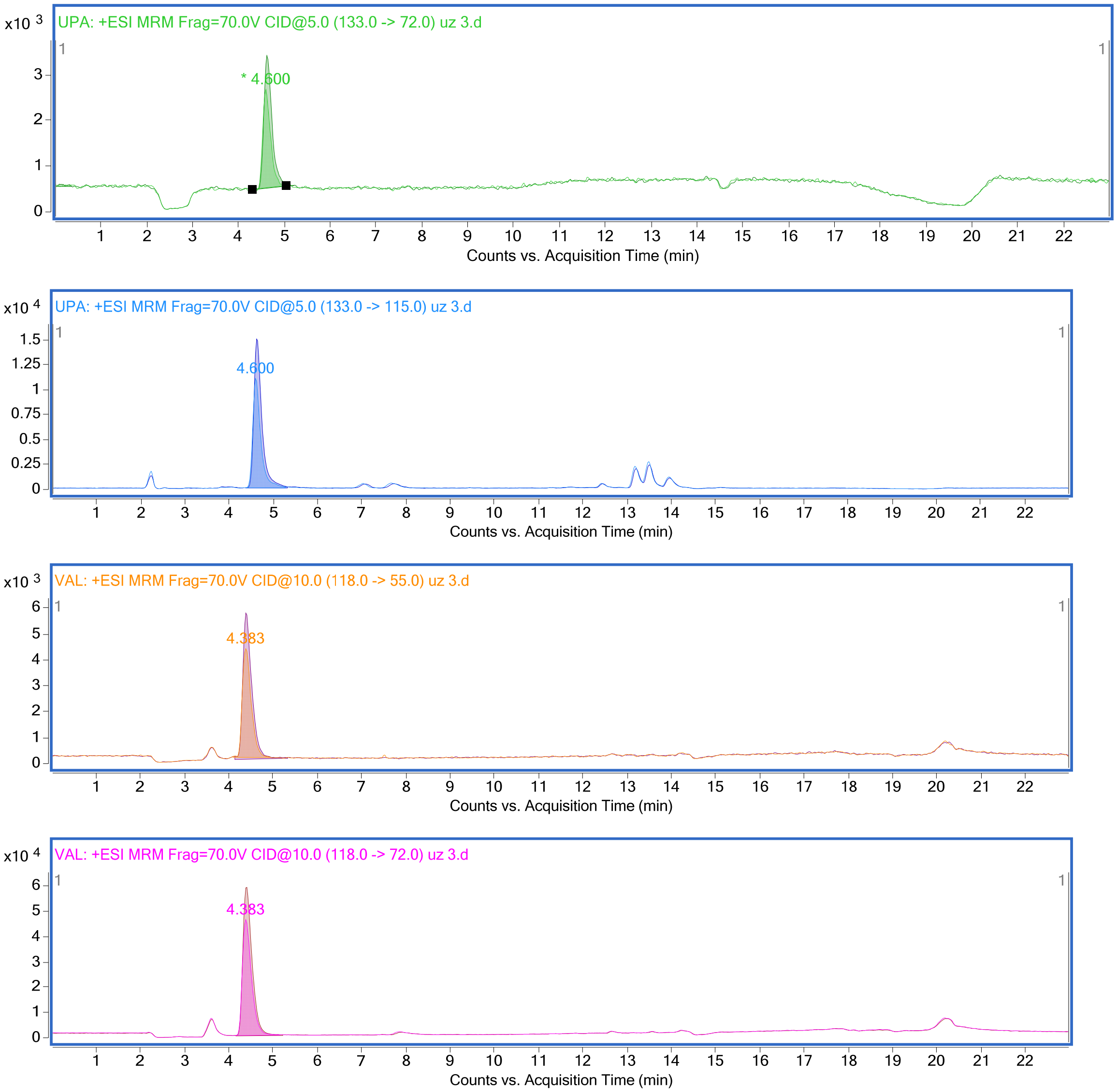

**Figure S9**. MRM chromatograms (overlaid non-spiked and spiked) of urine sample no. 3 for every MRM transition

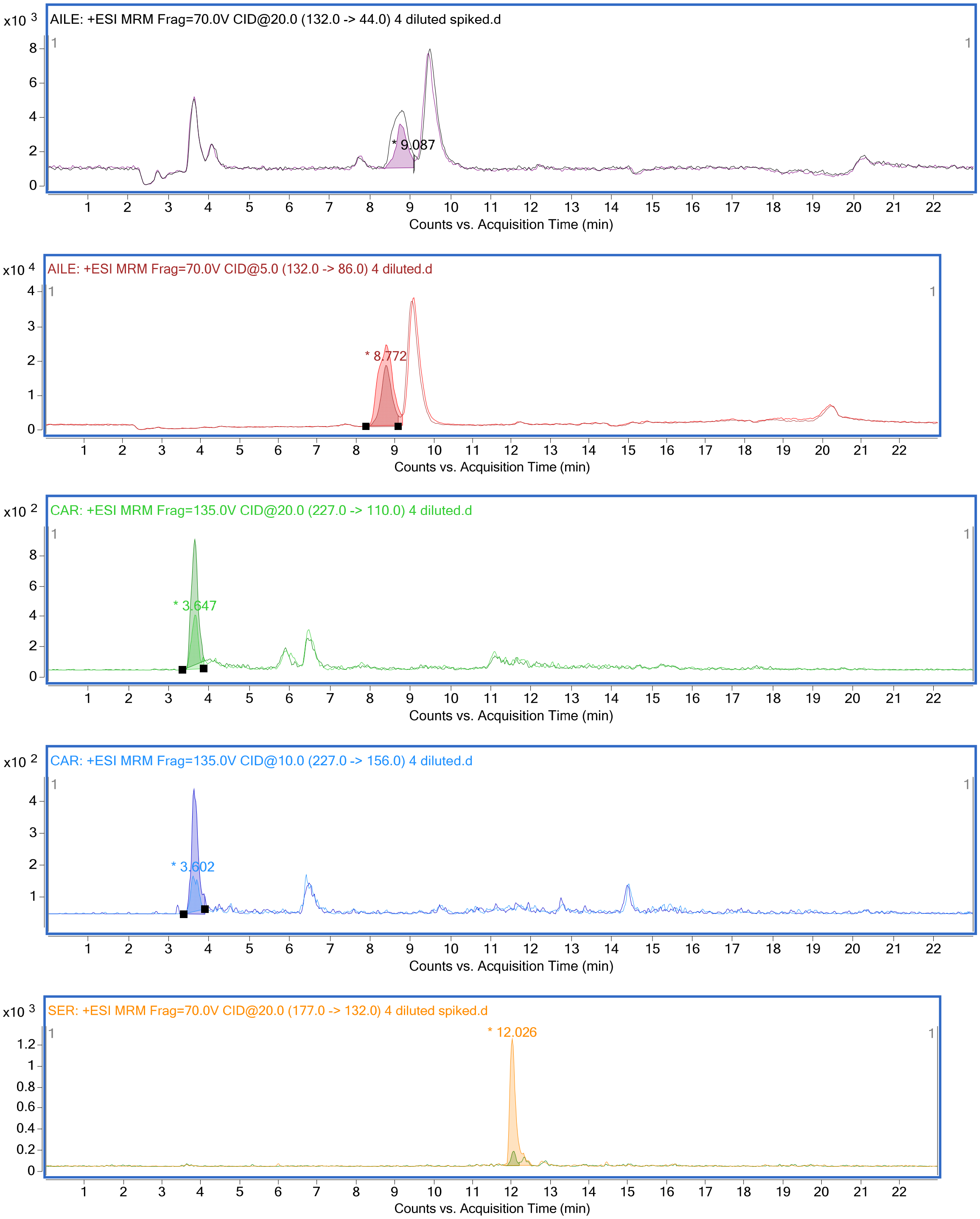

x10 3
AILE: +ESI MRM Frag=70.0V CID@20.0 (132.0 -> 44.0) 4 diluted spiked.d
1 1
8
6
4
2
0
* 9.087
1 2 3 4 5 6 7 8 9 10 11 12 13 14 15 16 17 18 19 20 21 22
Counts vs. Acquisition Time (min)
x10 4
AILE: +ESI MRM Frag=70.0V CID@5.0 (132.0 -> 86.0) 4 diluted.d
1 1
4
3
2
1
0
* 8.772
1 2 3 4 5 6 7 8 9 10 11 12 13 14 15 16 17 18 19 20 21 22
Counts vs. Acquisition Time (min)
x10 2
CAR: +ESI MRM Frag=135.0V CID@20.0 (227.0 -> 110.0) 4 diluted.d
1 1
8
6
4
2
0
* 3.647
1 2 3 4 5 6 7 8 9 10 11 12 13 14 15 16 17 18 19 20 21 22
Counts vs. Acquisition Time (min)
x10 2
CAR: +ESI MRM Frag=135.0V CID@10.0 (227.0 -> 156.0) 4 diluted.d
1 1
4
3
2
1
* 3.602
1 2 3 4 5 6 7 8 9 10 11 12 13 14 15 16 17 18 19 20 21 22
Counts vs. Acquisition Time (min)
x10 3
SER: +ESI MRM Frag=70.0V CID@20.0 (177.0 -> 132.0) 4 diluted spiked.d
1 1
1.2
1
0.8
0.6
0.4
0.2
0
* 12.026
1 2 3 4 5 6 7 8 9 10 11 12 13 14 15 16 17 18 19 20 21 22
Counts vs. Acquisition Time (min)

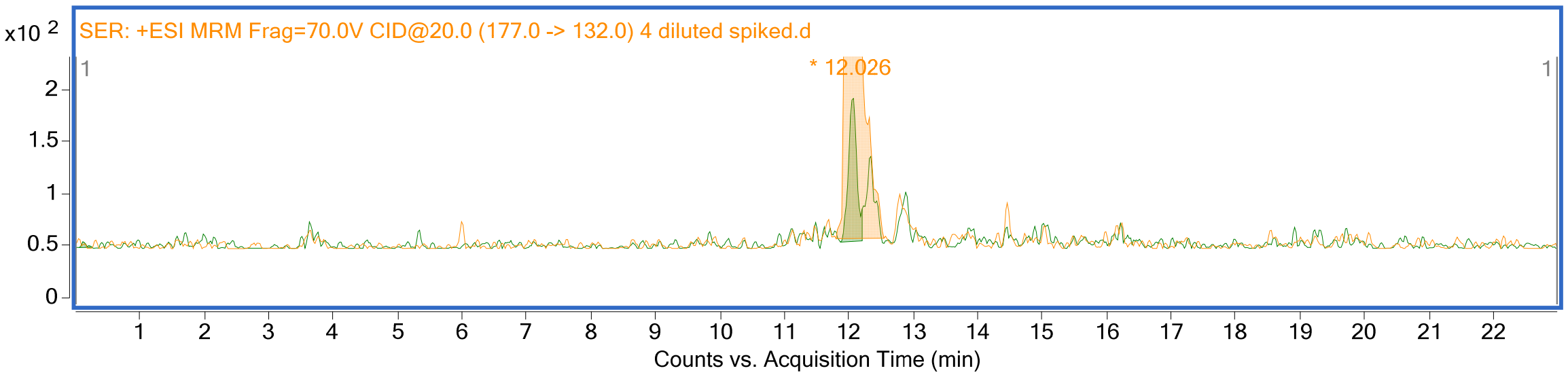

x10 2
SER: +ESI MRM Frag=70.0V CID@20.0 (177.0 -> 132.0) 4 diluted spiked.d
1
* 12.026
1
2
1.5
1
0.5
0
1 2 3 4 5 6 7 8 9 10 11 12 13 14 15 16 17 18 19 20 21 22
Counts vs. Acquisition Time (min)

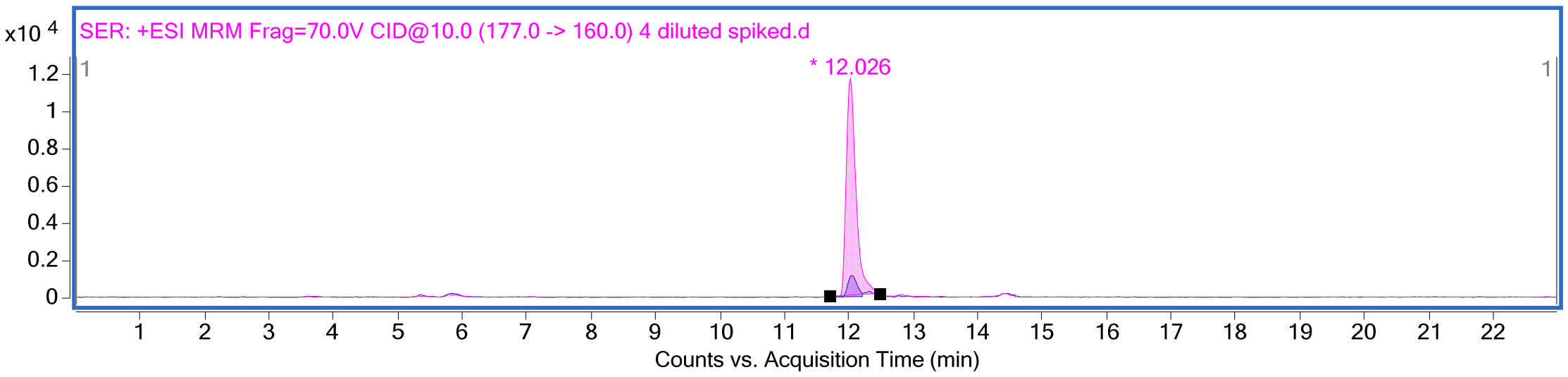

x10 4
SER: +ESI MRM Frag=70.0V CID@10.0 (177.0 -> 160.0) 4 diluted spiked.d
1
* 12.026
1
1.2
1
0.8
0.6
0.4
0.2
0
1 2 3 4 5 6 7 8 9 10 11 12 13 14 15 16 17 18 19 20 21 22
Counts vs. Acquisition Time (min)

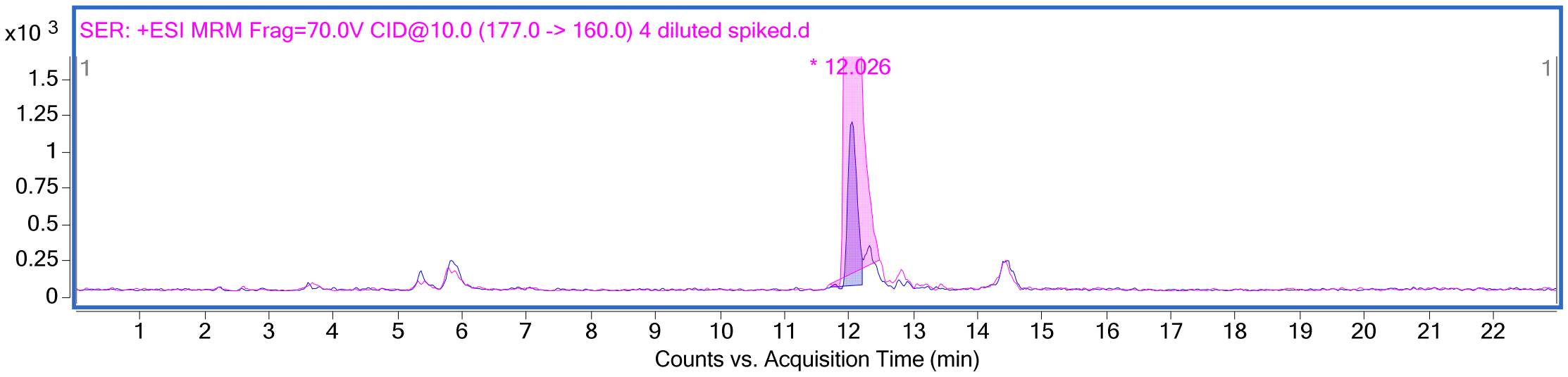

x10 3
SER: +ESI MRM Frag=70.0V CID@10.0 (177.0 -> 160.0) 4 diluted spiked.d
1
* 12.026
1
1.5
1.25
1
0.75
0.5
0.25
0
1 2 3 4 5 6 7 8 9 10 11 12 13 14 15 16 17 18 19 20 21 22
Counts vs. Acquisition Time (min)

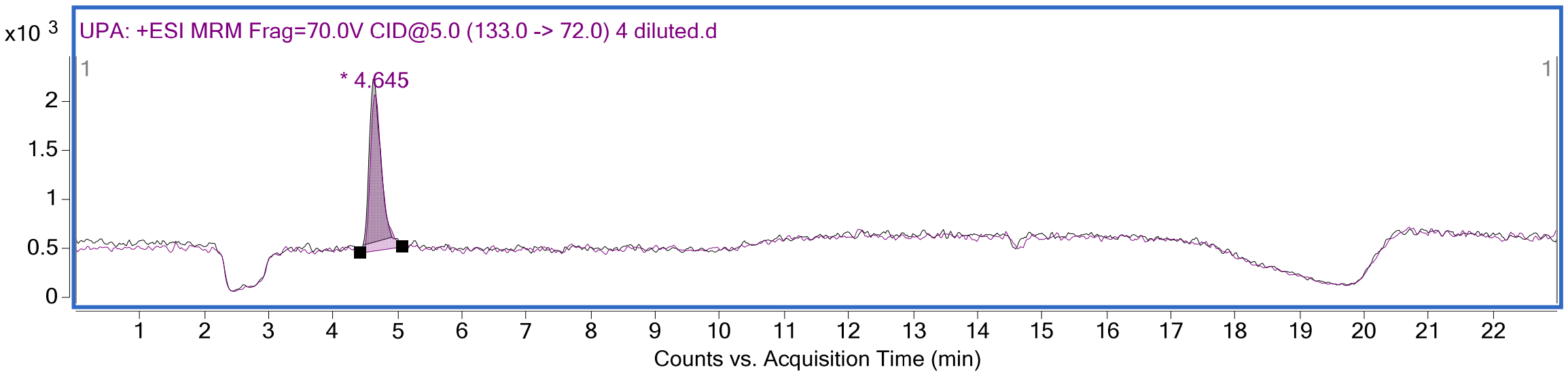

x10 3
UPA: +ESI MRM Frag=70.0V CID@5.0 (133.0 -> 72.0) 4 diluted.d
1
* 4.645
1
2
1.5
1
0.5
0
1 2 3 4 5 6 7 8 9 10 11 12 13 14 15 16 17 18 19 20 21 22
Counts vs. Acquisition Time (min)

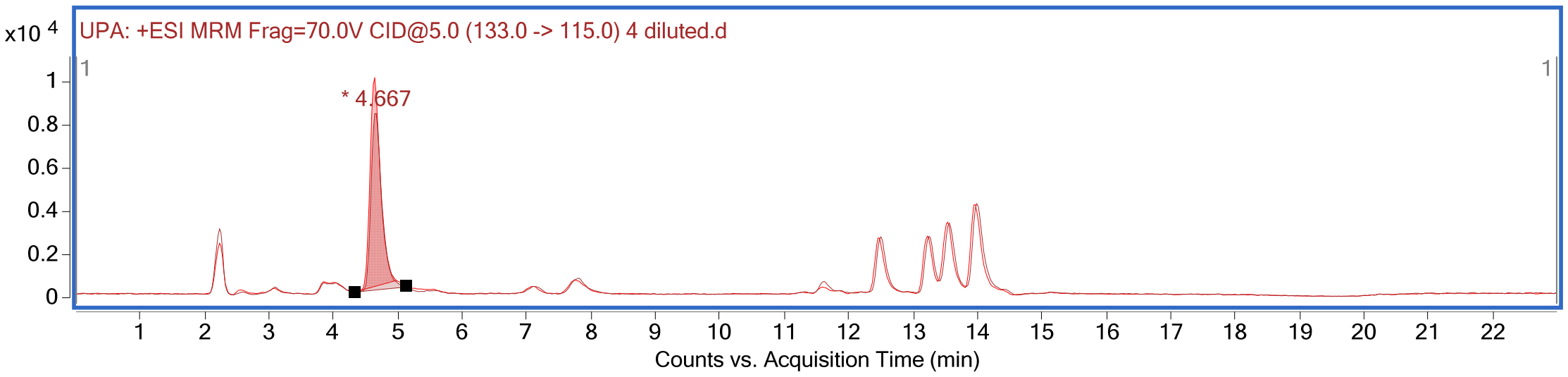

x10 4
UPA: +ESI MRM Frag=70.0V CID@5.0 (133.0 -> 115.0) 4 diluted.d
1
* 4.667
1
1
0.8
0.6
0.4
0.2
0
1 2 3 4 5 6 7 8 9 10 11 12 13 14 15 16 17 18 19 20 21 22
Counts vs. Acquisition Time (min)

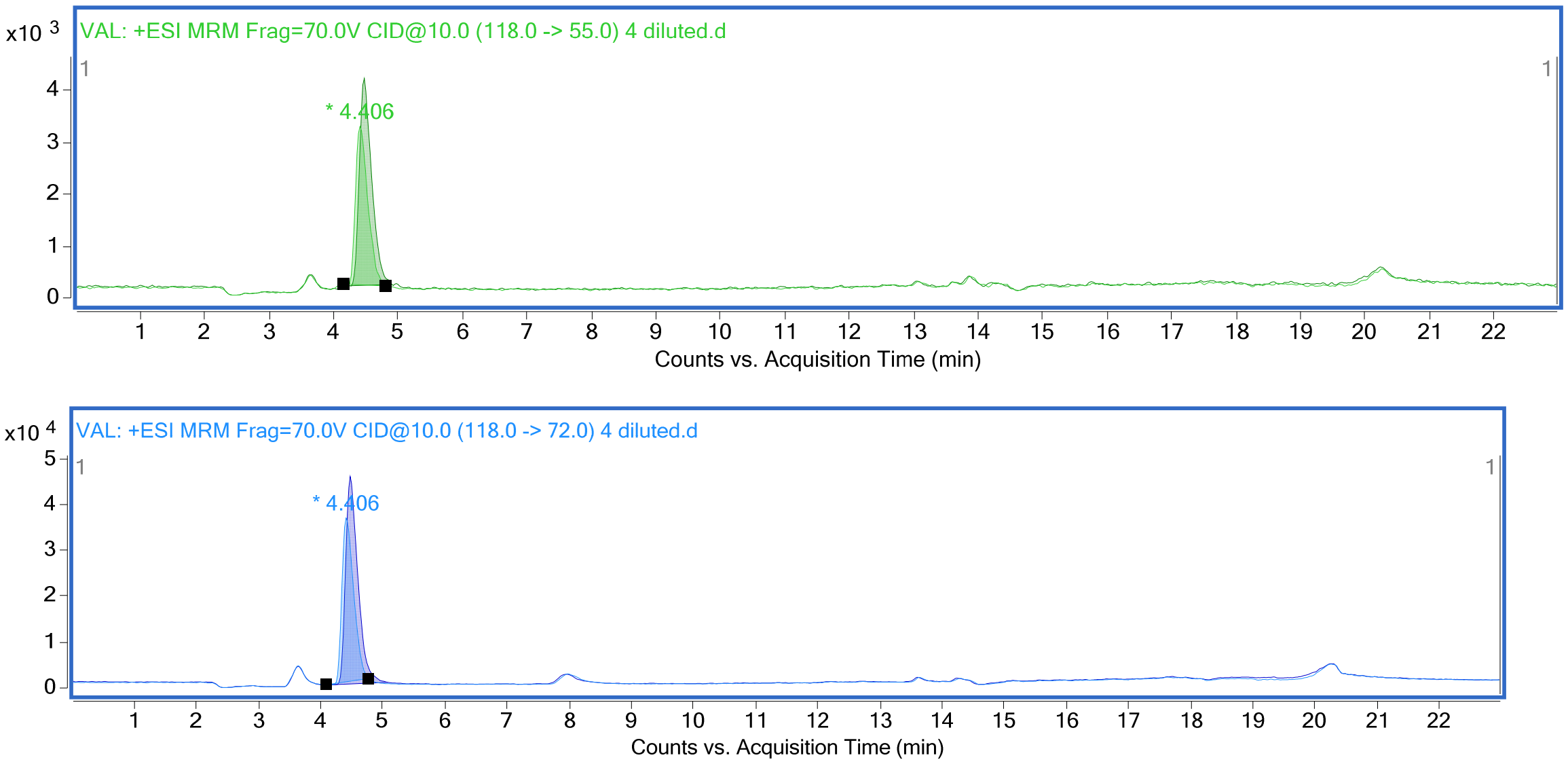

**Figure S10**. MRM chromatograms (overlaid nonspiked and spiked) of urine sample no. 4 for every MRM transition

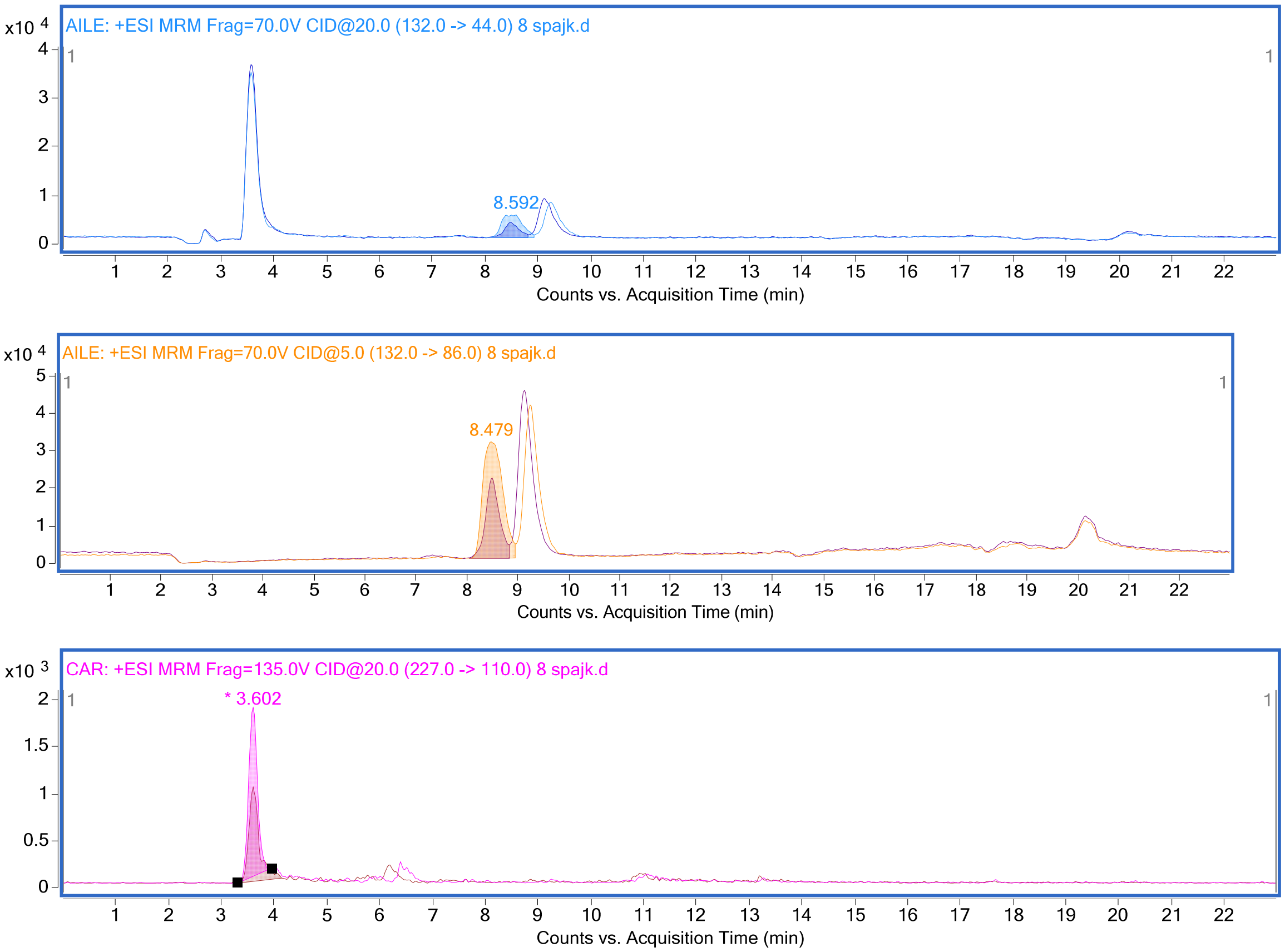

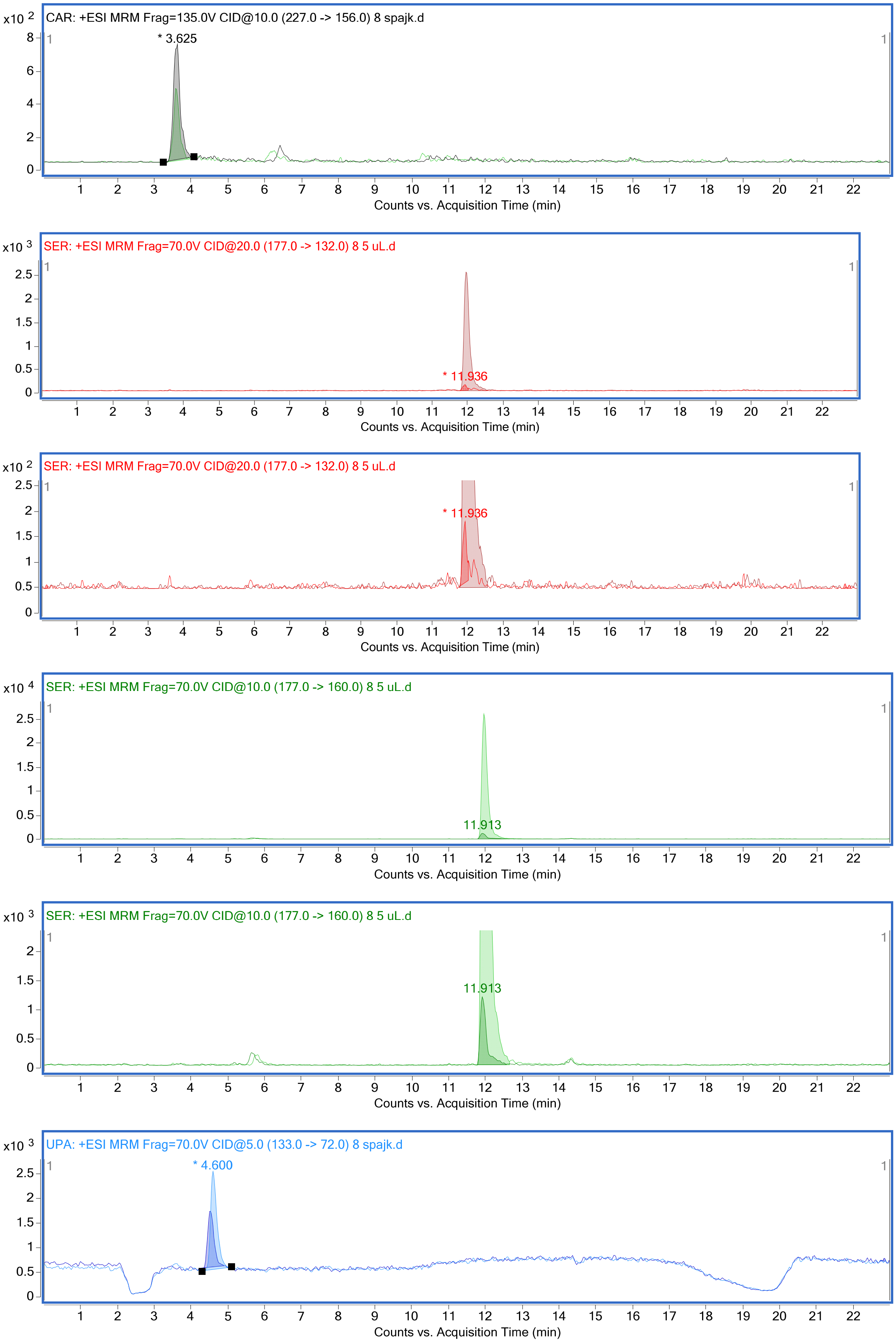

CAR: +ESI MRM Frag=135.0V CID@10.0 (227.0 -> 156.0) 8 spajk.d
x10 2
* 3.625
1
1
8
6
4
2
0
1 2 3 4 5 6 7 8 9 10 11 12 13 14 15 16 17 18 19 20 21 22
Counts vs. Acquisition Time (min)
SER: +ESI MRM Frag=70.0V CID@20.0 (177.0 -> 132.0) 8 5 uL.d
x10 3
* 11.936
1
1
2.5
2
1.5
1
0.5
0
1 2 3 4 5 6 7 8 9 10 11 12 13 14 15 16 17 18 19 20 21 22
Counts vs. Acquisition Time (min)
SER: +ESI MRM Frag=70.0V CID@20.0 (177.0 -> 132.0) 8 5 uL.d
x10 2
* 11.936
1
1
2.5
2
1.5
1
0.5
0
1 2 3 4 5 6 7 8 9 10 11 12 13 14 15 16 17 18 19 20 21 22
Counts vs. Acquisition Time (min)
SER: +ESI MRM Frag=70.0V CID@10.0 (177.0 -> 160.0) 8 5 uL.d
x10 4
11.913
1
1
2.5
2
1.5
1
0.5
0
1 2 3 4 5 6 7 8 9 10 11 12 13 14 15 16 17 18 19 20 21 22
Counts vs. Acquisition Time (min)
SER: +ESI MRM Frag=70.0V CID@10.0 (177.0 -> 160.0) 8 5 uL.d
x10 3
11.913
1
1
2
1.5
1
0.5
0
1 2 3 4 5 6 7 8 9 10 11 12 13 14 15 16 17 18 19 20 21 22
Counts vs. Acquisition Time (min)
UPA: +ESI MRM Frag=70.0V CID@5.0 (133.0 -> 72.0) 8 spajk.d
x10 3
* 4.600
1
1
2.5
2
1.5
1
0.5
0
1 2 3 4 5 6 7 8 9 10 11 12 13 14 15 16 17 18 19 20 21 22
Counts vs. Acquisition Time (min)

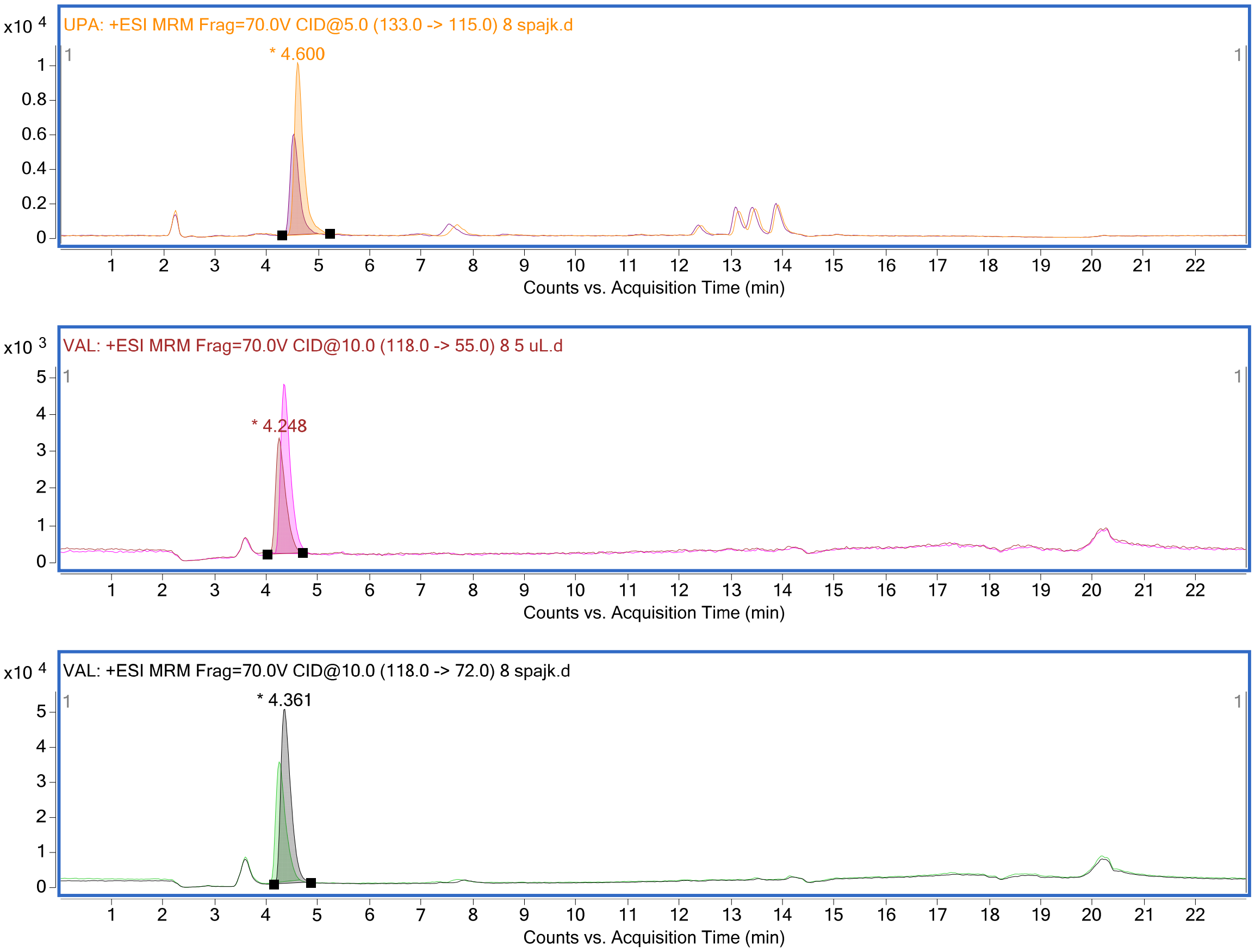

**Figure S11**. MRM chromatograms (overlaid non spiked and spiked) of urine sample no. 8 for every MRM transition

**L-alloisoleucine**

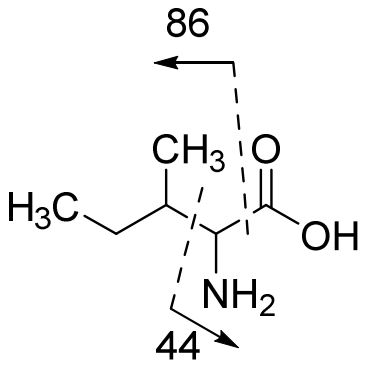

Exact Mass: 131,09
MRM transitions: *m/z* 132-86, *m/z* 132-44

**Valine**

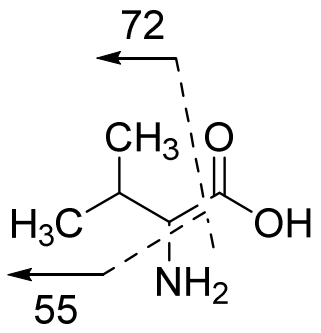

Exact Mass: 117,08
MRM transitions: *m/z* 118-72, *m/z* 118-55

**3-ureidopropionic acid**

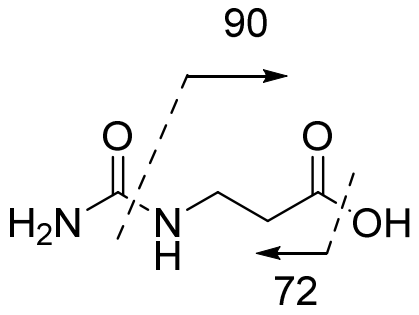

Exact Mass: 132,05
MRM transitions: *m/z* 133-90, *m/z* 133-72

**Serotonin**

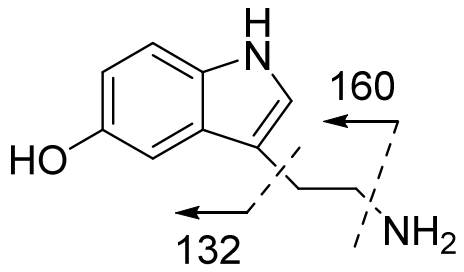

Exact Mass: 176,09
MRM transitions: *m/z* 177-160, *m/z* 177-132

**Carnosine**

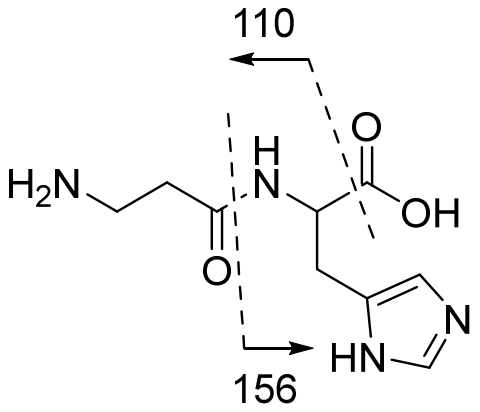

Exact Mass: 226,11
MRM transitions: *m/z* 227-156, *m/z* 227-110

**Figure S12**. Structural formula of analytes and the corresponding product ions